\documentclass[twocolumn,showpacs,prl,aps,floatfix,superscriptaddress,showkeys,citeautoscript,longbibliography,nobibnotes,10pt]{revtex4-2} 
\usepackage{advdate} 
\usepackage[T1]{fontenc}
\usepackage[patch=none]{microtype}      
\usepackage{graphicx,wrapfig,epstopdf,booktabs,soul,array,lmodern}
\usepackage{epigraph}
\usepackage{siunitx}        
\usepackage{booktabs}       
\usepackage{footmisc}
\usepackage{dcolumn}
\usepackage{dutchcal}
\usepackage{bm,color}
\usepackage{amsmath,amssymb,dsfont,amstext,amsfonts,bm}
\usepackage{extarrows}
\usepackage{lettrine}
\usepackage{times,mathptmx}
\usepackage{siunitx}
\usepackage[english]{babel}
\usepackage{mathtools}
\usepackage{bbold}
\usepackage{wasysym}
\usepackage{mathtools}
\usepackage{bbold} 
\usepackage{braket}
\usepackage{dsfont}
\usepackage{bigints}
\usepackage{soul}
\usepackage{multirow,printlen}
\usepackage{color}
\definecolor{lightgray}{gray}{0.5}
\usepackage[export]{adjustbox}
\usepackage{footnote}
\usepackage{ucs}
\usepackage{braket}
\usepackage{dsfont}
\usepackage{bigints}
\usepackage{multibib}  
\newcites{Main}{References}         
\usepackage{soul}
\usepackage{url}
\usepackage{hyperref}
\usepackage[font=footnotesize,labelfont=bf]{caption}
\usepackage{charter}
\usepackage[T1]{fontenc}
\usepackage[dvipsnames,svgnames,table]{xcolor}
\definecolor{CustomBlue}{rgb}{0.2, 0.18, 0.65} 

\hypersetup{
    backref=true,
    pagebackref=true,
    colorlinks=true,
    linkcolor=CustomBlue,
    citecolor=CustomBlue,
    urlcolor=CustomBlue
}

\usepackage{fancyhdr}
\usepackage{orcidlink}
\usepackage{fnpos}
\addto{\captionsenglish}{%
  
}
\usepackage[raggedright]{titlesec}
\usepackage{epstopdf}
\definecolor{cream}{RGB}{222,217,201}

\newcommand\ba{\begin{eqnarray}}
\newcommand\ea{\end{eqnarray}}

\definecolor{Nathanblue}{rgb}{0.,0.24,0.51}
\newcommand{\blue}{\color{Nathanblue}}

\newcommand{\BulkGapZero}{\ensuremath{0.42306}}
\newcommand{\BulkGapPi}{\ensuremath{0.35002}}
\newcommand{\BulkWindingPi}{\ensuremath{-1}}
\newcommand{\BZeroOneError}{\ensuremath{1.15\times10^{-4}}}
\newcommand{\BOneThreeError}{\ensuremath{2.76\times10^{-4}}}
\newcommand{\KatoYBError}{\ensuremath{7.78\times10^{-4}}}
\newcommand{\OrderDifference}{\ensuremath{2.4494930}}
\newcommand{\SplittingLawA}{\ensuremath{0.515338}}
\newcommand{\SplittingLawRsq}{\ensuremath{0.999436}}

\newcommand{\BlindSlopeError}{\ensuremath{1.405\%}}
\newcommand{\BlindRMSE}{\ensuremath{6.05\times10^{-4}}}

\newcommand{\OrderedBlindIdealRMSE}{\ensuremath{1.16\times10^{-4}}}
\newcommand{\OrderedBlindMatrixRMSE}{\ensuremath{6.68\times10^{-4}}}
\newcommand{\HomotopyKatoIdealMax}{\ensuremath{5.63\times10^{-4}}}
\newcommand{\HomotopyKatoYBMax}{\ensuremath{8.27\times10^{-4}}}
\newcommand{\HomotopyOrderMin}{\ensuremath{2.449491}}

\newcommand{\DirectEvenContrast}{\ensuremath{1.030856}}
\newcommand{\DirectOddContrast}{\ensuremath{1.030862}}

\newcommand{\KatoMeshChangeMax}{\ensuremath{4.97\times10^{-6}}}
\newcommand{\SpectralIsolationMin}{\ensuremath{2.331\times10^{-2}}}

\def\XXint#1#2#3{{\setbox0=\hbox{$#1{#2#3}{\int}$}
		\vcenter{\hbox{$#2#3$}}\kern-.5\wd0}}

\usepackage{setspace}

\def\AmS{{\protect\the\textfont2
        A\kern-.1667em\lower.5ex\hbox{M}\kern-.125emS}}

\makeatletter
\def\@pnumwidth{2em}
\makeatother

\begin{document}
\title{\texorpdfstring{\blue Predictive Non-Abelian Braiding of Majorana-$\pi$ Time Vortices}{Predictive Non-Abelian Braiding of Majorana-pi Time Vortices}}

\author{S. V. Badalov{\,}\orcidlink{0000-0002-8481-4161}}
\email{sabuhi.badalov@uni-bayreuth.de} 
\affiliation{Department of Physics, \href{https://ror.org/0234wmv40}{University of Bayreuth}, 95447 Bayreuth, Germany}
\affiliation{Bavarian Center for Battery Technology, \href{https://ror.org/0234wmv40}{University of Bayreuth}, 95448 Bayreuth, Germany}

\date{\today}

\begin{abstract}
Time vortices in a periodically driven honeycomb lattice bind Majorana $\pi$ modes, the exchange of which gives rise to non-Abelian statistics. At finite times, the quasienergy splitting of these modes leads to the accumulation of relative dynamical phases. Consequently, a slower exchange can result in a larger deviation from the ideal braid despite a reduction in leakage. Here, the coupling to the two stationary modes accounts for most of this deviation. Reversing the order of the single-period rotations barely changes the distance from the ideal braid, yet changes a pair-occupation probability from 0.5040 to 0.6796 in one exchange. The coherent part of the braid matrix is obtained in terms of the Kato parallel transport and an ordered product of single-period rotations, without recourse to fitting parameters. The non-Abelian character of two successive exchanges manifests itself in the dependence of the pair-parity expectation value on the order in which the vortices are exchanged.
\end{abstract}

\maketitle

\noindent
\emph{Introduction.---}
Exchanging well-separated Majorana zero modes implements a non-Abelian transformation within the nearly degenerate ground-state manifold{\,}\cite{Ivanov2001, Nayak2008, Alicea2011}. The exchange must be sufficiently slow to suppress transitions out of this manifold, yet fast enough to limit the relative phases acquired owing to the splitting of the modes{\,}\cite{Cheng2009, Karzig2015, Knapp2016}. Studies of Majorana braiding have addressed vortex-core dynamics, many-body evolution, hybridization errors, compensation for imperfect Majorana modes, and non-adiabatic control{\,}\cite{Posske2020, Sanno2021, Mascot2023MajoranaBraiding, Hodge2025DynamicHybridization, Nitsch2026Imperfect, Scheppe2026FiniteTime, Buss2026VortexCoreBraiding, Peeters2026NegativeHybridization, Yu2025Nonadiabatic}.
\begin{figure}
  \centering
  \includegraphics[width=\columnwidth,height=0.70\textheight,keepaspectratio]{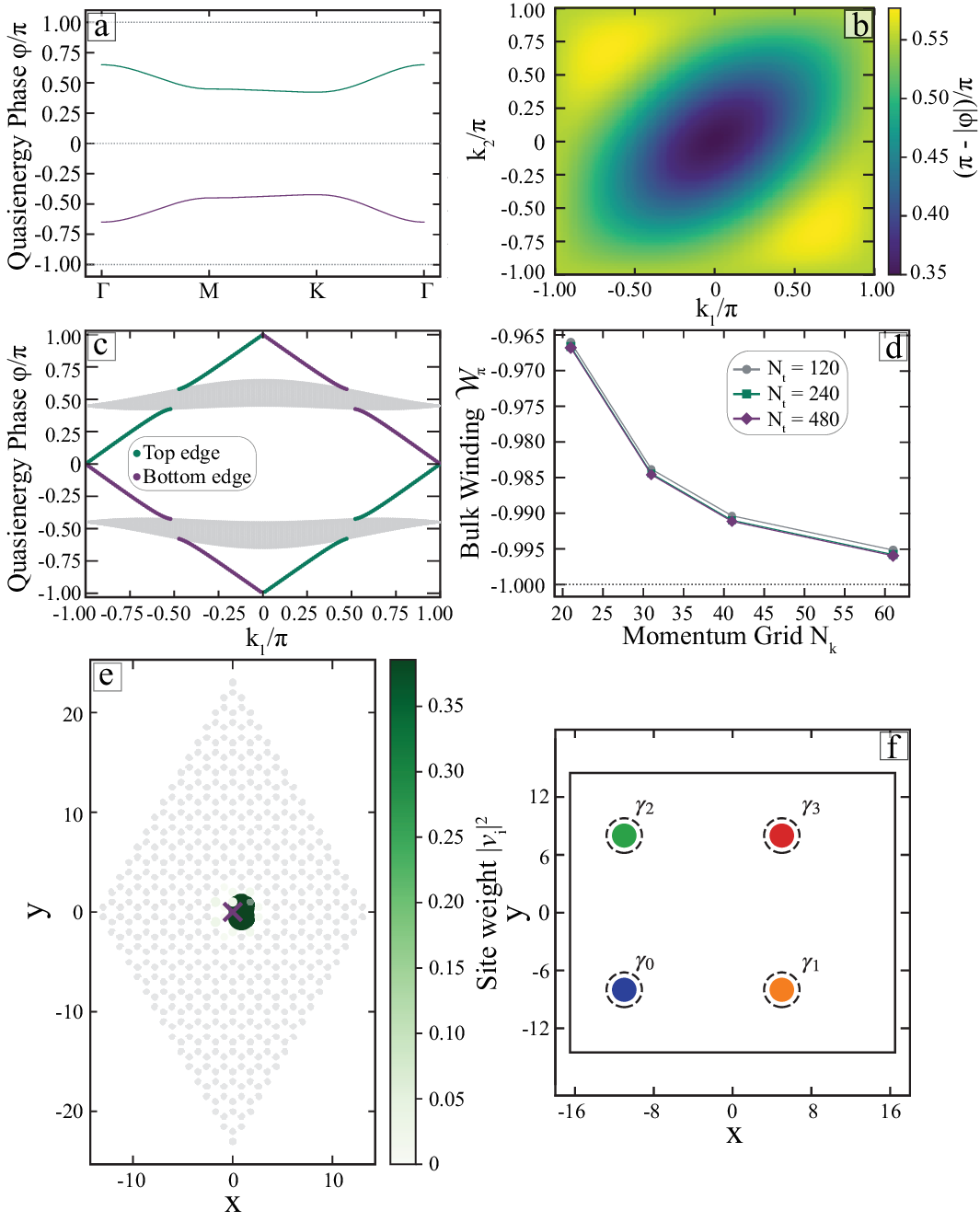}
\caption{\textbf{Anomalous Floquet bulk and time-vortex manifold.} 
\textbf{(a,b)} Bulk quasienergy bands and distance $(\pi-|\varphi|)/\pi$ from the Floquet zone edge, respectively. 
\textbf{(c)} Chiral top- and bottom-edge branches through the $0$ and $\pi$ gaps. 
\textbf{(d)} Winding-number convergence to $\mathcal W_\pi=-1$. 
\textbf{(e)} Site weights of the core-localized vector constructed from the ten modes nearest $\pi/T$ for a single vortex.
\textbf{(f)} Initial configuration of the four time vortices for $N=32$ and $a=8$. The square has side $2a$. The rectangle is a guide to the eye.}\label{Fig1}
\end{figure}

In two dimensions, periodic driving can give rise to chiral edge modes even if the Chern numbers of all Floquet bands vanish{\,}\cite{Rudner2013, NathanRudner2015, RoyHarper2017}. Anomalous edge transport has been observed in ultracold atoms{\,}\cite{Braun2024FloquetEdges} and Floquet topological order has been probed on a superconducting
processor{\,}\cite{Will2025FloquetProcessor}. In the presence of particle-hole symmetry, Majorana modes may occur at quasienergies $0$ and $\pi/T${\,}\cite{Jiang2011, Thakurathi2013, Kundu2013}. Periodically driven Kitaev systems provide examples of such phases{\,}\cite{Po2017Radical, Fulga2019FloquetKitaev, Kalinowski2023}. Periodic driving can also give rise to non-Abelian excitations in Abelian spin liquids{\,}\cite{Petiziol2024}.

Non-Abelian geometric phases may arise upon adiabatic evolution within a degenerate Floquet band{\,}\cite{Novicenko2019Geometric}. Well-separated Floquet Majorana modes retain their non-Abelian statistics upon adiabatic exchange{\,}\cite{Liu2013Floquet}. Earlier proposals for Floquet gates employ modes separated in the time lattice, auxiliary $\pi$ modes, or parity measurements of corner modes{\,}\cite{Bomantara2018TimeCrystal, Bauer2019,Bomantara2020}. The preparation and stability of Floquet Majorana box qubits have also been investigated{\,}\cite{Matthies2022}.

Upon encircling a time vortex of unit winding, the phase of the drive changes by $2\pi${\,}\cite{TenenbaumKatan2013Modulated}. In a class-D Floquet phase with an odd winding number in the $\pi$ gap, such a vortex binds a Majorana $\pi$ mode{\,}\cite{Kishony2025}. In this study, two of four such vortices are exchanged in real space. The evolution over a single driving period at successive vortex positions is used to predict the coherent part of the braid matrix. For semicircular paths, the distance between the two vortices to be exchanged remains unaltered. In the course of the exchange, however, one of them successively approaches the two stationary vortices. The rotations arising from the hybridization of the respective Majorana modes do not commute.
\begin{figure*}
  \centering
  \includegraphics[width=1.00\textwidth]{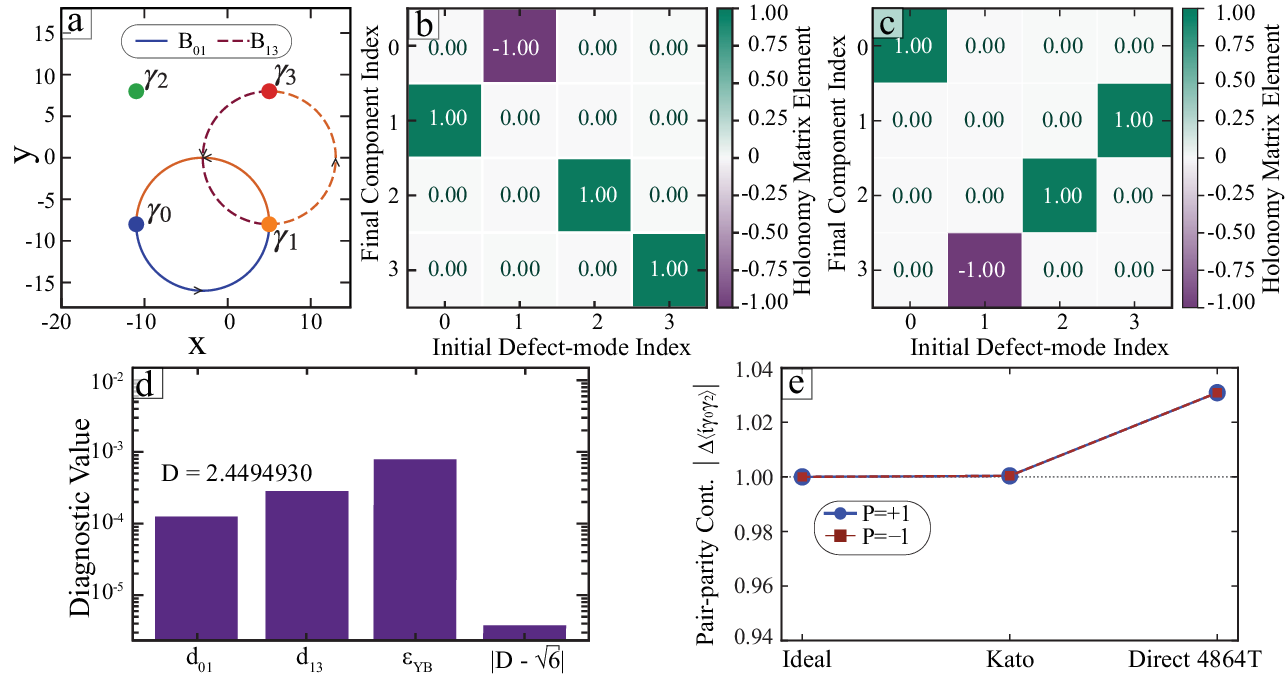}
  \caption{\textbf{Real-space non-Abelian braid.} 
\textbf{(a)} Elementary paths $B_{01}$ and $B_{13}$. 
\textbf{(b,c)} Kato holonomies $B_{01}$ and $B_{13}$ on the $81$-point mesh, rounded to two decimal places. 
\textbf{(d)} Normalized distances $d_{01}$ and $d_{13}$ of the Kato holonomies from the ideal exchanges, the unnormalized Yang--Baxter residual $\epsilon_{\rm YB}$ of Eq.{\,}\eqref{eq3}, and the deviation of $D=\|B_{01}B_{13}-B_{13}B_{01}\|_F$ from its ideal value $\sqrt{6}$ for the $641$-point mesh.
\textbf{(e)} Absolute difference in $\langle i\gamma_0\gamma_2\rangle$ for the two orders of exchange, with one final polar decomposition at $4864T$ per exchange. The values for the two sectors nearly coincide.}\label{Fig2}
\end{figure*}

\noindent
\emph{Floquet time-vortex manifold.---}
The analysis focuses on a smoothly driven Majorana honeycomb lattice with $N\times N$ unit cells and open boundary conditions, derived from the Kitaev construction{\,}\cite{Kitaev2006,Fulga2019FloquetKitaev,Kishony2025}. The one-period Heisenberg evolution $O_F$ is real and orthogonal. Three bond sets are activated by raised-cosine pulses centered at $0$, $T/3$, and $2T/3$, with width $0.5T$ and pulse area $0.225\pi$ at fixed vortex positions. For a bond joining $\bm r$ and $\bm r'$, the delay is evaluated at its midpoint $\bar{\bm r}=(\bm r+\bm r')/2$. Unit-charge time vortices at $z_a$ then shift the local pulse train according to
\begin{equation}
 \frac{\vartheta(\bar{\bm r})}{T}
 =\frac{1}{2\pi}\sum_a\arg(\bar z-z_a)\pmod 1,
 \qquad \bar z=\bar x+i\bar y.
 \label{eq1}
\end{equation}

For spatially uniform drive, the gaps in the eigenphase spectrum calculated on a $161\times161$ mesh in reciprocal space are $\Delta_0/\pi=\BulkGapZero$ and $\Delta_\pi/\pi=\BulkGapPi$. The Chern numbers of the Floquet bands vanish, whereas the winding number of the periodized evolution is $\mathcal W_\pi=\BulkWindingPi$. In a strip, chiral modes on opposite edges propagate in opposite directions through both gaps; see Fig.{\,}\ref{Fig1}(a)--(d). The Majorana $\pi$ modes bound to four well-separated time vortices span a four-dimensional subspace separated from the remaining states in the finite samples considered here.

\noindent
\emph{Non-Abelian exchange.---}
Let $P(s)$ denote the rank-four spectral projector onto this subspace at position $s$ along the exchange path. Its discrete Kato transport is defined by
\begin{equation}
 \widetilde F_{n+1}=P_{n+1}F_n,
 \qquad
 F_{n+1}=\operatorname{polar}(\widetilde F_{n+1}),
 \label{eq2}
\end{equation}
where $F_0$ is the initial frame. The final frame $F_K(1)$ determines the holonomy $B_K=F_0^TF_K(1)${\,}\cite{Kato1950, WilczekZee1984}. The polar factor is the closest orthonormal frame to the projected one{\,}\cite{Higham1986}. For a fixed initial frame $F_0$, rotations of the instantaneous eigenvectors leave the projector-based holonomy unchanged. A change $F_0\mapsto F_0R$, with $R$ in $\mathrm{SO}(4)$, transforms its matrix representation as $B_K\mapsto R^TB_KR$.

Exchanging vortices $0$ and $1$, or $1$ and $3$, along semicircles gives the holonomies $B_{01}$ and $B_{13}$, respectively. For $N=32$ and $a=8$, the vortices in each pair are initially $2a=16$ lattice units apart. On the $641$-point mesh, the normalized distances from the ideal exchanges are $\BZeroOneError$ and $\BOneThreeError$ after alignment of the Majorana signs [Fig.{\,}\ref{Fig2}(d)]. The norm of the commutator is $\OrderDifference$, close to the ideal value $\sqrt6$. For the same two holonomies, the braid relation is satisfied within
\begin{equation}
 \epsilon_{\rm YB}
 =\|B_{01}B_{13}B_{01}-B_{13}B_{01}B_{13}\|_F
 =\KatoYBError.
 \label{eq3}
\end{equation}
Reversing the paths gives the transposed holonomies. Refining the mesh from $81$ to $641$ points changes either holonomy by at most $\KatoMeshChangeMax$ in normalized Frobenius norm. The minimum eigenphase separation from the remaining modes is $\SpectralIsolationMin$.

A rotation of the four Majorana modes admits a lift to $\mathrm{Spin}(4)$, which acts within each two-dimensional sector of fixed total parity{\,}\cite{JozsaMiyake2008, HelsenEtAl2022}. To compare the two orders of exchange, the four modes are propagated without intermediate projection or a change of frame. For the initial states $|00\rangle$ and $|01\rangle$ and $4864T$ per exchange, the absolute differences in $\langle i\gamma_0\gamma_2\rangle$ obtained from the two final polar rotations are $\DirectEvenContrast$ and $\DirectOddContrast$ in the even and odd sectors, respectively; see Fig.{\,}\ref{Fig2}(e). The influence of leakage on this expectation value is examined in Sect.{\,}S4 of the Supplemental Material (SM){\,}\cite{SM}. If the cross covariances between the four Majorana modes and the remaining modes vanish initially, the absolute difference exceeds $1.0239$ in both cases.

\noindent
\emph{Finite-time braid window and blind prediction.---}
Unless stated otherwise, the vortices are held at their midperiod positions throughout each driving period. At the end of the exchange the orthogonal polar factor of the overlap with the initial frame gives the coherent rotation $B_{\rm dir}(\tau)$. The final weight $W_{\rm final}$ and the smallest singular value $s_{\min}$ of this overlap measure the return to the Majorana subspace. The minimum weight in the instantaneous subspace along the path is denoted by $W_{\rm path}$.
\begin{figure}
  \centering
  \includegraphics[width=\columnwidth]{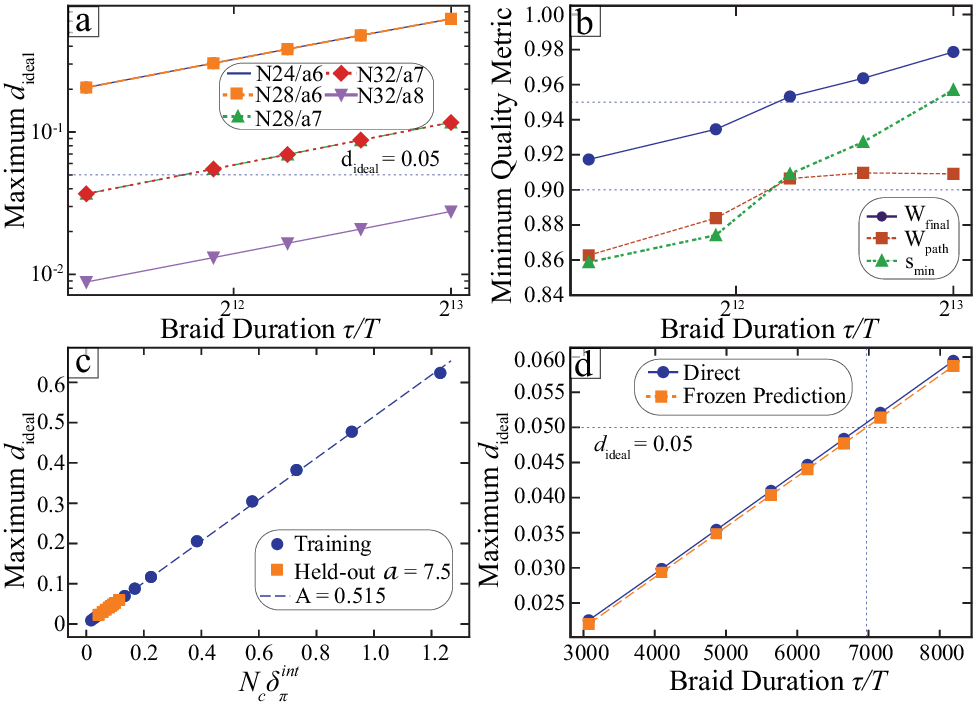}
  \caption{\textbf{Finite-time window and blind prediction.}
  \textbf{(a)} Larger of the two deviations from the ideal exchange for each of the five reference geometries.
  \textbf{(b)} Minimum of each of $W_{\rm final}$, $W_{\rm path}$, and $s_{\min}$ over the two exchanges for $N=32$ and $a=8$. For $W_{\rm path}$ the weight after each period is evaluated using the nearest projector on the $81$-point mesh.
  \textbf{(c)} Dependence of the larger deviation on $N_{\rm c}\delta_\pi^{\rm int}$. Only the five reference geometries enter the fit.
  \textbf{(d)} Direct calculation and prediction for $N=32$ and $a=7.5$. The vertical dotted line marks the predicted crossing of $d_{\rm ideal}=0.05$ at $\tau/T\simeq6975$.}\label{Fig3}
\end{figure}

Increasing $N$ at fixed $a$ reduces the weight at the boundary with little change in the slope of the braiding error. Increasing $a$ reduces the quasienergy splitting. For $N=32$ and $a=8$, both exchanges satisfy the STRONG bounds on $W_{\rm final}$, $s_{\min}$, $d_K$, and $d_{\rm ideal}$ at $\tau/T=4864$, $6144$, and $8192$; see Fig.{\,}\ref{Fig3}(a,b) and Table{\,}S1 of the SM{\,}\cite{SM}. From $4864T$ to $8192T$ the smaller of the two final weights increases from $0.9532$ to $0.9786$. Over the same interval, the larger deviation from the ideal braid increases from $0.0165$ to $0.0277$, consistent with the accumulation of relative phases due to hybridization{\,}\cite{Cheng2009, Hodge2025DynamicHybridization, Nitsch2026Imperfect, Peeters2026NegativeHybridization}.

With linear interpolation of the projectors at $4864T$, refinement from $321$ to $641$ points changes $W_{\rm path}$ by $0.0324$ for $B_{01}$ and $0.0101$ for $B_{13}$. Both changes exceed the tolerance of $0.002$ without altering the classifications.

For the five reference geometries, the larger of the two exchange errors is well described as a function of $N_{\rm c}=\tau/T$ by
\begin{equation}
 d_{\rm ideal}(N_{\rm c})
 \simeq A N_{\rm c}\delta_\pi^{\rm int},
 \qquad A=\SplittingLawA,
 \label{eq4}
\end{equation}
with $R^2=\SplittingLawRsq$. For each path, the largest absolute eigenphase of the one-period rotation, measured relative to $\pi$, is integrated over $0\leq s\leq1$. The larger of the two integrals is denoted by $\delta_\pi^{\rm int}$. A linear fit of $\ln\delta_\pi^{\rm int}$ versus the minimum vortex
separation, using the largest $N$ at each of three values of $a$, gives an effective decay length $\xi=0.7872$ in lattice units. Allowing for a constant term in Eq.{\,}\eqref{eq4} changes the slope by less than $1\%$. The value of $A$ pertains to the drive and paths considered here.

For $N=32$ and $a=7.5$, the splitting was evaluated before direct propagation, with $A$ and the eight exchange times fixed. The slope differs from the prediction by \BlindSlopeError. The root-mean-square (RMS) difference in $d_{\rm ideal}$ is \BlindRMSE. The calculated values $0.04836$ at $6656T$ and $0.05206$ at $7168T$ bracket the predicted crossing of $0.05$ [Fig.{\,}\ref{Fig3}(c,d)]. This tests interpolation between $a=7$ and $8$.

\begin{figure}[!t]
\centering
\includegraphics[width=\columnwidth]{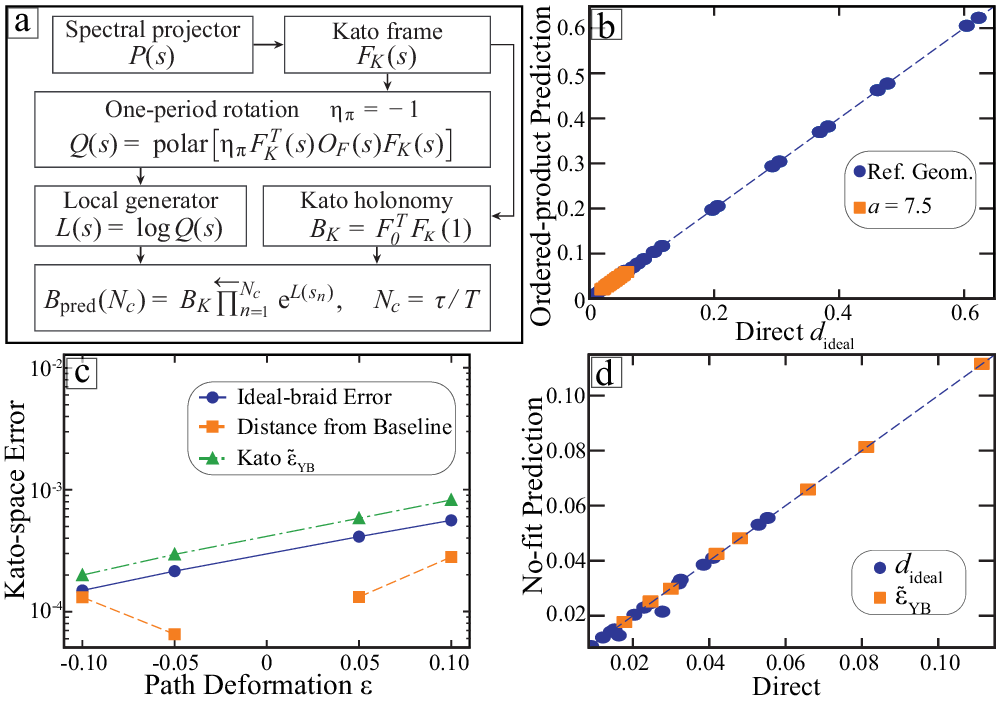}
\caption{\textbf{Finite-time braiding and its dependence on the exchange path.}
\textbf{(a)} Construction of $L(s)$ in the Kato frame [Eq.{\,}\eqref{eq5}]. \textbf{(b)} Predicted versus directly calculated deviation from the ideal exchange. The prediction follows from Eq.{\,}\eqref{eq6}.
\textbf{(c)} Distances of the Kato holonomies from the ideal and undeformed braids, and the Yang--Baxter residual, for paths deformed at fixed endpoints. Each distance is the larger of the two values.
\textbf{(d)} Predicted and directly calculated braid errors and Yang--Baxter residuals for the deformed paths. The residuals are evaluated from products of separately projected elementary exchanges. In \textbf{(c,d)}, $\widetilde{\epsilon}_{\rm YB}=\epsilon_{\rm YB}/2$.}
\label{Fig4}
\end{figure}

\noindent
\emph{Evolution in the Kato frame.---}
The splitting alone does not determine the braid matrix. Time ordering also enters the evolution of hybridized Majorana zero modes{\,}\cite{Hodge2025DynamicHybridization}. For a fixed periodic drive, Kato parallel transport separates the geometric and dynamical contributions to the evolution over one driving period{\,}\cite{Schindler2025Geometric}. Here, the frame $F_K(s)$ is transported along the vortex path. The rotation of the four modes over one period in this frame is obtained from
\begin{align}
 Q(s)&=\operatorname{polar}\!\left[
 \eta_\pi F_K^T(s)O_F(s)F_K(s)\right]\in SO(4),
 \qquad \eta_\pi=-1,\nonumber\\
 L(s)&=\log Q(s).
 \label{eq5}
\end{align}
The factor $\eta_\pi$ removes the universal minus sign acquired by a $\pi$ mode over a period, placing $Q(s)$ near the identity and fixing the relevant logarithmic branch. The branch-continuous generators $L(s)\in\mathfrak{so}(4)$ then describe local rotations after the geometric motion has been removed. Their first Magnus term{\,}\cite{Magnus1954, Blanes2009} captures the leading direct-error slope. Retaining the order of the single-period rotations gives
\begin{equation}
 B_{\rm pred}(N_{\rm c})
 =B_K\overleftarrow{\prod}_{n=1}^{N_{\rm c}}e^{L(s_n)}.
 \label{eq6}
\end{equation}
Eq.{\,}\eqref{eq6} approximates the coherent rotation $B_{\rm dir}$. It neglects overlap corrections between successive Kato frames, including endpoint matching, and amplitudes that leave the instantaneous subspace and subsequently return. Here, $s_n=s[(n-\tfrac12)/N_{\rm c}]$, where $s(u)=u$ for uniform motion, and $u=t/\tau$. Earlier cycles act on the right. The matrix elements of $L(s)$ are evaluated at $81$ points along each path and interpolated linearly to the midpoint of each period; see Fig.{\,}\ref{Fig4}(a). For $N=32$ and $a=7.5$, the RMS difference in $d_{\rm ideal}$ over both exchanges and all eight durations is $\OrderedBlindIdealRMSE$; see Fig.{\,}\ref{Fig4}(b). The RMS value of $\|B_{\rm pred}-B_{\rm dir}\|_F/2$ is $\OrderedBlindMatrixRMSE$. No parameter is fitted.

For $B_{13}$ at $N=24$, $a=6$ and $8192T$, the first Magnus term gives $d_{\rm ideal}=0.6281$, close to the direct value of $0.6233$. Yet the matrix distance from $B_{\rm dir}$ decreases from $0.1402$ to $6.05\times10^{-4}$ upon retaining the order of the single-period rotations. Reversing the factors at fixed $B_K$ on the $81$-point mesh changes $d_{\rm ideal}$ from $0.62273$ to $0.62420$ and increases the matrix distance by a factor of $456$ to $0.27577$. For $|00\rangle$, the predicted probability of finding $i\gamma_0\gamma_1=+1$ changes from $0.5040$ to $0.6796$. Direct propagation gives $0.5040$ to four decimal places [Fig.{\,}S9(b) of the SM{\,}\cite{SM}].

For the couplings between moving and stationary modes alone, reversing the factors leaves the distance from $B_K$ unchanged (Sect.{\,}S11 of the SM). For the full generator, the change in $d_{\rm ideal}$ is less than $0.55\%$ of the normalized distance between the two products for all $82$ rotations.

For the $50$ reference rotations the RMS matrix distance decreases from $4.71\times10^{-2}$ to $1.44\times10^{-3}$ upon replacing the first Magnus term by the ordered product. At $a=7.5$, the second-order Magnus approximation gives nearly the same RMS distance (Table{\,}S3 of the SM{\,}\cite{SM}).

For the $50$ reference rotations, the RMS distance is $4.48\times10^{-3}$ for moving stationary couplings alone and $0.266$ for couplings within each pair alone.

Of the three partitions, the moving and stationary pairs give the smallest distance for all $82$ rotations along the $20$ paths when only inter-pair couplings are retained [Fig.{\,}S8(c) of the SM{\,}\cite{SM}]. On each path, the block corresponding to the two stationary modes accounts for more than $99.96\%$ of the squared Frobenius norm of the second Magnus term (Sect.{\,}S11 of the SM).

\noindent
\emph{Topology versus finite-time control.---}
For the semicircular paths in Fig.{\,}\ref{Fig2}(a), the distance between the moving vortices is $2a$ throughout the exchange. The minimum distance between a moving and a stationary vortex is $(\sqrt{5}-1)a$. To vary these distances without changing the end points or the sense of the exchange, the radius is taken to be
\begin{equation}
 R(s)=R_0[1+\epsilon\sin^2(\pi s)],
 \qquad \epsilon=\pm0.05,\pm0.10.
 \label{eq7}
\end{equation}
On the $81$-point mesh, the largest normalized distance of a Kato holonomy from the ideal exchange is
\HomotopyKatoIdealMax. The largest value of $\epsilon_{\rm YB}/2$ is \HomotopyKatoYBMax, while the norm of the commutator remains above \HomotopyOrderMin; see Fig.{\,}\ref{Fig4}(c).

Upon reducing the exchange radius, the moving vortices come closer to one another but pass farther from the stationary ones. As $\epsilon$ is varied from $0.10$ to $-0.10$, the minimum distance between a moving and a stationary vortex increases from $9.24$ to $10.51$ lattice units. At $8192T$ the larger of the two deviations from the ideal braid decreases from $0.0553$ to $0.0152$.

For $B_{13}$ at $\epsilon=-0.05$, $W_{\rm final}$ amounts to only $0.754$ at $4864T$ and $0.834$ at $8192T$. These two exchanges account for $99.1\%$ of the sum of squared differences between predicted and calculated $d_{\rm ideal}$ for the $16$ deformed exchanges. The RMS differences in $d_{\rm ideal}$ and in the normalized Yang--Baxter residual of the separately extracted rotations are $1.79\times10^{-3}$ and $3.07\times10^{-4}$, respectively; see Fig.{\,}\ref{Fig4}(d).

All $48$ pairs with variations in the exchange velocity satisfy the CANDIDATE bounds. For a $2\%$ modulation, $13$ of $16$ pairs satisfy the STRONG bounds, below the chosen fraction of $0.90$. On the $81$-point mesh none of the eight deformed pairs satisfies all five CANDIDATE bounds. For $\epsilon=-0.10$ and $8192T$ both exchanges satisfy these bounds on the $161$- and $321$-point meshes (Sect.{\,}S10 of the SM{\,}\cite{SM}).

\noindent
\emph{Discussion and outlook.---}
The time vortices exchanged here are imposed through the local delay of the drive{\,}\cite{Kishony2025}. The vortices in Ref.{\,}\cite{Fulga2019FloquetKitaev} carry $\mathbb Z_2$ flux.

For $B_{13}$ at $N=24$, $a=6$, and $8192T$, the weight outside the initial subspace is only $2.97\times10^{-6}$. The polar decomposition changes the distance of the raw overlap from the ideal braid by less than $10^{-6}$. The sensitivity to ordering thus persists for nearly complete return.

At fixed total parity, the order of two exchanges can be distinguished by measuring $i\gamma_0\gamma_2$ (Fig.{\,}\ref{Fig2}(e)). This expectation value alone does not determine the logical quantum channel.

For the uninterrupted sequences $B_{01}B_{13}B_{01}$ and $B_{13}B_{01}B_{13}$, the smaller final weight increases from $0.8219$ at $3072T$ to $0.9547$ at $8192T$ per exchange. The corresponding unnormalized Yang--Baxter residuals are $0.04145$ and $0.11252$.

At $8192T$, for vanishing initial cross covariances, the absolute difference in $\langle i\gamma_2\gamma_3\rangle$ is smaller than $0.0072$ for $|00\rangle$ and larger than $0.1054$ for $|01\rangle$ [Fig.{\,}S9(c) of the SM]. Even within the odd sector, the more sensitive of the two pairs $(0,2)$ and $(2,3)$ depends on the initial state (Fig.{\,}S10 of the SM). None of the seven durations in Table{\,}S2 satisfies the remaining five bounds upon omitting $W_{\rm path}$.

For the $18$ sequences at the nine exchange times in Fig.{\,}S7(a) of the SM, composition of the rotations in Eq.{\,}\eqref{eq6} gives an RMS matrix distance of $4.34\times10^{-3}$. At $3584T$ per exchange, the predicted and directly calculated residuals are $0.04923$ and $0.05989$, respectively. Replacing only the prediction for $B_{01}$ by its directly calculated polar rotation gives $0.05502$. The decrease in the residual from $3584T$ to $4096T$ disappears upon projection after each of the first two exchanges (Sect.{\,}S5.1 of the SM).

For $N=32$ and $a=8$ we also let the vortices move within each driving period. At $3584T$ per exchange, increasing the radius locally from $8$ to $8.03$ at fixed angular velocity reduces the maximum $|d\vartheta/dt|$ at the bond closest to the $B_{01}$ semicircle from $0.332$ to $0.035$. The mean loss of weight from the four modes at the end of the two sequences decreases from $23.10\%$ to $0.43\%$. The RMS matrix distance from the ordered prediction decreases from $7.39\times10^{-3}$ to $1.58\times10^{-4}$, with little change in the predicted rotations. For the displaced paths, both sequences satisfy the five STRONG bounds and the unnormalized Yang--Baxter residual is below $0.05$ at $3072T$ and $3584T$ per exchange (Fig.{\,}S11 and Table{\,}S6 of the SM).

\vspace{2mm}
\begin{acknowledgments}
\noindent
The original calculations were carried out on the HPC systems Festus (DFG Grant No. 523317330) of the University of Bayreuth and the Fritz systems of NHR@FAU.
\end{acknowledgments}

\vspace{2mm}
\noindent
\emph{Data availability.---}
The numerical data for Figs.{\,}\ref{Fig1}--\ref{Fig4}, Figs.{\,}S1--S11 and Tables{\,}S1--S6, together with the Python plotting scripts, are included in the accompanying data archive. The Zenodo record is given in Ref.{\,}\cite{PR4-BadalovData2026}. The simulation code is available from the author upon reasonable request.

\nocite{Cheng2011Nonadiabatic, Frey2026Measurements, Tanaka2011Discrete, Rigolin2010Degenerate, Weinberg2017Floquet, Costa2022Discrete}
\makeatletter
\@ifundefined{rtx@thebibliography}{}{%
  \let\thebibliography\rtx@thebibliography
  \let\endthebibliography\endrtx@thebibliography}
\makeatother
\bibliography{nafdh_references}

\begin{thebibliography}{52}%
\makeatletter
\providecommand \@ifxundefined [1]{%
 \@ifx{#1\undefined}
}%
\providecommand \@ifnum [1]{%
 \ifnum #1\expandafter \@firstoftwo
 \else \expandafter \@secondoftwo
 \fi
}%
\providecommand \@ifx [1]{%
 \ifx #1\expandafter \@firstoftwo
 \else \expandafter \@secondoftwo
 \fi
}%
\providecommand \natexlab [1]{#1}%
\providecommand \enquote  [1]{``#1''}%
\providecommand \bibnamefont  [1]{#1}%
\providecommand \bibfnamefont [1]{#1}%
\providecommand \citenamefont [1]{#1}%
\providecommand \href@noop [0]{\@secondoftwo}%
\providecommand \href [0]{\begingroup \@sanitize@url \@href}%
\providecommand \@href[1]{\@@startlink{#1}\@@href}%
\providecommand \@@href[1]{\endgroup#1\@@endlink}%
\providecommand \@sanitize@url [0]{\catcode `\\12\catcode `\$12\catcode
  `\&12\catcode `\#12\catcode `\^12\catcode `\_12\catcode `\%12\relax}%
\providecommand \@@startlink[1]{}%
\providecommand \@@endlink[0]{}%
\providecommand \url  [0]{\begingroup\@sanitize@url \@url }%
\providecommand \@url [1]{\endgroup\@href {#1}{\urlprefix }}%
\providecommand \urlprefix  [0]{URL }%
\providecommand \Eprint [0]{\href }%
\providecommand \doibase [0]{https://doi.org/}%
\providecommand \selectlanguage [0]{\@gobble}%
\providecommand \bibinfo  [0]{\@secondoftwo}%
\providecommand \bibfield  [0]{\@secondoftwo}%
\providecommand \translation [1]{[#1]}%
\providecommand \BibitemOpen [0]{}%
\providecommand \bibitemStop [0]{}%
\providecommand \bibitemNoStop [0]{.\EOS\space}%
\providecommand \EOS [0]{\spacefactor3000\relax}%
\providecommand \BibitemShut  [1]{\csname bibitem#1\endcsname}%
\let\auto@bib@innerbib\@empty
\bibitem [{\citenamefont {Ivanov}(2001)}]{Ivanov2001}%
  \BibitemOpen
  \bibfield  {author} {\bibinfo {author} {\bibfnamefont {D.~A.}\ \bibnamefont
  {Ivanov}},\ }\bibfield  {title} {\bibinfo {title} {Non-{Abelian} statistics
  of half-quantum vortices in $\mathit{p}$-wave superconductors},\ }\href
  {https://doi.org/10.1103/PhysRevLett.86.268} {\bibfield  {journal} {\bibinfo
  {journal} {Phys. Rev. Lett.}\ }\textbf {\bibinfo {volume} {86}},\ \bibinfo
  {pages} {268} (\bibinfo {year} {2001})}\BibitemShut {NoStop}%
\bibitem [{\citenamefont {Nayak}\ \emph {et~al.}(2008)\citenamefont {Nayak},
  \citenamefont {Simon}, \citenamefont {Stern}, \citenamefont {Freedman},\ and\
  \citenamefont {Das~Sarma}}]{Nayak2008}%
  \BibitemOpen
  \bibfield  {author} {\bibinfo {author} {\bibfnamefont {C.}~\bibnamefont
  {Nayak}}, \bibinfo {author} {\bibfnamefont {S.~H.}\ \bibnamefont {Simon}},
  \bibinfo {author} {\bibfnamefont {A.}~\bibnamefont {Stern}}, \bibinfo
  {author} {\bibfnamefont {M.}~\bibnamefont {Freedman}},\ and\ \bibinfo
  {author} {\bibfnamefont {S.}~\bibnamefont {Das~Sarma}},\ }\bibfield  {title}
  {\bibinfo {title} {Non-{Abelian} anyons and topological quantum
  computation},\ }\href {https://doi.org/10.1103/RevModPhys.80.1083} {\bibfield
   {journal} {\bibinfo  {journal} {Rev. Mod. Phys.}\ }\textbf {\bibinfo
  {volume} {80}},\ \bibinfo {pages} {1083} (\bibinfo {year}
  {2008})}\BibitemShut {NoStop}%
\bibitem [{\citenamefont {Alicea}\ \emph {et~al.}(2011)\citenamefont {Alicea},
  \citenamefont {Oreg}, \citenamefont {Refael}, \citenamefont {von Oppen},\
  and\ \citenamefont {Fisher}}]{Alicea2011}%
  \BibitemOpen
  \bibfield  {author} {\bibinfo {author} {\bibfnamefont {J.}~\bibnamefont
  {Alicea}}, \bibinfo {author} {\bibfnamefont {Y.}~\bibnamefont {Oreg}},
  \bibinfo {author} {\bibfnamefont {G.}~\bibnamefont {Refael}}, \bibinfo
  {author} {\bibfnamefont {F.}~\bibnamefont {von Oppen}},\ and\ \bibinfo
  {author} {\bibfnamefont {M.~P.~A.}\ \bibnamefont {Fisher}},\ }\bibfield
  {title} {\bibinfo {title} {Non-{Abelian} statistics and topological quantum
  information processing in {1D} wire networks},\ }\href
  {https://doi.org/10.1038/nphys1915} {\bibfield  {journal} {\bibinfo
  {journal} {Nat. Phys.}\ }\textbf {\bibinfo {volume} {7}},\ \bibinfo {pages}
  {412} (\bibinfo {year} {2011})}\BibitemShut {NoStop}%
\bibitem [{\citenamefont {Cheng}\ \emph {et~al.}(2009)\citenamefont {Cheng},
  \citenamefont {Lutchyn}, \citenamefont {Galitski},\ and\ \citenamefont
  {Das~Sarma}}]{Cheng2009}%
  \BibitemOpen
  \bibfield  {author} {\bibinfo {author} {\bibfnamefont {M.}~\bibnamefont
  {Cheng}}, \bibinfo {author} {\bibfnamefont {R.~M.}\ \bibnamefont {Lutchyn}},
  \bibinfo {author} {\bibfnamefont {V.}~\bibnamefont {Galitski}},\ and\
  \bibinfo {author} {\bibfnamefont {S.}~\bibnamefont {Das~Sarma}},\ }\bibfield
  {title} {\bibinfo {title} {Splitting of {Majorana}-fermion modes due to
  intervortex tunneling in a ${p}_{x}+i{p}_{y}$ superconductor},\ }\href
  {https://doi.org/10.1103/PhysRevLett.103.107001} {\bibfield  {journal}
  {\bibinfo  {journal} {Phys. Rev. Lett.}\ }\textbf {\bibinfo {volume} {103}},\
  \bibinfo {pages} {107001} (\bibinfo {year} {2009})}\BibitemShut {NoStop}%
\bibitem [{\citenamefont {Karzig}\ \emph {et~al.}(2015)\citenamefont {Karzig},
  \citenamefont {Rahmani}, \citenamefont {von Oppen},\ and\ \citenamefont
  {Refael}}]{Karzig2015}%
  \BibitemOpen
  \bibfield  {author} {\bibinfo {author} {\bibfnamefont {T.}~\bibnamefont
  {Karzig}}, \bibinfo {author} {\bibfnamefont {A.}~\bibnamefont {Rahmani}},
  \bibinfo {author} {\bibfnamefont {F.}~\bibnamefont {von Oppen}},\ and\
  \bibinfo {author} {\bibfnamefont {G.}~\bibnamefont {Refael}},\ }\bibfield
  {title} {\bibinfo {title} {Optimal control of {Majorana} zero modes},\ }\href
  {https://doi.org/10.1103/PhysRevB.91.201404} {\bibfield  {journal} {\bibinfo
  {journal} {Phys. Rev. B}\ }\textbf {\bibinfo {volume} {91}},\ \bibinfo
  {pages} {201404(R)} (\bibinfo {year} {2015})}\BibitemShut {NoStop}%
\bibitem [{\citenamefont {Knapp}\ \emph {et~al.}(2016)\citenamefont {Knapp},
  \citenamefont {Zaletel}, \citenamefont {Liu}, \citenamefont {Cheng},
  \citenamefont {Bonderson},\ and\ \citenamefont {Nayak}}]{Knapp2016}%
  \BibitemOpen
  \bibfield  {author} {\bibinfo {author} {\bibfnamefont {C.}~\bibnamefont
  {Knapp}}, \bibinfo {author} {\bibfnamefont {M.}~\bibnamefont {Zaletel}},
  \bibinfo {author} {\bibfnamefont {D.~E.}\ \bibnamefont {Liu}}, \bibinfo
  {author} {\bibfnamefont {M.}~\bibnamefont {Cheng}}, \bibinfo {author}
  {\bibfnamefont {P.}~\bibnamefont {Bonderson}},\ and\ \bibinfo {author}
  {\bibfnamefont {C.}~\bibnamefont {Nayak}},\ }\bibfield  {title} {\bibinfo
  {title} {The nature and correction of diabatic errors in anyon braiding},\
  }\href {https://doi.org/10.1103/PhysRevX.6.041003} {\bibfield  {journal}
  {\bibinfo  {journal} {Phys. Rev. X}\ }\textbf {\bibinfo {volume} {6}},\
  \bibinfo {pages} {041003} (\bibinfo {year} {2016})}\BibitemShut {NoStop}%
\bibitem [{\citenamefont {Posske}\ \emph {et~al.}(2020)\citenamefont {Posske},
  \citenamefont {Chiu},\ and\ \citenamefont {Thorwart}}]{Posske2020}%
  \BibitemOpen
  \bibfield  {author} {\bibinfo {author} {\bibfnamefont {T.}~\bibnamefont
  {Posske}}, \bibinfo {author} {\bibfnamefont {C.-K.}\ \bibnamefont {Chiu}},\
  and\ \bibinfo {author} {\bibfnamefont {M.}~\bibnamefont {Thorwart}},\
  }\bibfield  {title} {\bibinfo {title} {Vortex {Majorana} braiding in a finite
  time},\ }\href {https://doi.org/10.1103/PhysRevResearch.2.023205} {\bibfield
  {journal} {\bibinfo  {journal} {Phys. Rev. Res.}\ }\textbf {\bibinfo {volume}
  {2}},\ \bibinfo {pages} {023205} (\bibinfo {year} {2020})}\BibitemShut
  {NoStop}%
\bibitem [{\citenamefont {Sanno}\ \emph {et~al.}(2021)\citenamefont {Sanno},
  \citenamefont {Miyazaki}, \citenamefont {Mizushima},\ and\ \citenamefont
  {Fujimoto}}]{Sanno2021}%
  \BibitemOpen
  \bibfield  {author} {\bibinfo {author} {\bibfnamefont {T.}~\bibnamefont
  {Sanno}}, \bibinfo {author} {\bibfnamefont {S.}~\bibnamefont {Miyazaki}},
  \bibinfo {author} {\bibfnamefont {T.}~\bibnamefont {Mizushima}},\ and\
  \bibinfo {author} {\bibfnamefont {S.}~\bibnamefont {Fujimoto}},\ }\bibfield
  {title} {\bibinfo {title} {Ab initio simulation of non-{Abelian} braiding
  statistics in topological superconductors},\ }\href
  {https://doi.org/10.1103/PhysRevB.103.054504} {\bibfield  {journal} {\bibinfo
   {journal} {Phys. Rev. B}\ }\textbf {\bibinfo {volume} {103}},\ \bibinfo
  {pages} {054504} (\bibinfo {year} {2021})}\BibitemShut {NoStop}%
\bibitem [{\citenamefont {Mascot}\ \emph {et~al.}(2023)\citenamefont {Mascot},
  \citenamefont {Hodge}, \citenamefont {Crawford}, \citenamefont {Bedow},
  \citenamefont {Morr},\ and\ \citenamefont
  {Rachel}}]{Mascot2023MajoranaBraiding}%
  \BibitemOpen
  \bibfield  {author} {\bibinfo {author} {\bibfnamefont {E.}~\bibnamefont
  {Mascot}}, \bibinfo {author} {\bibfnamefont {T.}~\bibnamefont {Hodge}},
  \bibinfo {author} {\bibfnamefont {D.}~\bibnamefont {Crawford}}, \bibinfo
  {author} {\bibfnamefont {J.}~\bibnamefont {Bedow}}, \bibinfo {author}
  {\bibfnamefont {D.~K.}\ \bibnamefont {Morr}},\ and\ \bibinfo {author}
  {\bibfnamefont {S.}~\bibnamefont {Rachel}},\ }\bibfield  {title} {\bibinfo
  {title} {Many-body {Majorana} braiding without an exponential {Hilbert}
  space},\ }\href {https://doi.org/10.1103/PhysRevLett.131.176601} {\bibfield
  {journal} {\bibinfo  {journal} {Phys. Rev. Lett.}\ }\textbf {\bibinfo
  {volume} {131}},\ \bibinfo {pages} {176601} (\bibinfo {year}
  {2023})}\BibitemShut {NoStop}%
\bibitem [{\citenamefont {Hodge}\ \emph {et~al.}(2025)\citenamefont {Hodge},
  \citenamefont {Mascot}, \citenamefont {Crawford},\ and\ \citenamefont
  {Rachel}}]{Hodge2025DynamicHybridization}%
  \BibitemOpen
  \bibfield  {author} {\bibinfo {author} {\bibfnamefont {T.}~\bibnamefont
  {Hodge}}, \bibinfo {author} {\bibfnamefont {E.}~\bibnamefont {Mascot}},
  \bibinfo {author} {\bibfnamefont {D.}~\bibnamefont {Crawford}},\ and\
  \bibinfo {author} {\bibfnamefont {S.}~\bibnamefont {Rachel}},\ }\bibfield
  {title} {\bibinfo {title} {Characterizing dynamic hybridization of {Majorana}
  zero modes for universal quantum computing},\ }\href
  {https://doi.org/10.1103/PhysRevLett.134.096601} {\bibfield  {journal}
  {\bibinfo  {journal} {Phys. Rev. Lett.}\ }\textbf {\bibinfo {volume} {134}},\
  \bibinfo {pages} {096601} (\bibinfo {year} {2025})}\BibitemShut {NoStop}%
\bibitem [{\citenamefont {Nitsch}\ \emph {et~al.}(2026)\citenamefont {Nitsch},
  \citenamefont {Svensson}, \citenamefont {Samuelson}, \citenamefont
  {Nestmann}, \citenamefont {Danon}, \citenamefont {Flensberg}, \citenamefont
  {Seoane~Souto},\ and\ \citenamefont {Leijnse}}]{Nitsch2026Imperfect}%
  \BibitemOpen
  \bibfield  {author} {\bibinfo {author} {\bibfnamefont {M.}~\bibnamefont
  {Nitsch}}, \bibinfo {author} {\bibfnamefont {V.}~\bibnamefont {Svensson}},
  \bibinfo {author} {\bibfnamefont {W.}~\bibnamefont {Samuelson}}, \bibinfo
  {author} {\bibfnamefont {K.}~\bibnamefont {Nestmann}}, \bibinfo {author}
  {\bibfnamefont {J.}~\bibnamefont {Danon}}, \bibinfo {author} {\bibfnamefont
  {K.}~\bibnamefont {Flensberg}}, \bibinfo {author} {\bibfnamefont
  {R.}~\bibnamefont {Seoane~Souto}},\ and\ \bibinfo {author} {\bibfnamefont
  {M.}~\bibnamefont {Leijnse}},\ }\bibfield  {title} {\bibinfo {title}
  {Adiabatic non-{Abelian} braiding of imperfect {Majorana} bound states},\
  }\href {https://doi.org/10.1103/3vcb-pxp6} {\bibfield  {journal} {\bibinfo
  {journal} {Phys. Rev. B}\ }\textbf {\bibinfo {volume} {113}},\ \bibinfo
  {pages} {L201408} (\bibinfo {year} {2026})}\BibitemShut {NoStop}%
\bibitem [{\citenamefont {Scheppe}\ and\ \citenamefont
  {Pak}(2026)}]{Scheppe2026FiniteTime}%
  \BibitemOpen
  \bibfield  {author} {\bibinfo {author} {\bibfnamefont {A.~D.}\ \bibnamefont
  {Scheppe}}\ and\ \bibinfo {author} {\bibfnamefont {M.~V.}\ \bibnamefont
  {Pak}},\ }\bibfield  {title} {\bibinfo {title} {Finite-time braiding dynamics
  within topological nanowire qubits},\ }\href
  {https://doi.org/10.1063/5.0332814} {\bibfield  {journal} {\bibinfo
  {journal} {APL Quantum}\ }\textbf {\bibinfo {volume} {3}},\ \bibinfo {pages}
  {036109} (\bibinfo {year} {2026})}\BibitemShut {NoStop}%
\bibitem [{\citenamefont {Buss}\ \emph {et~al.}(2026)\citenamefont {Buss},
  \citenamefont {Bedow}, \citenamefont {Gupta},\ and\ \citenamefont
  {Morr}}]{Buss2026VortexCoreBraiding}%
  \BibitemOpen
  \bibfield  {author} {\bibinfo {author} {\bibfnamefont {M.}~\bibnamefont
  {Buss}}, \bibinfo {author} {\bibfnamefont {J.}~\bibnamefont {Bedow}},
  \bibinfo {author} {\bibfnamefont {P.}~\bibnamefont {Gupta}},\ and\ \bibinfo
  {author} {\bibfnamefont {D.~K.}\ \bibnamefont {Morr}},\ }\bibfield  {title}
  {\bibinfo {title} {Braiding of {Majorana} zero modes in vortex cores},\
  }\href {https://doi.org/10.1103/t264-dq2z} {\bibfield  {journal} {\bibinfo
  {journal} {Phys. Rev. B}\ }\textbf {\bibinfo {volume} {113}},\ \bibinfo
  {pages} {L060506} (\bibinfo {year} {2026})}\BibitemShut {NoStop}%
\bibitem [{\citenamefont {Peeters}\ \emph {et~al.}(2026)\citenamefont
  {Peeters}, \citenamefont {Hodge},\ and\ \citenamefont
  {Rachel}}]{Peeters2026NegativeHybridization}%
  \BibitemOpen
  \bibfield  {author} {\bibinfo {author} {\bibfnamefont {C.}~\bibnamefont
  {Peeters}}, \bibinfo {author} {\bibfnamefont {T.}~\bibnamefont {Hodge}},\
  and\ \bibinfo {author} {\bibfnamefont {S.}~\bibnamefont {Rachel}},\
  }\bibfield  {title} {\bibinfo {title} {Negative hybridization: A potential
  cure for braiding with imperfect {Majorana} modes},\ }\href
  {https://doi.org/10.1103/fqyv-r35f} {\bibfield  {journal} {\bibinfo
  {journal} {Phys. Rev. Res.}\ }\textbf {\bibinfo {volume} {8}},\ \bibinfo
  {pages} {L032032} (\bibinfo {year} {2026})}\BibitemShut {NoStop}%
\bibitem [{\citenamefont {Yu}\ \emph {et~al.}(2025)\citenamefont {Yu},
  \citenamefont {Zhao},\ and\ \citenamefont {Gong}}]{Yu2025Nonadiabatic}%
  \BibitemOpen
  \bibfield  {author} {\bibinfo {author} {\bibfnamefont {F.}~\bibnamefont
  {Yu}}, \bibinfo {author} {\bibfnamefont {P.~Z.}\ \bibnamefont {Zhao}},\ and\
  \bibinfo {author} {\bibfnamefont {J.}~\bibnamefont {Gong}},\ }\bibfield
  {title} {\bibinfo {title} {Nonadiabatic braiding of {Majorana} modes},\
  }\href {https://doi.org/10.1103/kfwb-71wf} {\bibfield  {journal} {\bibinfo
  {journal} {Phys. Rev. B}\ }\textbf {\bibinfo {volume} {112}},\ \bibinfo
  {pages} {L121401} (\bibinfo {year} {2025})}\BibitemShut {NoStop}%
\bibitem [{\citenamefont {Rudner}\ \emph {et~al.}(2013)\citenamefont {Rudner},
  \citenamefont {Lindner}, \citenamefont {Berg},\ and\ \citenamefont
  {Levin}}]{Rudner2013}%
  \BibitemOpen
  \bibfield  {author} {\bibinfo {author} {\bibfnamefont {M.~S.}\ \bibnamefont
  {Rudner}}, \bibinfo {author} {\bibfnamefont {N.~H.}\ \bibnamefont {Lindner}},
  \bibinfo {author} {\bibfnamefont {E.}~\bibnamefont {Berg}},\ and\ \bibinfo
  {author} {\bibfnamefont {M.}~\bibnamefont {Levin}},\ }\bibfield  {title}
  {\bibinfo {title} {Anomalous edge states and the bulk-edge correspondence for
  periodically driven two-dimensional systems},\ }\href
  {https://doi.org/10.1103/PhysRevX.3.031005} {\bibfield  {journal} {\bibinfo
  {journal} {Phys. Rev. X}\ }\textbf {\bibinfo {volume} {3}},\ \bibinfo {pages}
  {031005} (\bibinfo {year} {2013})}\BibitemShut {NoStop}%
\bibitem [{\citenamefont {Nathan}\ and\ \citenamefont
  {Rudner}(2015)}]{NathanRudner2015}%
  \BibitemOpen
  \bibfield  {author} {\bibinfo {author} {\bibfnamefont {F.}~\bibnamefont
  {Nathan}}\ and\ \bibinfo {author} {\bibfnamefont {M.~S.}\ \bibnamefont
  {Rudner}},\ }\bibfield  {title} {\bibinfo {title} {Topological singularities
  and the general classification of {Floquet}–{Bloch} systems},\ }\href
  {https://doi.org/10.1088/1367-2630/17/12/125014} {\bibfield  {journal}
  {\bibinfo  {journal} {New J. Phys.}\ }\textbf {\bibinfo {volume} {17}},\
  \bibinfo {pages} {125014} (\bibinfo {year} {2015})}\BibitemShut {NoStop}%
\bibitem [{\citenamefont {Roy}\ and\ \citenamefont
  {Harper}(2017)}]{RoyHarper2017}%
  \BibitemOpen
  \bibfield  {author} {\bibinfo {author} {\bibfnamefont {R.}~\bibnamefont
  {Roy}}\ and\ \bibinfo {author} {\bibfnamefont {F.}~\bibnamefont {Harper}},\
  }\bibfield  {title} {\bibinfo {title} {Periodic table for {Floquet}
  topological insulators},\ }\href {https://doi.org/10.1103/PhysRevB.96.155118}
  {\bibfield  {journal} {\bibinfo  {journal} {Phys. Rev. B}\ }\textbf {\bibinfo
  {volume} {96}},\ \bibinfo {pages} {155118} (\bibinfo {year}
  {2017})}\BibitemShut {NoStop}%
\bibitem [{\citenamefont {Braun}\ \emph {et~al.}(2024)\citenamefont {Braun},
  \citenamefont {Saint-Jalm}, \citenamefont {Hesse}, \citenamefont {Arceri},
  \citenamefont {Bloch},\ and\ \citenamefont
  {Aidelsburger}}]{Braun2024FloquetEdges}%
  \BibitemOpen
  \bibfield  {author} {\bibinfo {author} {\bibfnamefont {C.}~\bibnamefont
  {Braun}}, \bibinfo {author} {\bibfnamefont {R.}~\bibnamefont {Saint-Jalm}},
  \bibinfo {author} {\bibfnamefont {A.}~\bibnamefont {Hesse}}, \bibinfo
  {author} {\bibfnamefont {J.}~\bibnamefont {Arceri}}, \bibinfo {author}
  {\bibfnamefont {I.}~\bibnamefont {Bloch}},\ and\ \bibinfo {author}
  {\bibfnamefont {M.}~\bibnamefont {Aidelsburger}},\ }\bibfield  {title}
  {\bibinfo {title} {Real-space detection and manipulation of topological edge
  modes with ultracold atoms},\ }\href
  {https://doi.org/10.1038/s41567-024-02506-z} {\bibfield  {journal} {\bibinfo
  {journal} {Nat. Phys.}\ }\textbf {\bibinfo {volume} {20}},\ \bibinfo {pages}
  {1306} (\bibinfo {year} {2024})}\BibitemShut {NoStop}%
\bibitem [{\citenamefont {Will}\ \emph {et~al.}(2025)\citenamefont {Will},
  \citenamefont {Cochran}, \citenamefont {Rosenberg}, \citenamefont {Jobst},
  \citenamefont {Eassa}, \citenamefont {Roushan}, \citenamefont {Knap},
  \citenamefont {Gammon-Smith},\ and\ \citenamefont
  {Pollmann}}]{Will2025FloquetProcessor}%
  \BibitemOpen
  \bibfield  {author} {\bibinfo {author} {\bibfnamefont {M.}~\bibnamefont
  {Will}}, \bibinfo {author} {\bibfnamefont {T.~A.}\ \bibnamefont {Cochran}},
  \bibinfo {author} {\bibfnamefont {E.}~\bibnamefont {Rosenberg}}, \bibinfo
  {author} {\bibfnamefont {B.}~\bibnamefont {Jobst}}, \bibinfo {author}
  {\bibfnamefont {N.~M.}\ \bibnamefont {Eassa}}, \bibinfo {author}
  {\bibfnamefont {P.}~\bibnamefont {Roushan}}, \bibinfo {author} {\bibfnamefont
  {M.}~\bibnamefont {Knap}}, \bibinfo {author} {\bibfnamefont {A.}~\bibnamefont
  {Gammon-Smith}},\ and\ \bibinfo {author} {\bibfnamefont {F.}~\bibnamefont
  {Pollmann}},\ }\bibfield  {title} {\bibinfo {title} {Probing non-equilibrium
  topological order on a quantum processor},\ }\href
  {https://doi.org/10.1038/s41586-025-09456-3} {\bibfield  {journal} {\bibinfo
  {journal} {Nature}\ }\textbf {\bibinfo {volume} {645}},\ \bibinfo {pages}
  {348} (\bibinfo {year} {2025})}\BibitemShut {NoStop}%
\bibitem [{\citenamefont {Jiang}\ \emph {et~al.}(2011)\citenamefont {Jiang},
  \citenamefont {Kitagawa}, \citenamefont {Alicea}, \citenamefont {Akhmerov},
  \citenamefont {Pekker}, \citenamefont {Refael}, \citenamefont {Cirac},
  \citenamefont {Demler}, \citenamefont {Lukin},\ and\ \citenamefont
  {Zoller}}]{Jiang2011}%
  \BibitemOpen
  \bibfield  {author} {\bibinfo {author} {\bibfnamefont {L.}~\bibnamefont
  {Jiang}}, \bibinfo {author} {\bibfnamefont {T.}~\bibnamefont {Kitagawa}},
  \bibinfo {author} {\bibfnamefont {J.}~\bibnamefont {Alicea}}, \bibinfo
  {author} {\bibfnamefont {A.~R.}\ \bibnamefont {Akhmerov}}, \bibinfo {author}
  {\bibfnamefont {D.}~\bibnamefont {Pekker}}, \bibinfo {author} {\bibfnamefont
  {G.}~\bibnamefont {Refael}}, \bibinfo {author} {\bibfnamefont {J.~I.}\
  \bibnamefont {Cirac}}, \bibinfo {author} {\bibfnamefont {E.}~\bibnamefont
  {Demler}}, \bibinfo {author} {\bibfnamefont {M.~D.}\ \bibnamefont {Lukin}},\
  and\ \bibinfo {author} {\bibfnamefont {P.}~\bibnamefont {Zoller}},\
  }\bibfield  {title} {\bibinfo {title} {{Majorana} fermions in equilibrium and
  in driven cold-atom quantum wires},\ }\href
  {https://doi.org/10.1103/PhysRevLett.106.220402} {\bibfield  {journal}
  {\bibinfo  {journal} {Phys. Rev. Lett.}\ }\textbf {\bibinfo {volume} {106}},\
  \bibinfo {pages} {220402} (\bibinfo {year} {2011})}\BibitemShut {NoStop}%
\bibitem [{\citenamefont {Thakurathi}\ \emph {et~al.}(2013)\citenamefont
  {Thakurathi}, \citenamefont {Patel}, \citenamefont {Sen},\ and\ \citenamefont
  {Dutta}}]{Thakurathi2013}%
  \BibitemOpen
  \bibfield  {author} {\bibinfo {author} {\bibfnamefont {M.}~\bibnamefont
  {Thakurathi}}, \bibinfo {author} {\bibfnamefont {A.~A.}\ \bibnamefont
  {Patel}}, \bibinfo {author} {\bibfnamefont {D.}~\bibnamefont {Sen}},\ and\
  \bibinfo {author} {\bibfnamefont {A.}~\bibnamefont {Dutta}},\ }\bibfield
  {title} {\bibinfo {title} {{Floquet} generation of {Majorana} end modes and
  topological invariants},\ }\href {https://doi.org/10.1103/PhysRevB.88.155133}
  {\bibfield  {journal} {\bibinfo  {journal} {Phys. Rev. B}\ }\textbf {\bibinfo
  {volume} {88}},\ \bibinfo {pages} {155133} (\bibinfo {year}
  {2013})}\BibitemShut {NoStop}%
\bibitem [{\citenamefont {Kundu}\ and\ \citenamefont
  {Seradjeh}(2013)}]{Kundu2013}%
  \BibitemOpen
  \bibfield  {author} {\bibinfo {author} {\bibfnamefont {A.}~\bibnamefont
  {Kundu}}\ and\ \bibinfo {author} {\bibfnamefont {B.}~\bibnamefont
  {Seradjeh}},\ }\bibfield  {title} {\bibinfo {title} {Transport signatures of
  {Floquet} {Majorana} fermions in driven topological superconductors},\ }\href
  {https://doi.org/10.1103/PhysRevLett.111.136402} {\bibfield  {journal}
  {\bibinfo  {journal} {Phys. Rev. Lett.}\ }\textbf {\bibinfo {volume} {111}},\
  \bibinfo {pages} {136402} (\bibinfo {year} {2013})}\BibitemShut {NoStop}%
\bibitem [{\citenamefont {Po}\ \emph {et~al.}(2017)\citenamefont {Po},
  \citenamefont {Fidkowski}, \citenamefont {Vishwanath},\ and\ \citenamefont
  {Potter}}]{Po2017Radical}%
  \BibitemOpen
  \bibfield  {author} {\bibinfo {author} {\bibfnamefont {H.~C.}\ \bibnamefont
  {Po}}, \bibinfo {author} {\bibfnamefont {L.}~\bibnamefont {Fidkowski}},
  \bibinfo {author} {\bibfnamefont {A.}~\bibnamefont {Vishwanath}},\ and\
  \bibinfo {author} {\bibfnamefont {A.~C.}\ \bibnamefont {Potter}},\ }\bibfield
   {title} {\bibinfo {title} {Radical chiral {Floquet} phases in a periodically
  driven {Kitaev} model and beyond},\ }\href
  {https://doi.org/10.1103/PhysRevB.96.245116} {\bibfield  {journal} {\bibinfo
  {journal} {Phys. Rev. B}\ }\textbf {\bibinfo {volume} {96}},\ \bibinfo
  {pages} {245116} (\bibinfo {year} {2017})}\BibitemShut {NoStop}%
\bibitem [{\citenamefont {Fulga}\ \emph {et~al.}(2019)\citenamefont {Fulga},
  \citenamefont {Maksymenko}, \citenamefont {Rieder}, \citenamefont {Lindner},\
  and\ \citenamefont {Berg}}]{Fulga2019FloquetKitaev}%
  \BibitemOpen
  \bibfield  {author} {\bibinfo {author} {\bibfnamefont {I.~C.}\ \bibnamefont
  {Fulga}}, \bibinfo {author} {\bibfnamefont {M.}~\bibnamefont {Maksymenko}},
  \bibinfo {author} {\bibfnamefont {M.~T.}\ \bibnamefont {Rieder}}, \bibinfo
  {author} {\bibfnamefont {N.~H.}\ \bibnamefont {Lindner}},\ and\ \bibinfo
  {author} {\bibfnamefont {E.}~\bibnamefont {Berg}},\ }\bibfield  {title}
  {\bibinfo {title} {Topology and localization of a periodically driven
  {Kitaev} model},\ }\href {https://doi.org/10.1103/PhysRevB.99.235408}
  {\bibfield  {journal} {\bibinfo  {journal} {Phys. Rev. B}\ }\textbf {\bibinfo
  {volume} {99}},\ \bibinfo {pages} {235408} (\bibinfo {year}
  {2019})}\BibitemShut {NoStop}%
\bibitem [{\citenamefont {Kalinowski}\ \emph {et~al.}(2023)\citenamefont
  {Kalinowski}, \citenamefont {Maskara},\ and\ \citenamefont
  {Lukin}}]{Kalinowski2023}%
  \BibitemOpen
  \bibfield  {author} {\bibinfo {author} {\bibfnamefont {M.}~\bibnamefont
  {Kalinowski}}, \bibinfo {author} {\bibfnamefont {N.}~\bibnamefont
  {Maskara}},\ and\ \bibinfo {author} {\bibfnamefont {M.~D.}\ \bibnamefont
  {Lukin}},\ }\bibfield  {title} {\bibinfo {title} {Non-{Abelian} {Floquet}
  spin liquids in a digital {Rydberg} simulator},\ }\href
  {https://doi.org/10.1103/PhysRevX.13.031008} {\bibfield  {journal} {\bibinfo
  {journal} {Phys. Rev. X}\ }\textbf {\bibinfo {volume} {13}},\ \bibinfo
  {pages} {031008} (\bibinfo {year} {2023})}\BibitemShut {NoStop}%
\bibitem [{\citenamefont {Petiziol}(2024)}]{Petiziol2024}%
  \BibitemOpen
  \bibfield  {author} {\bibinfo {author} {\bibfnamefont {F.}~\bibnamefont
  {Petiziol}},\ }\bibfield  {title} {\bibinfo {title} {Non-{Abelian} anyons in
  periodically driven {Abelian} spin liquids},\ }\href
  {https://doi.org/10.1103/PhysRevLett.133.036601} {\bibfield  {journal}
  {\bibinfo  {journal} {Phys. Rev. Lett.}\ }\textbf {\bibinfo {volume} {133}},\
  \bibinfo {pages} {036601} (\bibinfo {year} {2024})}\BibitemShut {NoStop}%
\bibitem [{\citenamefont {Novi{\ifmmode \check{c}\else \v{c}\fi{}}enko}\ and\
  \citenamefont {Juzeli{\ifmmode \bar{u}\else
  \={u}\fi{}}nas}(2019)}]{Novicenko2019Geometric}%
  \BibitemOpen
  \bibfield  {author} {\bibinfo {author} {\bibfnamefont {V.}~\bibnamefont
  {Novi{\ifmmode \check{c}\else \v{c}\fi{}}enko}}\ and\ \bibinfo {author}
  {\bibfnamefont {G.}~\bibnamefont {Juzeli{\ifmmode \bar{u}\else
  \={u}\fi{}}nas}},\ }\bibfield  {title} {\bibinfo {title} {{Non}-{Abelian}
  geometric phases in periodically driven systems},\ }\href
  {https://doi.org/10.1103/PhysRevA.100.012127} {\bibfield  {journal} {\bibinfo
   {journal} {Phys. Rev. A}\ }\textbf {\bibinfo {volume} {100}},\ \bibinfo
  {pages} {012127} (\bibinfo {year} {2019})}\BibitemShut {NoStop}%
\bibitem [{\citenamefont {Liu}\ \emph {et~al.}(2013)\citenamefont {Liu},
  \citenamefont {Levchenko},\ and\ \citenamefont {Baranger}}]{Liu2013Floquet}%
  \BibitemOpen
  \bibfield  {author} {\bibinfo {author} {\bibfnamefont {D.~E.}\ \bibnamefont
  {Liu}}, \bibinfo {author} {\bibfnamefont {A.}~\bibnamefont {Levchenko}},\
  and\ \bibinfo {author} {\bibfnamefont {H.~U.}\ \bibnamefont {Baranger}},\
  }\bibfield  {title} {\bibinfo {title} {{Floquet} {Majorana} fermions for
  topological qubits in superconducting devices and cold-atom systems},\ }\href
  {https://doi.org/10.1103/PhysRevLett.111.047002} {\bibfield  {journal}
  {\bibinfo  {journal} {Phys. Rev. Lett.}\ }\textbf {\bibinfo {volume} {111}},\
  \bibinfo {pages} {047002} (\bibinfo {year} {2013})}\BibitemShut {NoStop}%
\bibitem [{\citenamefont {Bomantara}\ and\ \citenamefont
  {Gong}(2018)}]{Bomantara2018TimeCrystal}%
  \BibitemOpen
  \bibfield  {author} {\bibinfo {author} {\bibfnamefont {R.~W.}\ \bibnamefont
  {Bomantara}}\ and\ \bibinfo {author} {\bibfnamefont {J.}~\bibnamefont
  {Gong}},\ }\bibfield  {title} {\bibinfo {title} {Simulation of non-{Abelian}
  braiding in {Majorana} time crystals},\ }\href
  {https://doi.org/10.1103/PhysRevLett.120.230405} {\bibfield  {journal}
  {\bibinfo  {journal} {Phys. Rev. Lett.}\ }\textbf {\bibinfo {volume} {120}},\
  \bibinfo {pages} {230405} (\bibinfo {year} {2018})}\BibitemShut {NoStop}%
\bibitem [{\citenamefont {Bauer}\ \emph {et~al.}(2019)\citenamefont {Bauer},
  \citenamefont {Pereg-Barnea}, \citenamefont {Karzig}, \citenamefont {Rieder},
  \citenamefont {Refael}, \citenamefont {Berg},\ and\ \citenamefont
  {Oreg}}]{Bauer2019}%
  \BibitemOpen
  \bibfield  {author} {\bibinfo {author} {\bibfnamefont {B.}~\bibnamefont
  {Bauer}}, \bibinfo {author} {\bibfnamefont {T.}~\bibnamefont {Pereg-Barnea}},
  \bibinfo {author} {\bibfnamefont {T.}~\bibnamefont {Karzig}}, \bibinfo
  {author} {\bibfnamefont {M.-T.}\ \bibnamefont {Rieder}}, \bibinfo {author}
  {\bibfnamefont {G.}~\bibnamefont {Refael}}, \bibinfo {author} {\bibfnamefont
  {E.}~\bibnamefont {Berg}},\ and\ \bibinfo {author} {\bibfnamefont
  {Y.}~\bibnamefont {Oreg}},\ }\bibfield  {title} {\bibinfo {title}
  {Topologically protected braiding in a single wire using {Floquet} {Majorana}
  modes},\ }\href {https://doi.org/10.1103/PhysRevB.100.041102} {\bibfield
  {journal} {\bibinfo  {journal} {Phys. Rev. B}\ }\textbf {\bibinfo {volume}
  {100}},\ \bibinfo {pages} {041102(R)} (\bibinfo {year} {2019})}\BibitemShut
  {NoStop}%
\bibitem [{\citenamefont {Bomantara}\ and\ \citenamefont
  {Gong}(2020)}]{Bomantara2020}%
  \BibitemOpen
  \bibfield  {author} {\bibinfo {author} {\bibfnamefont {R.~W.}\ \bibnamefont
  {Bomantara}}\ and\ \bibinfo {author} {\bibfnamefont {J.}~\bibnamefont
  {Gong}},\ }\bibfield  {title} {\bibinfo {title} {Measurement-only quantum
  computation with {Floquet} {Majorana} corner modes},\ }\href
  {https://doi.org/10.1103/PhysRevB.101.085401} {\bibfield  {journal} {\bibinfo
   {journal} {Phys. Rev. B}\ }\textbf {\bibinfo {volume} {101}},\ \bibinfo
  {pages} {085401} (\bibinfo {year} {2020})}\BibitemShut {NoStop}%
\bibitem [{\citenamefont {Matthies}\ \emph {et~al.}(2022)\citenamefont
  {Matthies}, \citenamefont {Park}, \citenamefont {Berg},\ and\ \citenamefont
  {Rosch}}]{Matthies2022}%
  \BibitemOpen
  \bibfield  {author} {\bibinfo {author} {\bibfnamefont {A.}~\bibnamefont
  {Matthies}}, \bibinfo {author} {\bibfnamefont {J.}~\bibnamefont {Park}},
  \bibinfo {author} {\bibfnamefont {E.}~\bibnamefont {Berg}},\ and\ \bibinfo
  {author} {\bibfnamefont {A.}~\bibnamefont {Rosch}},\ }\bibfield  {title}
  {\bibinfo {title} {Stability of {Floquet} {Majorana} box qubits},\ }\href
  {https://doi.org/10.1103/PhysRevLett.128.127702} {\bibfield  {journal}
  {\bibinfo  {journal} {Phys. Rev. Lett.}\ }\textbf {\bibinfo {volume} {128}},\
  \bibinfo {pages} {127702} (\bibinfo {year} {2022})}\BibitemShut {NoStop}%
\bibitem [{\citenamefont {{Tenenbaum Katan}}\ and\ \citenamefont
  {Podolsky}(2013)}]{TenenbaumKatan2013Modulated}%
  \BibitemOpen
  \bibfield  {author} {\bibinfo {author} {\bibfnamefont {Y.}~\bibnamefont
  {{Tenenbaum Katan}}}\ and\ \bibinfo {author} {\bibfnamefont {D.}~\bibnamefont
  {Podolsky}},\ }\bibfield  {title} {\bibinfo {title} {{Modulated Floquet
  Topological Insulators}},\ }\href
  {https://doi.org/10.1103/PhysRevLett.110.016802} {\bibfield  {journal}
  {\bibinfo  {journal} {Phys. Rev. Lett.}\ }\textbf {\bibinfo {volume} {110}},\
  \bibinfo {pages} {016802} (\bibinfo {year} {2013})}\BibitemShut {NoStop}%
\bibitem [{\citenamefont {Kishony}\ \emph {et~al.}(2025)\citenamefont
  {Kishony}, \citenamefont {Grossman}, \citenamefont {Lindner}, \citenamefont
  {Rudner},\ and\ \citenamefont {Berg}}]{Kishony2025}%
  \BibitemOpen
  \bibfield  {author} {\bibinfo {author} {\bibfnamefont {G.}~\bibnamefont
  {Kishony}}, \bibinfo {author} {\bibfnamefont {O.}~\bibnamefont {Grossman}},
  \bibinfo {author} {\bibfnamefont {N.}~\bibnamefont {Lindner}}, \bibinfo
  {author} {\bibfnamefont {M.}~\bibnamefont {Rudner}},\ and\ \bibinfo {author}
  {\bibfnamefont {E.}~\bibnamefont {Berg}},\ }\bibfield  {title} {\bibinfo
  {title} {Topological excitations at time vortices in periodically driven
  systems},\ }\href {https://doi.org/10.1038/s41535-025-00745-8} {\bibfield
  {journal} {\bibinfo  {journal} {npj Quantum Mater.}\ }\textbf {\bibinfo
  {volume} {10}},\ \bibinfo {pages} {28} (\bibinfo {year} {2025})}\BibitemShut
  {NoStop}%
\bibitem [{\citenamefont {Kitaev}(2006)}]{Kitaev2006}%
  \BibitemOpen
  \bibfield  {author} {\bibinfo {author} {\bibfnamefont {A.}~\bibnamefont
  {Kitaev}},\ }\bibfield  {title} {\bibinfo {title} {Anyons in an exactly
  solved model and beyond},\ }\href {https://doi.org/10.1016/j.aop.2005.10.005}
  {\bibfield  {journal} {\bibinfo  {journal} {Ann. Phys. (N.Y.)}\ }\textbf
  {\bibinfo {volume} {321}},\ \bibinfo {pages} {2} (\bibinfo {year}
  {2006})}\BibitemShut {NoStop}%
\bibitem [{\citenamefont {Kato}(1950)}]{Kato1950}%
  \BibitemOpen
  \bibfield  {author} {\bibinfo {author} {\bibfnamefont {T.}~\bibnamefont
  {Kato}},\ }\bibfield  {title} {\bibinfo {title} {On the adiabatic theorem of
  quantum mechanics},\ }\href {https://doi.org/10.1143/JPSJ.5.435} {\bibfield
  {journal} {\bibinfo  {journal} {J. Phys. Soc. Jpn.}\ }\textbf {\bibinfo
  {volume} {5}},\ \bibinfo {pages} {435} (\bibinfo {year} {1950})}\BibitemShut
  {NoStop}%
\bibitem [{\citenamefont {Wilczek}\ and\ \citenamefont
  {Zee}(1984)}]{WilczekZee1984}%
  \BibitemOpen
  \bibfield  {author} {\bibinfo {author} {\bibfnamefont {F.}~\bibnamefont
  {Wilczek}}\ and\ \bibinfo {author} {\bibfnamefont {A.}~\bibnamefont {Zee}},\
  }\bibfield  {title} {\bibinfo {title} {Appearance of gauge structure in
  simple dynamical systems},\ }\href
  {https://doi.org/10.1103/PhysRevLett.52.2111} {\bibfield  {journal} {\bibinfo
   {journal} {Phys. Rev. Lett.}\ }\textbf {\bibinfo {volume} {52}},\ \bibinfo
  {pages} {2111} (\bibinfo {year} {1984})}\BibitemShut {NoStop}%
\bibitem [{\citenamefont {Higham}(1986)}]{Higham1986}%
  \BibitemOpen
  \bibfield  {author} {\bibinfo {author} {\bibfnamefont {N.~J.}\ \bibnamefont
  {Higham}},\ }\bibfield  {title} {\bibinfo {title} {Computing the polar
  decomposition---with applications},\ }\href {https://doi.org/10.1137/0907079}
  {\bibfield  {journal} {\bibinfo  {journal} {SIAM J. Sci. Stat. Comput.}\
  }\textbf {\bibinfo {volume} {7}},\ \bibinfo {pages} {1160} (\bibinfo {year}
  {1986})}\BibitemShut {NoStop}%
\bibitem [{\citenamefont {Jozsa}\ and\ \citenamefont
  {Miyake}(2008)}]{JozsaMiyake2008}%
  \BibitemOpen
  \bibfield  {author} {\bibinfo {author} {\bibfnamefont {R.}~\bibnamefont
  {Jozsa}}\ and\ \bibinfo {author} {\bibfnamefont {A.}~\bibnamefont {Miyake}},\
  }\bibfield  {title} {\bibinfo {title} {Matchgates and classical simulation of
  quantum circuits},\ }\href {https://doi.org/10.1098/rspa.2008.0189}
  {\bibfield  {journal} {\bibinfo  {journal} {Proc. R. Soc. A}\ }\textbf
  {\bibinfo {volume} {464}},\ \bibinfo {pages} {3089} (\bibinfo {year}
  {2008})}\BibitemShut {NoStop}%
\bibitem [{\citenamefont {Helsen}\ \emph {et~al.}(2022)\citenamefont {Helsen},
  \citenamefont {Nezami}, \citenamefont {Reagor},\ and\ \citenamefont
  {Walter}}]{HelsenEtAl2022}%
  \BibitemOpen
  \bibfield  {author} {\bibinfo {author} {\bibfnamefont {J.}~\bibnamefont
  {Helsen}}, \bibinfo {author} {\bibfnamefont {S.}~\bibnamefont {Nezami}},
  \bibinfo {author} {\bibfnamefont {M.}~\bibnamefont {Reagor}},\ and\ \bibinfo
  {author} {\bibfnamefont {M.}~\bibnamefont {Walter}},\ }\bibfield  {title}
  {\bibinfo {title} {Matchgate benchmarking: {S}calable benchmarking of a
  continuous family of many-qubit gates},\ }\href
  {https://doi.org/10.22331/q-2022-02-21-657} {\bibfield  {journal} {\bibinfo
  {journal} {{Quantum}}\ }\textbf {\bibinfo {volume} {6}},\ \bibinfo {pages}
  {657} (\bibinfo {year} {2022})}\BibitemShut {NoStop}%
\bibitem [{SM()}]{SM}%
  \BibitemOpen
  \href@noop {} {}\bibinfo {note} {See Supplementary Material at [URL will be
  inserted by publisher] for the full model and drive protocol, bulk-topology
  and quasienergy-gap convergence, construction and localization of the
  Majorana-$\pi$ defect subspace, projector-based Kato transport and
  inverse-braid controls, the fixed-parity logical mapping, finite-time
  propagation and convergence tests, the test at an intermediate vortex
  separation, the Kato-frame local-generator theory, timing- and
  path-perturbation analyses; it also includes
  Refs.{\,}[\onlinecite{Ivanov2001,Posske2020,
  Hodge2025DynamicHybridization,Nitsch2026Imperfect,
  Peeters2026NegativeHybridization,Rudner2013,
  Kishony2025,Kato1950,WilczekZee1984,Higham1986,
  Magnus1954,Blanes2009,Cheng2011Nonadiabatic,
  Frey2026Measurements,Tanaka2011Discrete,
  Rigolin2010Degenerate,Weinberg2017Floquet,Costa2022Discrete}]}\BibitemShut
  {NoStop}%
\bibitem [{\citenamefont {Schindler}\ and\ \citenamefont
  {Bukov}(2025)}]{Schindler2025Geometric}%
  \BibitemOpen
  \bibfield  {author} {\bibinfo {author} {\bibfnamefont {P.~M.}\ \bibnamefont
  {Schindler}}\ and\ \bibinfo {author} {\bibfnamefont {M.}~\bibnamefont
  {Bukov}},\ }\bibfield  {title} {\bibinfo {title} {Geometric {Floquet}
  theory},\ }\href {https://doi.org/10.1103/7l91-gw77} {\bibfield  {journal}
  {\bibinfo  {journal} {Phys. Rev. X}\ }\textbf {\bibinfo {volume} {15}},\
  \bibinfo {pages} {031037} (\bibinfo {year} {2025})}\BibitemShut {NoStop}%
\bibitem [{\citenamefont {Magnus}(1954)}]{Magnus1954}%
  \BibitemOpen
  \bibfield  {author} {\bibinfo {author} {\bibfnamefont {W.}~\bibnamefont
  {Magnus}},\ }\bibfield  {title} {\bibinfo {title} {On the exponential
  solution of differential equations for a linear operator},\ }\href
  {https://doi.org/10.1002/cpa.3160070404} {\bibfield  {journal} {\bibinfo
  {journal} {Comm. Pure Appl. Math.}\ }\textbf {\bibinfo {volume} {7}},\
  \bibinfo {pages} {649} (\bibinfo {year} {1954})}\BibitemShut {NoStop}%
\bibitem [{\citenamefont {Blanes}\ \emph {et~al.}(2009)\citenamefont {Blanes},
  \citenamefont {Casas}, \citenamefont {Oteo},\ and\ \citenamefont
  {Ros}}]{Blanes2009}%
  \BibitemOpen
  \bibfield  {author} {\bibinfo {author} {\bibfnamefont {S.}~\bibnamefont
  {Blanes}}, \bibinfo {author} {\bibfnamefont {F.}~\bibnamefont {Casas}},
  \bibinfo {author} {\bibfnamefont {J.~A.}\ \bibnamefont {Oteo}},\ and\
  \bibinfo {author} {\bibfnamefont {J.}~\bibnamefont {Ros}},\ }\bibfield
  {title} {\bibinfo {title} {The {Magnus} expansion and some of its
  applications},\ }\href {https://doi.org/10.1016/j.physrep.2008.11.001}
  {\bibfield  {journal} {\bibinfo  {journal} {Phys. Rep.}\ }\textbf {\bibinfo
  {volume} {470}},\ \bibinfo {pages} {151} (\bibinfo {year}
  {2009})}\BibitemShut {NoStop}%
\bibitem [{\citenamefont {Badalov}(2026)}]{PR4-BadalovData2026}%
  \BibitemOpen
  \bibfield  {author} {\bibinfo {author} {\bibfnamefont {S.}~\bibnamefont
  {Badalov}},\ }\href {https://doi.org/10.5281/zenodo.24724354} {\bibinfo
  {title} {{Research data and Python figure code for ``Predictive Non-Abelian
  Braiding of Majorana-$\pi$ Time Vortices''}}},\ \bibinfo {howpublished}
  {Version 2.3.0 [Dataset], Zenodo} (\bibinfo {year} {2026})\BibitemShut
  {NoStop}%
\bibitem [{\citenamefont {Cheng}\ \emph {et~al.}(2011)\citenamefont {Cheng},
  \citenamefont {Galitski},\ and\ \citenamefont
  {Das~Sarma}}]{Cheng2011Nonadiabatic}%
  \BibitemOpen
  \bibfield  {author} {\bibinfo {author} {\bibfnamefont {M.}~\bibnamefont
  {Cheng}}, \bibinfo {author} {\bibfnamefont {V.}~\bibnamefont {Galitski}},\
  and\ \bibinfo {author} {\bibfnamefont {S.}~\bibnamefont {Das~Sarma}},\
  }\bibfield  {title} {\bibinfo {title} {Nonadiabatic effects in the braiding
  of non-{Abelian} anyons in topological superconductors},\ }\href
  {https://doi.org/10.1103/PhysRevB.84.104529} {\bibfield  {journal} {\bibinfo
  {journal} {Phys. Rev. B}\ }\textbf {\bibinfo {volume} {84}},\ \bibinfo
  {pages} {104529} (\bibinfo {year} {2011})}\BibitemShut {NoStop}%
\bibitem [{\citenamefont {Frey}\ \emph {et~al.}(2026)\citenamefont {Frey},
  \citenamefont {Hodge}, \citenamefont {Mascot},\ and\ \citenamefont
  {Rachel}}]{Frey2026Measurements}%
  \BibitemOpen
  \bibfield  {author} {\bibinfo {author} {\bibfnamefont {P.}~\bibnamefont
  {Frey}}, \bibinfo {author} {\bibfnamefont {T.}~\bibnamefont {Hodge}},
  \bibinfo {author} {\bibfnamefont {E.}~\bibnamefont {Mascot}},\ and\ \bibinfo
  {author} {\bibfnamefont {S.}~\bibnamefont {Rachel}},\ }\bibfield  {title}
  {\bibinfo {title} {{Majorana} braiding simulations with projective
  measurements},\ }\href {https://doi.org/10.1103/hd7m-894w} {\bibfield
  {journal} {\bibinfo  {journal} {Phys. Rev. B}\ }\textbf {\bibinfo {volume}
  {113}},\ \bibinfo {pages} {115153} (\bibinfo {year} {2026})}\BibitemShut
  {NoStop}%
\bibitem [{\citenamefont {Tanaka}(2011)}]{Tanaka2011Discrete}%
  \BibitemOpen
  \bibfield  {author} {\bibinfo {author} {\bibfnamefont {A.}~\bibnamefont
  {Tanaka}},\ }\bibfield  {title} {\bibinfo {title} {Adiabatic theorem for
  discrete time evolution},\ }\href {https://doi.org/10.1143/JPSJ.80.125002}
  {\bibfield  {journal} {\bibinfo  {journal} {J. Phys. Soc. Jpn.}\ }\textbf
  {\bibinfo {volume} {80}},\ \bibinfo {pages} {125002} (\bibinfo {year}
  {2011})}\BibitemShut {NoStop}%
\bibitem [{\citenamefont {Rigolin}\ and\ \citenamefont
  {Ortiz}(2010)}]{Rigolin2010Degenerate}%
  \BibitemOpen
  \bibfield  {author} {\bibinfo {author} {\bibfnamefont {G.}~\bibnamefont
  {Rigolin}}\ and\ \bibinfo {author} {\bibfnamefont {G.}~\bibnamefont
  {Ortiz}},\ }\bibfield  {title} {\bibinfo {title} {Adiabatic perturbation
  theory and geometric phases for degenerate systems},\ }\href
  {https://doi.org/10.1103/PhysRevLett.104.170406} {\bibfield  {journal}
  {\bibinfo  {journal} {Phys. Rev. Lett.}\ }\textbf {\bibinfo {volume} {104}},\
  \bibinfo {pages} {170406} (\bibinfo {year} {2010})}\BibitemShut {NoStop}%
\bibitem [{\citenamefont {Weinberg}\ \emph {et~al.}(2017)\citenamefont
  {Weinberg}, \citenamefont {Bukov}, \citenamefont {D’Alessio}, \citenamefont
  {Polkovnikov}, \citenamefont {Vajna},\ and\ \citenamefont
  {Kolodrubetz}}]{Weinberg2017Floquet}%
  \BibitemOpen
  \bibfield  {author} {\bibinfo {author} {\bibfnamefont {P.}~\bibnamefont
  {Weinberg}}, \bibinfo {author} {\bibfnamefont {M.}~\bibnamefont {Bukov}},
  \bibinfo {author} {\bibfnamefont {L.}~\bibnamefont {D’Alessio}}, \bibinfo
  {author} {\bibfnamefont {A.}~\bibnamefont {Polkovnikov}}, \bibinfo {author}
  {\bibfnamefont {S.}~\bibnamefont {Vajna}},\ and\ \bibinfo {author}
  {\bibfnamefont {M.}~\bibnamefont {Kolodrubetz}},\ }\bibfield  {title}
  {\bibinfo {title} {Adiabatic perturbation theory and geometry of
  periodically-driven systems},\ }\href
  {https://doi.org/10.1016/j.physrep.2017.05.003} {\bibfield  {journal}
  {\bibinfo  {journal} {Phys. Rep.}\ }\textbf {\bibinfo {volume} {688}},\
  \bibinfo {pages} {1} (\bibinfo {year} {2017})}\BibitemShut {NoStop}%
\bibitem [{\citenamefont {Costa}\ \emph {et~al.}(2022)\citenamefont {Costa},
  \citenamefont {An}, \citenamefont {Sanders}, \citenamefont {Su},
  \citenamefont {Babbush},\ and\ \citenamefont {Berry}}]{Costa2022Discrete}%
  \BibitemOpen
  \bibfield  {author} {\bibinfo {author} {\bibfnamefont {P.~C.~S.}\
  \bibnamefont {Costa}}, \bibinfo {author} {\bibfnamefont {D.}~\bibnamefont
  {An}}, \bibinfo {author} {\bibfnamefont {Y.~R.}\ \bibnamefont {Sanders}},
  \bibinfo {author} {\bibfnamefont {Y.}~\bibnamefont {Su}}, \bibinfo {author}
  {\bibfnamefont {R.}~\bibnamefont {Babbush}},\ and\ \bibinfo {author}
  {\bibfnamefont {D.~W.}\ \bibnamefont {Berry}},\ }\bibfield  {title} {\bibinfo
  {title} {Optimal scaling quantum linear-systems solver via discrete adiabatic
  theorem},\ }\href {https://doi.org/10.1103/PRXQuantum.3.040303} {\bibfield
  {journal} {\bibinfo  {journal} {PRX Quantum}\ }\textbf {\bibinfo {volume}
  {3}},\ \bibinfo {pages} {040303} (\bibinfo {year} {2022})}\BibitemShut
  {NoStop}%
\end{thebibliography}%


\begin{thebibliography}{18}%
\makeatletter
\providecommand \@ifxundefined [1]{%
 \@ifx{#1\undefined}
}%
\providecommand \@ifnum [1]{%
 \ifnum #1\expandafter \@firstoftwo
 \else \expandafter \@secondoftwo
 \fi
}%
\providecommand \@ifx [1]{%
 \ifx #1\expandafter \@firstoftwo
 \else \expandafter \@secondoftwo
 \fi
}%
\providecommand \natexlab [1]{#1}%
\providecommand \enquote  [1]{``#1''}%
\providecommand \bibnamefont  [1]{#1}%
\providecommand \bibfnamefont [1]{#1}%
\providecommand \citenamefont [1]{#1}%
\providecommand \href@noop [0]{\@secondoftwo}%
\providecommand \href [0]{\begingroup \@sanitize@url \@href}%
\providecommand \@href[1]{\@@startlink{#1}\@@href}%
\providecommand \@@href[1]{\endgroup#1\@@endlink}%
\providecommand \@sanitize@url [0]{\catcode `\\12\catcode `\$12\catcode
  `\&12\catcode `\#12\catcode `\^12\catcode `\_12\catcode `\%12\relax}%
\providecommand \@@startlink[1]{}%
\providecommand \@@endlink[0]{}%
\providecommand \url  [0]{\begingroup\@sanitize@url \@url }%
\providecommand \@url [1]{\endgroup\@href {#1}{\urlprefix }}%
\providecommand \urlprefix  [0]{URL }%
\providecommand \Eprint [0]{\href }%
\providecommand \doibase [0]{https://doi.org/}%
\providecommand \selectlanguage [0]{\@gobble}%
\providecommand \bibinfo  [0]{\@secondoftwo}%
\providecommand \bibfield  [0]{\@secondoftwo}%
\providecommand \translation [1]{[#1]}%
\providecommand \BibitemOpen [0]{}%
\providecommand \bibitemStop [0]{}%
\providecommand \bibitemNoStop [0]{.\EOS\space}%
\providecommand \EOS [0]{\spacefactor3000\relax}%
\providecommand \BibitemShut  [1]{\csname bibitem#1\endcsname}%
\let\auto@bib@innerbib\@empty
\bibitem [{\citenamefont {Kishony}\ \emph {et~al.}(2025)\citenamefont
  {Kishony}, \citenamefont {Grossman}, \citenamefont {Lindner}, \citenamefont
  {Rudner},\ and\ \citenamefont {Berg}}]{Kishony2025}%
  \BibitemOpen
  \bibfield  {author} {\bibinfo {author} {\bibfnamefont {G.}~\bibnamefont
  {Kishony}}, \bibinfo {author} {\bibfnamefont {O.}~\bibnamefont {Grossman}},
  \bibinfo {author} {\bibfnamefont {N.}~\bibnamefont {Lindner}}, \bibinfo
  {author} {\bibfnamefont {M.}~\bibnamefont {Rudner}},\ and\ \bibinfo {author}
  {\bibfnamefont {E.}~\bibnamefont {Berg}},\ }\bibfield  {title} {\bibinfo
  {title} {Topological excitations at time vortices in periodically driven
  systems},\ }\href {https://doi.org/10.1038/s41535-025-00745-8} {\bibfield
  {journal} {\bibinfo  {journal} {npj Quantum Mater.}\ }\textbf {\bibinfo
  {volume} {10}},\ \bibinfo {pages} {28} (\bibinfo {year} {2025})}\BibitemShut
  {NoStop}%
\bibitem [{\citenamefont {Rudner}\ \emph {et~al.}(2013)\citenamefont {Rudner},
  \citenamefont {Lindner}, \citenamefont {Berg},\ and\ \citenamefont
  {Levin}}]{Rudner2013}%
  \BibitemOpen
  \bibfield  {author} {\bibinfo {author} {\bibfnamefont {M.~S.}\ \bibnamefont
  {Rudner}}, \bibinfo {author} {\bibfnamefont {N.~H.}\ \bibnamefont {Lindner}},
  \bibinfo {author} {\bibfnamefont {E.}~\bibnamefont {Berg}},\ and\ \bibinfo
  {author} {\bibfnamefont {M.}~\bibnamefont {Levin}},\ }\bibfield  {title}
  {\bibinfo {title} {Anomalous edge states and the bulk-edge correspondence for
  periodically driven two-dimensional systems},\ }\href
  {https://doi.org/10.1103/PhysRevX.3.031005} {\bibfield  {journal} {\bibinfo
  {journal} {Phys. Rev. X}\ }\textbf {\bibinfo {volume} {3}},\ \bibinfo {pages}
  {031005} (\bibinfo {year} {2013})}\BibitemShut {NoStop}%
\bibitem [{\citenamefont {Kato}(1950)}]{Kato1950}%
  \BibitemOpen
  \bibfield  {author} {\bibinfo {author} {\bibfnamefont {T.}~\bibnamefont
  {Kato}},\ }\bibfield  {title} {\bibinfo {title} {On the adiabatic theorem of
  quantum mechanics},\ }\href {https://doi.org/10.1143/JPSJ.5.435} {\bibfield
  {journal} {\bibinfo  {journal} {J. Phys. Soc. Jpn.}\ }\textbf {\bibinfo
  {volume} {5}},\ \bibinfo {pages} {435} (\bibinfo {year} {1950})}\BibitemShut
  {NoStop}%
\bibitem [{\citenamefont {Wilczek}\ and\ \citenamefont
  {Zee}(1984)}]{WilczekZee1984}%
  \BibitemOpen
  \bibfield  {author} {\bibinfo {author} {\bibfnamefont {F.}~\bibnamefont
  {Wilczek}}\ and\ \bibinfo {author} {\bibfnamefont {A.}~\bibnamefont {Zee}},\
  }\bibfield  {title} {\bibinfo {title} {Appearance of gauge structure in
  simple dynamical systems},\ }\href
  {https://doi.org/10.1103/PhysRevLett.52.2111} {\bibfield  {journal} {\bibinfo
   {journal} {Phys. Rev. Lett.}\ }\textbf {\bibinfo {volume} {52}},\ \bibinfo
  {pages} {2111} (\bibinfo {year} {1984})}\BibitemShut {NoStop}%
\bibitem [{\citenamefont {Higham}(1986)}]{Higham1986}%
  \BibitemOpen
  \bibfield  {author} {\bibinfo {author} {\bibfnamefont {N.~J.}\ \bibnamefont
  {Higham}},\ }\bibfield  {title} {\bibinfo {title} {Computing the polar
  decomposition---with applications},\ }\href {https://doi.org/10.1137/0907079}
  {\bibfield  {journal} {\bibinfo  {journal} {SIAM J. Sci. Stat. Comput.}\
  }\textbf {\bibinfo {volume} {7}},\ \bibinfo {pages} {1160} (\bibinfo {year}
  {1986})}\BibitemShut {NoStop}%
\bibitem [{\citenamefont {Ivanov}(2001)}]{Ivanov2001}%
  \BibitemOpen
  \bibfield  {author} {\bibinfo {author} {\bibfnamefont {D.~A.}\ \bibnamefont
  {Ivanov}},\ }\bibfield  {title} {\bibinfo {title} {Non-{Abelian} statistics
  of half-quantum vortices in $\mathit{p}$-wave superconductors},\ }\href
  {https://doi.org/10.1103/PhysRevLett.86.268} {\bibfield  {journal} {\bibinfo
  {journal} {Phys. Rev. Lett.}\ }\textbf {\bibinfo {volume} {86}},\ \bibinfo
  {pages} {268} (\bibinfo {year} {2001})}\BibitemShut {NoStop}%
\bibitem [{\citenamefont {Frey}\ \emph {et~al.}(2026)\citenamefont {Frey},
  \citenamefont {Hodge}, \citenamefont {Mascot},\ and\ \citenamefont
  {Rachel}}]{Frey2026Measurements}%
  \BibitemOpen
  \bibfield  {author} {\bibinfo {author} {\bibfnamefont {P.}~\bibnamefont
  {Frey}}, \bibinfo {author} {\bibfnamefont {T.}~\bibnamefont {Hodge}},
  \bibinfo {author} {\bibfnamefont {E.}~\bibnamefont {Mascot}},\ and\ \bibinfo
  {author} {\bibfnamefont {S.}~\bibnamefont {Rachel}},\ }\bibfield  {title}
  {\bibinfo {title} {{Majorana} braiding simulations with projective
  measurements},\ }\href {https://doi.org/10.1103/hd7m-894w} {\bibfield
  {journal} {\bibinfo  {journal} {Phys. Rev. B}\ }\textbf {\bibinfo {volume}
  {113}},\ \bibinfo {pages} {115153} (\bibinfo {year} {2026})}\BibitemShut
  {NoStop}%
\bibitem [{\citenamefont {Tanaka}(2011)}]{Tanaka2011Discrete}%
  \BibitemOpen
  \bibfield  {author} {\bibinfo {author} {\bibfnamefont {A.}~\bibnamefont
  {Tanaka}},\ }\bibfield  {title} {\bibinfo {title} {Adiabatic theorem for
  discrete time evolution},\ }\href {https://doi.org/10.1143/JPSJ.80.125002}
  {\bibfield  {journal} {\bibinfo  {journal} {J. Phys. Soc. Jpn.}\ }\textbf
  {\bibinfo {volume} {80}},\ \bibinfo {pages} {125002} (\bibinfo {year}
  {2011})}\BibitemShut {NoStop}%
\bibitem [{\citenamefont {Cheng}\ \emph {et~al.}(2011)\citenamefont {Cheng},
  \citenamefont {Galitski},\ and\ \citenamefont
  {Das~Sarma}}]{Cheng2011Nonadiabatic}%
  \BibitemOpen
  \bibfield  {author} {\bibinfo {author} {\bibfnamefont {M.}~\bibnamefont
  {Cheng}}, \bibinfo {author} {\bibfnamefont {V.}~\bibnamefont {Galitski}},\
  and\ \bibinfo {author} {\bibfnamefont {S.}~\bibnamefont {Das~Sarma}},\
  }\bibfield  {title} {\bibinfo {title} {Nonadiabatic effects in the braiding
  of non-{Abelian} anyons in topological superconductors},\ }\href
  {https://doi.org/10.1103/PhysRevB.84.104529} {\bibfield  {journal} {\bibinfo
  {journal} {Phys. Rev. B}\ }\textbf {\bibinfo {volume} {84}},\ \bibinfo
  {pages} {104529} (\bibinfo {year} {2011})}\BibitemShut {NoStop}%
\bibitem [{\citenamefont {Posske}\ \emph {et~al.}(2020)\citenamefont {Posske},
  \citenamefont {Chiu},\ and\ \citenamefont {Thorwart}}]{Posske2020}%
  \BibitemOpen
  \bibfield  {author} {\bibinfo {author} {\bibfnamefont {T.}~\bibnamefont
  {Posske}}, \bibinfo {author} {\bibfnamefont {C.-K.}\ \bibnamefont {Chiu}},\
  and\ \bibinfo {author} {\bibfnamefont {M.}~\bibnamefont {Thorwart}},\
  }\bibfield  {title} {\bibinfo {title} {Vortex {Majorana} braiding in a finite
  time},\ }\href {https://doi.org/10.1103/PhysRevResearch.2.023205} {\bibfield
  {journal} {\bibinfo  {journal} {Phys. Rev. Res.}\ }\textbf {\bibinfo {volume}
  {2}},\ \bibinfo {pages} {023205} (\bibinfo {year} {2020})}\BibitemShut
  {NoStop}%
\bibitem [{\citenamefont {Hodge}\ \emph {et~al.}(2025)\citenamefont {Hodge},
  \citenamefont {Mascot}, \citenamefont {Crawford},\ and\ \citenamefont
  {Rachel}}]{Hodge2025DynamicHybridization}%
  \BibitemOpen
  \bibfield  {author} {\bibinfo {author} {\bibfnamefont {T.}~\bibnamefont
  {Hodge}}, \bibinfo {author} {\bibfnamefont {E.}~\bibnamefont {Mascot}},
  \bibinfo {author} {\bibfnamefont {D.}~\bibnamefont {Crawford}},\ and\
  \bibinfo {author} {\bibfnamefont {S.}~\bibnamefont {Rachel}},\ }\bibfield
  {title} {\bibinfo {title} {Characterizing dynamic hybridization of {Majorana}
  zero modes for universal quantum computing},\ }\href
  {https://doi.org/10.1103/PhysRevLett.134.096601} {\bibfield  {journal}
  {\bibinfo  {journal} {Phys. Rev. Lett.}\ }\textbf {\bibinfo {volume} {134}},\
  \bibinfo {pages} {096601} (\bibinfo {year} {2025})}\BibitemShut {NoStop}%
\bibitem [{\citenamefont {Nitsch}\ \emph {et~al.}(2026)\citenamefont {Nitsch},
  \citenamefont {Svensson}, \citenamefont {Samuelson}, \citenamefont
  {Nestmann}, \citenamefont {Danon}, \citenamefont {Flensberg}, \citenamefont
  {Seoane~Souto},\ and\ \citenamefont {Leijnse}}]{Nitsch2026Imperfect}%
  \BibitemOpen
  \bibfield  {author} {\bibinfo {author} {\bibfnamefont {M.}~\bibnamefont
  {Nitsch}}, \bibinfo {author} {\bibfnamefont {V.}~\bibnamefont {Svensson}},
  \bibinfo {author} {\bibfnamefont {W.}~\bibnamefont {Samuelson}}, \bibinfo
  {author} {\bibfnamefont {K.}~\bibnamefont {Nestmann}}, \bibinfo {author}
  {\bibfnamefont {J.}~\bibnamefont {Danon}}, \bibinfo {author} {\bibfnamefont
  {K.}~\bibnamefont {Flensberg}}, \bibinfo {author} {\bibfnamefont
  {R.}~\bibnamefont {Seoane~Souto}},\ and\ \bibinfo {author} {\bibfnamefont
  {M.}~\bibnamefont {Leijnse}},\ }\bibfield  {title} {\bibinfo {title}
  {Adiabatic non-{Abelian} braiding of imperfect {Majorana} bound states},\
  }\href {https://doi.org/10.1103/3vcb-pxp6} {\bibfield  {journal} {\bibinfo
  {journal} {Phys. Rev. B}\ }\textbf {\bibinfo {volume} {113}},\ \bibinfo
  {pages} {L201408} (\bibinfo {year} {2026})}\BibitemShut {NoStop}%
\bibitem [{\citenamefont {Peeters}\ \emph {et~al.}(2026)\citenamefont
  {Peeters}, \citenamefont {Hodge},\ and\ \citenamefont
  {Rachel}}]{Peeters2026NegativeHybridization}%
  \BibitemOpen
  \bibfield  {author} {\bibinfo {author} {\bibfnamefont {C.}~\bibnamefont
  {Peeters}}, \bibinfo {author} {\bibfnamefont {T.}~\bibnamefont {Hodge}},\
  and\ \bibinfo {author} {\bibfnamefont {S.}~\bibnamefont {Rachel}},\
  }\bibfield  {title} {\bibinfo {title} {Negative hybridization: A potential
  cure for braiding with imperfect {Majorana} modes},\ }\href
  {https://doi.org/10.1103/fqyv-r35f} {\bibfield  {journal} {\bibinfo
  {journal} {Phys. Rev. Res.}\ }\textbf {\bibinfo {volume} {8}},\ \bibinfo
  {pages} {L032032} (\bibinfo {year} {2026})}\BibitemShut {NoStop}%
\bibitem [{\citenamefont {Magnus}(1954)}]{Magnus1954}%
  \BibitemOpen
  \bibfield  {author} {\bibinfo {author} {\bibfnamefont {W.}~\bibnamefont
  {Magnus}},\ }\bibfield  {title} {\bibinfo {title} {On the exponential
  solution of differential equations for a linear operator},\ }\href
  {https://doi.org/10.1002/cpa.3160070404} {\bibfield  {journal} {\bibinfo
  {journal} {Comm. Pure Appl. Math.}\ }\textbf {\bibinfo {volume} {7}},\
  \bibinfo {pages} {649} (\bibinfo {year} {1954})}\BibitemShut {NoStop}%
\bibitem [{\citenamefont {Blanes}\ \emph {et~al.}(2009)\citenamefont {Blanes},
  \citenamefont {Casas}, \citenamefont {Oteo},\ and\ \citenamefont
  {Ros}}]{Blanes2009}%
  \BibitemOpen
  \bibfield  {author} {\bibinfo {author} {\bibfnamefont {S.}~\bibnamefont
  {Blanes}}, \bibinfo {author} {\bibfnamefont {F.}~\bibnamefont {Casas}},
  \bibinfo {author} {\bibfnamefont {J.~A.}\ \bibnamefont {Oteo}},\ and\
  \bibinfo {author} {\bibfnamefont {J.}~\bibnamefont {Ros}},\ }\bibfield
  {title} {\bibinfo {title} {The {Magnus} expansion and some of its
  applications},\ }\href {https://doi.org/10.1016/j.physrep.2008.11.001}
  {\bibfield  {journal} {\bibinfo  {journal} {Phys. Rep.}\ }\textbf {\bibinfo
  {volume} {470}},\ \bibinfo {pages} {151} (\bibinfo {year}
  {2009})}\BibitemShut {NoStop}%
\bibitem [{\citenamefont {Costa}\ \emph {et~al.}(2022)\citenamefont {Costa},
  \citenamefont {An}, \citenamefont {Sanders}, \citenamefont {Su},
  \citenamefont {Babbush},\ and\ \citenamefont {Berry}}]{Costa2022Discrete}%
  \BibitemOpen
  \bibfield  {author} {\bibinfo {author} {\bibfnamefont {P.~C.~S.}\
  \bibnamefont {Costa}}, \bibinfo {author} {\bibfnamefont {D.}~\bibnamefont
  {An}}, \bibinfo {author} {\bibfnamefont {Y.~R.}\ \bibnamefont {Sanders}},
  \bibinfo {author} {\bibfnamefont {Y.}~\bibnamefont {Su}}, \bibinfo {author}
  {\bibfnamefont {R.}~\bibnamefont {Babbush}},\ and\ \bibinfo {author}
  {\bibfnamefont {D.~W.}\ \bibnamefont {Berry}},\ }\bibfield  {title} {\bibinfo
  {title} {Optimal scaling quantum linear-systems solver via discrete adiabatic
  theorem},\ }\href {https://doi.org/10.1103/PRXQuantum.3.040303} {\bibfield
  {journal} {\bibinfo  {journal} {PRX Quantum}\ }\textbf {\bibinfo {volume}
  {3}},\ \bibinfo {pages} {040303} (\bibinfo {year} {2022})}\BibitemShut
  {NoStop}%
\bibitem [{\citenamefont {Rigolin}\ and\ \citenamefont
  {Ortiz}(2010)}]{Rigolin2010Degenerate}%
  \BibitemOpen
  \bibfield  {author} {\bibinfo {author} {\bibfnamefont {G.}~\bibnamefont
  {Rigolin}}\ and\ \bibinfo {author} {\bibfnamefont {G.}~\bibnamefont
  {Ortiz}},\ }\bibfield  {title} {\bibinfo {title} {Adiabatic perturbation
  theory and geometric phases for degenerate systems},\ }\href
  {https://doi.org/10.1103/PhysRevLett.104.170406} {\bibfield  {journal}
  {\bibinfo  {journal} {Phys. Rev. Lett.}\ }\textbf {\bibinfo {volume} {104}},\
  \bibinfo {pages} {170406} (\bibinfo {year} {2010})}\BibitemShut {NoStop}%
\bibitem [{\citenamefont {Weinberg}\ \emph {et~al.}(2017)\citenamefont
  {Weinberg}, \citenamefont {Bukov}, \citenamefont {D’Alessio}, \citenamefont
  {Polkovnikov}, \citenamefont {Vajna},\ and\ \citenamefont
  {Kolodrubetz}}]{Weinberg2017Floquet}%
  \BibitemOpen
  \bibfield  {author} {\bibinfo {author} {\bibfnamefont {P.}~\bibnamefont
  {Weinberg}}, \bibinfo {author} {\bibfnamefont {M.}~\bibnamefont {Bukov}},
  \bibinfo {author} {\bibfnamefont {L.}~\bibnamefont {D’Alessio}}, \bibinfo
  {author} {\bibfnamefont {A.}~\bibnamefont {Polkovnikov}}, \bibinfo {author}
  {\bibfnamefont {S.}~\bibnamefont {Vajna}},\ and\ \bibinfo {author}
  {\bibfnamefont {M.}~\bibnamefont {Kolodrubetz}},\ }\bibfield  {title}
  {\bibinfo {title} {Adiabatic perturbation theory and geometry of
  periodically-driven systems},\ }\href
  {https://doi.org/10.1016/j.physrep.2017.05.003} {\bibfield  {journal}
  {\bibinfo  {journal} {Phys. Rep.}\ }\textbf {\bibinfo {volume} {688}},\
  \bibinfo {pages} {1} (\bibinfo {year} {2017})}\BibitemShut {NoStop}%
\end{thebibliography}%

\end{document}


\title{\texorpdfstring{{{\LARGE \color{purple}{Supplemental Material}} \color{purple} \rule{\linewidth}{0.7mm}} \\\vspace{1em} {\blue Predictive Non-Abelian Braiding of Majorana-$\pi$ Time Vortices}}{Supplemental Material: Predictive Non-Abelian Braiding of Majorana-pi Time Vortices}}

\author{S. V. Badalov\texorpdfstring{{\,}\orcidlink{0000-0002-8481-4161}}{}}
\email{sabuhi.badalov@uni-bayreuth.de} 
\affiliation{Department of Physics, \href{https://ror.org/0234wmv40}{University of Bayreuth}, 95447 Bayreuth, Germany}
\affiliation{Bavarian Center for Battery Technology, \href{https://ror.org/0234wmv40}{University of Bayreuth}, 95448 Bayreuth, Germany}

\date{\today}

\maketitle
\tableofcontents 

\section{Time Vortices in a Driven Honeycomb Lattice}\label{MDP}
\noindent
\lettrine[findent=1pt]{\blue{\textbf{T}}}{\,}he honeycomb lattice considered here consists of $N_xN_y$ unit cells with two Majorana operators per unit cell and open boundary conditions. In the basis of $D=2N_xN_y$ operators $\bm\gamma=(\gamma_1,\ldots,\gamma_D)^T$,
with $\{\gamma_i,\gamma_j\}=2\delta_{ij}$, the Hamiltonian takes the form ($\hbar=1$)
\begin{equation}
 H(t)=\frac{i}{4}\bm\gamma^T A(t)\bm\gamma,
 \qquad A(t)=-A^T(t)\in\mathbb R^{D\times D}.
 \label{eqS1}
\end{equation}
The non-vanishing elements of $A(t)$ couple nearest neighbors. It follows from Eq.{\,}\eqref{eqS1} that $\dot{\bm\gamma}=A(t)\bm\gamma$. In particular, the evolution over one driving period $T$ is given by
\begin{align}
 \bm\gamma(t)&=O(t)\bm\gamma(0),\nonumber\\
 O_F&=\mathcal T\exp\!\left[\int_0^T A(t)\,dt\right]\in SO(D).
 \label{eqS2}
\end{align}
The anti-symmetry of $A(t)$ implies $\partial_t(O^TO)=0$. Since $O(0)=I$, the time evolution amounts to a rotation of the Majorana operators. In this basis, particle--hole symmetry is implicit, and no doubling of the
single-particle space is required.

\begin{figure}
 \centering
 \includegraphics[width=\columnwidth]{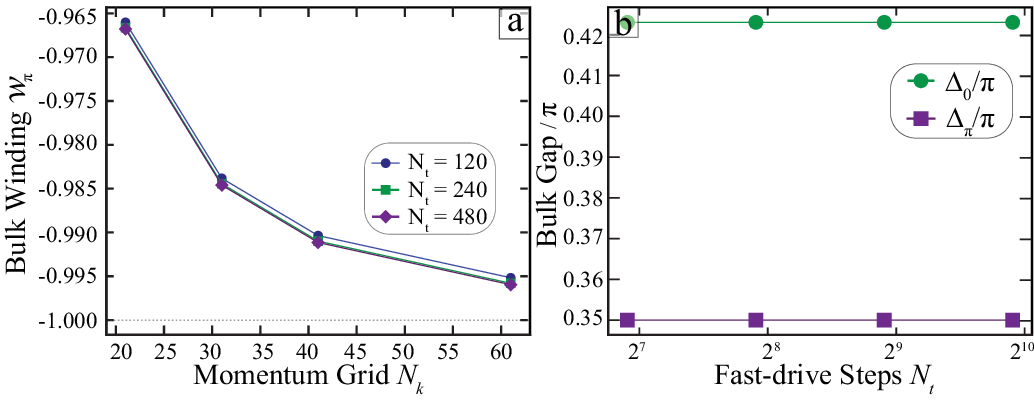}
\caption{\textbf{Bulk winding number and quasienergy gaps.}
\textbf{(a)} Winding number $\mathcal W_\pi$ as a function of the number $N_k$ of grid points in each momentum direction for $N_t=120$, $240$, and $480$ time steps per driving period. The dotted line indicates $\mathcal W_\pi=-1$. 
\textbf{(b)} Bulk gaps at quasienergies $0$ and $\pi/T$, expressed in units of $\pi$ in the eigenphase spectrum. The gaps were evaluated on a $161\times161$ momentum grid for $N_t=120$, $240$, $480$, and $960$.}\label{FigS1}
\end{figure}

In units of the nearest-neighbor distance, the primitive lattice vectors are $(\pm\sqrt{3}/2,3/2)$ and the position of the B site relative to the A site in the same unit cell is $(0,-1)$. The origin is chosen at the mean position of the $2N_xN_y$ lattice sites. The bond vectors from A to B are $(0,-1)$, $(\sqrt{3}/2,1/2)$, and $(-\sqrt{3}/2,1/2)$ for $x$, $y$, and $z$, respectively. For a bond $ij$ of type $\alpha=x,y,z$ with a mid-point $\bar{\bm r}_{ij}$, let $d$ be the representative of $t-t_\alpha-\vartheta(\bar{\bm r}_{ij})$ in $[-T/2,T/2)$, where $(t_x,t_y,t_z)=(0,T/3,2T/3)$. With $w=T/2$,
\begin{align*}
 A_{ij}(t)&=-A_{ji}(t)=2J_{ij}(t),\\
 J_{ij}(t)&=\frac{0.225\pi}{w}
 \begin{cases}
 1+\cos(2\pi d/w),& |d|<w/2,\\
 0,& |d|\geq w/2 .
 \end{cases}
\end{align*}
For fixed vortex positions, the integral of $J_{ij}(t)$ over one period is $0.225\pi$. Bonds of a given type have no sites in common. Within each time step, the couplings are evaluated at its midpoint and the bond rotations are applied in the order $x,y,z,y,x$, with respective fractions $1/2,1/2,1,1/2,1/2$ of the time step. Unless otherwise specified, $T=1$ and each period is divided into $480$ steps. For the $32$-cell strip of Fig.{\,}1(c) of the main text, $240$ steps per period were used. States with a combined weight of at least $0.55$ in the outermost four cells at the two edges are colored according to the edge of larger weight.

A time vortex is introduced by varying the phase of the drive in space{\,}\cite{Kishony2025}. For a bond that connects $\bm r$ and $\bm r'$, the delay $\vartheta$ is evaluated at its midpoint $\bar{\bm r}=(\bm r+\bm r')/2$. In the presence of vortices at $z_a=x_a+iy_a$, the delay is given by
\begin{equation}
 \frac{\vartheta(\bar{\bm r})}{T}=\frac{1}{2\pi}\sum_a q_a\arg(\bar z-z_a)\pmod 1,
 \qquad \bar z=\bar x+i\bar y. \label{eqS3}
\end{equation}
All the vortices considered here have $q_a=1$. Upon encircling one vortex, the delay changes by $T$, leaving the Hamiltonian single valued. The winding resides entirely in the phase of the drive, with neither a magnetic flux nor a dislocation of the underlying lattice.

For the reference system with $N_x=N_y=32$, the vortices $0$, $1$, $2$, and $3$ are initially located at
\begin{equation}
 (-11,-8),\quad(5,-8),\quad(-11,8),\quad(5,8) \label{eqS4}
\end{equation}
in the order indicated. For the other separations the square is also centered at $(-3,0)$ and has side $2a$. In an elementary exchange two vortices move while the other two remain fixed. At each point along the exchange path, the Floquet operator is evaluated for the corresponding configuration of all four vortices.

\section{Bulk Topology and Majorana Modes}\label{BDS}
\noindent
In the absence of vortices, the two quasienergy gaps of the translationally invariant system remain open over the range of time steps shown in Fig.{\,}\ref{FigS1}(b). In terms of the eigenphases of $O_F$, their values at the resolution used here are
\begin{equation}
 \Delta_0/\pi=\BulkGapZero,
 \qquad
 \Delta_\pi/\pi=\BulkGapPi.
 \label{eqS5}
\end{equation}
The Chern number of the Floquet band vanishes to numerical precision ($-3.53\times10^{-17}$). In a strip geometry, a chiral branch traverses each gap on either edge. The branches on opposite edges counter-propagate and have nearly unit weight at their respective edges. The origin of these edge states can be traced to the winding of the periodized evolution{\,}\cite{Rudner2013, Kishony2025}.
\begin{figure}
 \centering
 \includegraphics[width=\columnwidth]{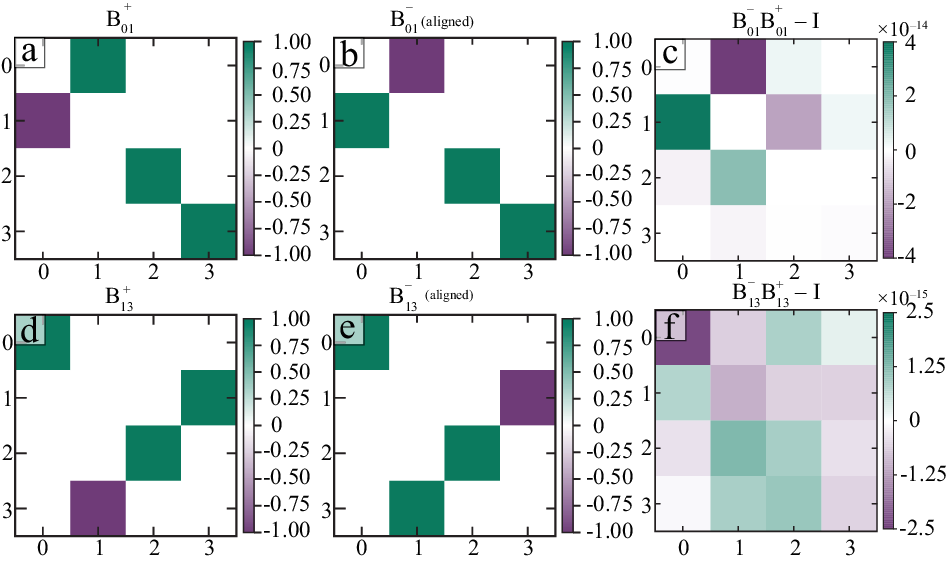}
\caption{\textbf{Reversal of an exchange path.}
\textbf{(a)}--\textbf{(c)} Kato holonomies $B^+_{01}$ and $B^-_{01}$ for the two orientations and the residual $B^-_{01}B^+_{01}-I$. The reverse holonomy is expressed in the initial frame of the forward exchange using the orthogonal polar factor of the overlap of the two initial frames.
The Frobenius norms of $B^-_{01}-(B^+_{01})^T$ and $B^-_{01}B^+_{01}-I$ are both $6.22\times10^{-14}$.
\textbf{(d)}--\textbf{(f)} Corresponding matrices for $B_{13}$, with norms $3.03\times10^{-15}$ and $3.71\times10^{-15}$, respectively. The residuals in \textbf{(c)} and \textbf{(f)} are shown on separate color scales of order $10^{-14}$ and $10^{-15}$, respectively. Each path contains $81$ points for $N=24$ and $a=6$.}\label{FigS2}
\end{figure}
\begin{figure}
 \centering
 \includegraphics[width=\columnwidth]{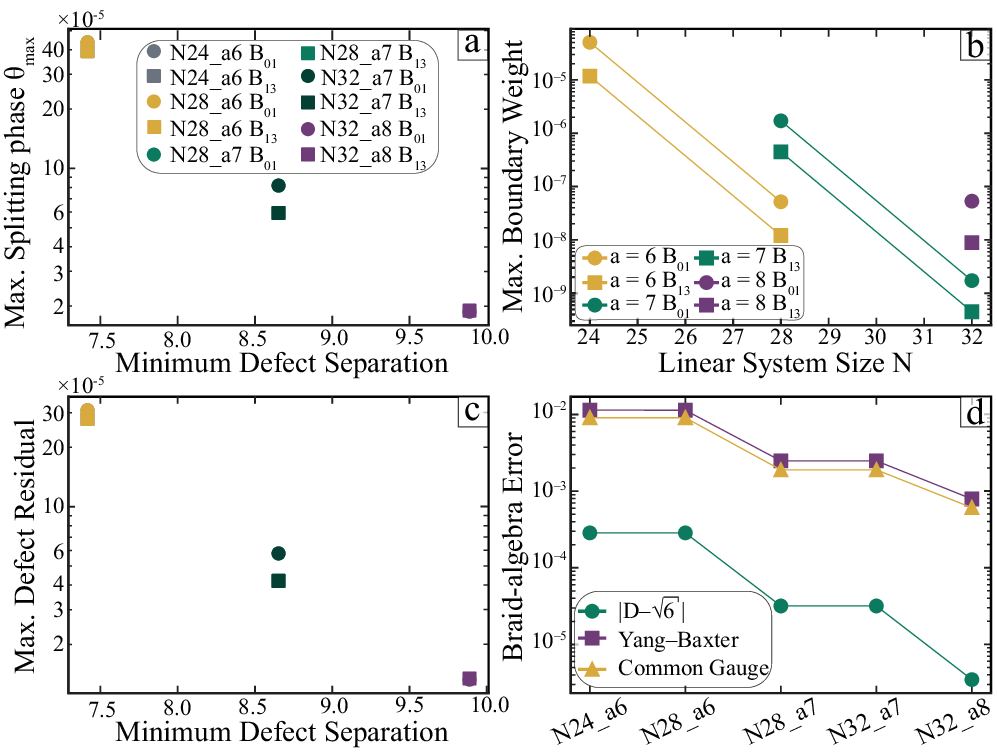}
\caption{\textbf{Dependence on sample size and vortex separation.}
\textbf{(a)} Largest splitting phase $\theta_{\max}$ along each exchange path as a function of the minimum distance between vortices. Circles and squares denote $B_{01}$ and $B_{13}$, respectively. Results for different $N$ at the same $a$ nearly coincide.
\textbf{(b)} Maximum weight at the boundary as a function of $N$. Lines connect points for the same $a$ and exchange.
\textbf{(c)} Maximum of $\|(O_F+I)V\|_F/2$ along each path, where the columns of $V$ span the four-mode subspace.
\textbf{(d)} Deviation of $D=\|B_{01}B_{13}-B_{13}B_{01}\|_F$ from $\sqrt{6}$, Yang--Baxter residual of the Kato holonomies, and combined
error for a common choice of Majorana signs. The latter is the square root of the sum of the two squared, unnormalized Frobenius distances. Each path is sampled at $81$ points.}\label{FigS3}
\end{figure}

For the periodized evolution $V_\pi=q_0 I-i\bm q\cdot\bm\sigma$, the sign of $\mathcal W_\pi$ corresponds to the degree of $(q_0,q_x,q_y,q_z)$ with the coordinates taken in the order $(t,k_1,k_2)$. With $A_\mu=V_\pi^\dagger\partial_\mu V_\pi$, the corresponding integrand is $-\mathrm{Tr}\{A_t[A_{k_1},A_{k_2}]\}/(8\pi^2)$. As shown in Fig.{\,}\ref{FigS1}(a), the integral over momentum and time approaches $\mathcal W_\pi=\BulkWindingPi$ upon refining the integration mesh. The finite winding number and the vanishing band Chern number characterize the anomalous Floquet phase. In this phase a time vortex of unit winding binds a Majorana $\pi$ mode in the limit of an isolated defect.

For a finite sample with four vortices, the modes closest to the Floquet zone edge can be identified without specifying a branch cut for the quasienergy. For orthogonal $O_F$ one obtains
\begin{equation}
 C_\pi=(O_F+I)^T(O_F+I)=2I+O_F+O_F^T\succeq0. \label{eqS6}
\end{equation}
For $O_Fv=e^{i\phi}v$, the corresponding eigenvalue of $C_\pi$ is $4\cos^2(\phi/2)$, which vanishes at $\phi=\pi$. The columns of $V$ are chosen as orthonormal real eigenvectors corresponding to the four smallest eigenvalues of $C_\pi$. The projector onto the Majorana subspace reads
\begin{equation}
 P=VV^T.
 \label{eqS7}
\end{equation}
An orthogonal transformation of these four eigenvectors leaves $P$ invariant. This property is particularly useful when the quasienergy splittings are small, as the individual eigenvectors may change considerably between neighboring vortex configurations. Once the initial frame has been specified, only the projectors enter the parallel transport.

For the single vortex at the origin in Fig.{\,}1(e) of the main text, a $16\times16$ sample and $480$ time steps per period were used. The ten eigenvectors of $C_\pi$ with the lowest eigenvalues span the subspace in which the core weight with $g_{1.5}$ was maximized. The figure shows the squared components of the resulting normalized real vector. In the four-vortex case, the operator measuring their weight in the vicinity of the vortex cores is projected onto the subspace spanned by the $14$ eigenvectors of $C_\pi$ with the lowest eigenvalues. For the four vortices considered here, the weight associated with site $i$ is $w_i=\min\{1,\sum_j g_{2.0}(d_{ij})\}$, where $g_\sigma(d)=\exp[-d^2/(2\sigma^2)]$ and $d_{ij}$ denotes the distance of site $i$ from vortex $j$. The four eigenvectors of $C_\pi$ with the lowest eigenvalues determine the spectral projector $P$. For each vortex $j$, the site $i$ for which $P_{ii}g_{1.3}(d_{ij})$ is the largest is determined, excluding sites already assigned to other vortices, and the corresponding site vectors serve as reference templates. A localized initial frame is obtained by projecting the reference templates onto $\operatorname{ran}P$ and taking the orthogonal polar factor. The weight at the boundary is given by $\sum_{i\in\partial}P_{ii}/4$, where the sum extends over the sites of the outermost layer of the unit cells. For the $72$ configurations studied initially, the smallest of the four dominant eigenvalues of the localization operator exceeds the largest background eigenvalue by a factor of at least $2.22\times10^4$.

The role of the outer boundary is most easily seen by comparing samples of different sizes $N=N_x=N_y$ at a fixed $a$, where $2a$ is the initial distance between the two vortices to be exchanged. Increasing $N$ reduces the boundary weight by several orders of magnitude, with little change in $\theta_{\max}$; see Figs.{\,}\ref{FigS3}(a) and \ref{FigS3}(b). Increasing $a$ reduces both the splitting and the residual of the defect subspace; see Fig.{\,}\ref{FigS3}(c). The minimum separation along the path can be smaller than $2a$ owing to the presence of the two stationary vortices.

\section{Kato Transport and the Braid Relation}\label{KBC}
\noindent
Let $\bm m$ denote the midpoint between vortices $a$ and $b$ in their initial configuration and let $\bm u=\bm r_a(0)-\bm m$. For a positive exchange, the two vortices describe the semicircles
\begin{align}
 \bm r_a(s)&=\bm m+R_{\pi s}\bm u,\nonumber\\
 \bm r_b(s)&=\bm m-R_{\pi s}\bm u,
 \qquad s\in[0,1], \label{eqS8}
\end{align}
where $R_\theta$ denotes a rotation by $\theta$ in the plane. Replacing $\pi s$ by $-\pi s$ reverses the exchange. The paths were first sampled at $81$ points and subsequently at $161$, $321$, and $641$ points. Unless indicated otherwise, the holonomies are quoted for the $641$-point mesh with a common initial frame.

For a smooth family of projectors $P(s)$, the Kato propagator obeys{\,}\cite{Kato1950, WilczekZee1984}
\begin{equation}
 \partial_s U_K(s)=[\partial_sP(s),P(s)]U_K(s),
 \qquad U_K(0)=I.
 \label{eqS9}
\end{equation}
Let the columns of $F_n$ form an orthonormal basis of $\operatorname{ran}P_n$, with $P_n=P(s_n)$. A discrete realization of Eq.{\,}\eqref{eqS9} is obtained by projecting these columns onto the neighboring subspace and taking the polar factor,
\begin{align}
 \widetilde F_{n+1}&=P_{n+1}F_n,\nonumber\\
 F_{n+1}&=\operatorname{polar}(\widetilde F_{n+1})
 =\widetilde F_{n+1}
 (\widetilde F_{n+1}^T\widetilde F_{n+1})^{-1/2}.
 \label{eqS10}
\end{align}
Provided that the projected columns remain linearly independent, $F_{n+1}$ is the orthonormal frame closest to $\widetilde F_{n+1}$ in the Frobenius norm{\,}\cite{Higham1986}. In particular, this construction does not require a separate choice of eigenvector signs at successive points.

Upon exchanging two identical vortices, the Hamiltonian returns to its initial form and $P(1)=P(0)$. The transported frame can still differ from the initial frame by a rotation. Writing $F_K(1)$ for the last frame, one obtains for both paths
\begin{equation}
 B_K=F_0^TF_K(1)\in SO(4).
 \label{eqS11}
\end{equation}
In the coefficient basis the ideal exchange is defined by $B^{\rm id}e_a=e_b$ and $B^{\rm id}e_b=-e_a$, with the other basis vectors unchanged{\,}\cite{Ivanov2001}. The signs of the initial Majorana operators can be chosen independently. The distance from the ideal exchange $B^{\rm id}$ is given by
\begin{align}
 d(B,B^{\rm id})&=\min_{G\in\mathcal G}
 \frac{\|GBG-B^{\rm id}\|_F}{\sqrt4},\nonumber\\
 \mathcal G&=\bigl\{\operatorname{diag}(1,\sigma_1,\sigma_2,\sigma_3)
 \mathrel{:}\sigma_j=\pm1\bigr\}.
 \label{eqS12}
\end{align}
The simultaneous reversal of all four signs has no effect on $GBG$, allowing the first sign to be fixed. For successive exchanges at $4864T$ per exchange, the same transformation, $G=\operatorname{diag}(1,1,-1,-1)$, brings both ideal generators into the sign convention of the initial frame, irrespective of the order of exchange. The overlaps obtained by direct propagation are left unaltered. All pair parities are evaluated in the same initial localized frame.

For $N=32$ and $a=8$ the distances of $B_{01}$ and $B_{13}$ from the corresponding ideal exchanges are $\BZeroOneError$ and $\BOneThreeError$, respectively. Their non-Abelian character is apparent from $\|B_{01}B_{13}-B_{13}B_{01}\|_F=\OrderDifference$, close to the ideal value $\sqrt6$. For the same two generators, the residual of the braid relation is
\begin{equation}
 \epsilon_{\rm YB}=\|B_{01}B_{13}B_{01}-B_{13}B_{01}B_{13}\|_{F} = \KatoYBError.
 \label{eqS13}
\end{equation}

The unnormalized Frobenius norm is used in Eq.{\,}\eqref{eqS13} as well as in Eq.{\,}\eqref{eqS20} for uninterrupted sequences. The normalization for the perturbations in Sects.{\,}\ref{TPA} and \ref{EPD} is specified separately. Fig.{\,}\ref{FigS3}(d) shows how the commutator, the braid relation, and the comparison with the ideal exchanges vary with geometry.

For the reverse path, the holonomy is $B^-=(B^+)^{-1}=(B^+)^T$. After aligning the initial frames as in Fig.{\,}\ref{FigS2}, the differences from the transposed
matrices for the $81$-point paths at $N=24$ and $a=6$ are of the order $10^{-14}$ for $B_{01}$ and $10^{-15}$ for $B_{13}$; see Fig.{\,}\ref{FigS2}.

\section{Braiding at Fixed Fermion Parity}\label{FLA}
\noindent
The four Majorana modes span a four-dimensional single-particle subspace. The associated Fock space consists of two states of even parity and two of odd parity. To obtain the action of a rotation $B\in SO(4)$ in either sector, let $B=e^\Omega$, where $\Omega\in\mathfrak{so}(4)$, and introduce
\begin{equation}
K(\Omega)=\frac14\sum_{\mu,\nu=0}^{3}\Omega_{\mu\nu}\gamma_\mu\gamma_\nu,
\qquad \widehat U_{\Omega}=e^{K(\Omega)}.\label{eqS14}
\end{equation}
Here, $\gamma_\mu$, $\mu=0,\ldots,3$, denote the four Majorana operators associated with the vortices. The anti-symmetry of $\Omega$ implies that $K(\Omega)$ is anti-Hermitian and $\widehat U_\Omega$ is unitary. Using $\{\gamma_\mu,\gamma_\nu\}=2\delta_{\mu\nu}$ gives
\begin{equation}
\left[K(\Omega),\gamma_\rho\right]=-\sum_{\nu=0}^{3}\Omega_{\rho\nu}\gamma_\nu.\label{eqS15}
\end{equation}
The Baker--Campbell--Hausdorff expansion then gives
\begin{align}
\widehat U_{\Omega}^{\dagger}\bm{\gamma}\widehat U_{\Omega}&=e^{\Omega}\bm{\gamma}=B\bm{\gamma}.\label{eqS16}
\end{align}
The two elements $\pm\widehat U_\Omega$ of $\operatorname{Spin}(4)$ give the same transformation of the Majorana operators. Since each term in $K(\Omega)$ contains an even number of Majorana operators, the two parity sectors evolve independently.

In Eq.{\,}\eqref{eqS16}, $B$ acts on the column of Majorana operators. With the convention of Eq.{\,}\eqref{eqS2}, the evolution projected onto the initial frame is $F_0^TOF_0$, where $O$ is the full single-particle evolution with the common $\pi$ phase removed. For an uninterrupted sequence, $B$ is the polar factor of this overlap [Eqs.{\,}\eqref{eqS17} and \eqref{eqS18}]. The Gaussian unitary in Eq.{\,}\eqref{eqS14} is constructed with $\Omega=\log B$. Transposing $B$ would give the inverse rotation.

For two unitaries $U$ and $V$ of dimension $d$, the distance used here is the minimum of $\|U-e^{i\varphi}V\|_F/\sqrt d$ over the relative phase
$\varphi$. With $161$ path points and $1920$ time steps per period, the logical distances of the Kato rotations to the ideal gates are $8.21\times10^{-5}$ and $1.96\times10^{-4}$ for $B_{01}$ and $B_{13}$, respectively. For the same mesh, the phase-optimized distance between the two three-exchange
unitaries on the full Fock space is $2.76\times10^{-4}$.

Braiding and projective parity measurements have been simulated for Majorana zero modes in wire
networks{\,}\cite{Frey2026Measurements}. In the occupation basis of $c_j=(\gamma_{2j}+i\gamma_{2j+1})/2$, $j=0,1$, the initial states in the even and odd sectors are $|00\rangle$ and $|01\rangle$, respectively. Let $p_{01,13}$ denote the expectation value of $i\gamma_0\gamma_2$ after $B_{01}$ followed by $B_{13}$, and $p_{13,01}$ the corresponding value for the reverse order. For ideal exchanges, $|p_{01,13}-p_{13,01}|=1$. Kato transport on the $641$-point mesh gives $1.000380$ in both sectors to six decimal places. With the convention of Eq.{\,}\eqref{eqS16}, the ideal matrix for the first sequence is $B_{13}^{\rm id}B_{01}^{\rm id}$.

For $N=32$, $a=8$ and $4864T$ per exchange, the polar factors of the overlaps obtained at the end of the two uninterrupted sequences yield $p_{01,13}=0.03112$ and $p_{13,01}=-0.99974$ in the even sector. The corresponding values in the odd sector are $-0.03113$ and $0.99974$. Absolute differences, evaluated before rounding, are \DirectEvenContrast\ and \DirectOddContrast, respectively; see Fig.{\,}\ref{FigS7} (c). Each expectation value lies between $-1$ and $1$, so that the absolute difference can be as large as $2$. For the sequence $B_{01}$ followed by $B_{13}$, the final weight $W_{\rm final}$ and the smallest singular value $s_{\min}$ defined in Eq.{\,}\eqref{eqS19} amount to $0.93714$ and $0.87296$, respectively. Upon interchanging the order of the two exchanges, the corresponding values are $0.93619$ and $0.90872$.

To estimate the influence of leakage on $\langle i\gamma_0\gamma_2\rangle$, let $(M,C)$ denote the four rows of the evolution matrix $O$ pertaining to the Majorana modes, expressed in an orthonormal basis obtained by completing $F_0$. Here, $M=F_0^TOF_0$ is the overlap at the end of the entire sequence. Owing to the orthogonality of $O$, $CC^T=I_4-MM^T\equiv R$. For an initial covariance matrix of the form $\Gamma\oplus\Gamma_\perp$, with $\Gamma_{ij}=i\langle[\gamma_i,\gamma_j]\rangle/2$ for the four Majorana modes, the expectation value after the exchange sequence is given by
\[
 p_{\rm full}=(M\Gamma M^T)_{02}+(C\Gamma_\perp C^T)_{02}.
\]
As $\Gamma_\perp$ is antisymmetric, the component of row $2$ of $C$ parallel to row $0$ does not contribute to the second term. With $\|\Gamma_\perp\|_2\leq 1$, it follows from the Cauchy--Schwarz inequality that
\[
 \left|p_{\rm full}-(M\Gamma M^T)_{02}\right|
 \leq \sqrt{R_{00}R_{22}-R_{02}^2}.
\]
For $|00\rangle$, the values of $(M\Gamma M^T)_{02}$ for the two sequences in the order given above are $0.031019$ and $-0.992942$, respectively. The corresponding values for $|01\rangle$ are $-0.031026$ and $0.992939$. The sum of the two upper bounds is smaller than $3.04\times10^{-5}$. Consequently, for the discretization employed here, the absolute difference between the two expectation values exceeds $1.0239$ for either initial state.

\section{Finite-Time Evolution of the Majorana Modes}\label{DFTMOC}
\noindent
Consider an exchange of duration $\tau=N_{\rm c}T$, where $N_{\rm c}$ is an integer. The path coordinate $s$ is a function of $u=t/\tau$, with $s(u)=u$ for uniform motion. Except in Sect.{\,}\ref{sec:motion}, during the $n^{th}$ period the vortices are held at the positions corresponding to $u_n=(n-\tfrac12)/N_{\rm c}$. The drive retains its full time dependence within that period. Starting from $\Phi_0=F_0$, the four columns of the initial frame evolve in the full $D$-dimensional space without intermediate projection according to
\begin{equation}
 \Phi_n=\eta_\pi O_F[s(u_n)]\Phi_{n-1},
 \qquad \eta_\pi=-1.\label{eqS17}
\end{equation}
The adiabatic limit of a sequence of slowly varying unitary maps has been studied by Tanaka{\,}\cite{Tanaka2011Discrete}. The factor $\eta_\pi$ removes the minus sign acquired by a mode at quasienergy $\pi/T$ in one period. The path is closed, $P(1)=P(0)$, so that the overlap with the Majorana subspace at the end of the exchange and its polar factor are given by
\begin{equation}
 M_{\rm dir}=F_0^T\Phi_{N_{\rm c}},
 \qquad
 B_{\rm dir}=\operatorname{polar}(M_{\rm dir}). \label{eqS18}
\end{equation}
For a non-singular overlap matrix, the polar decomposition reads
\[
 M_{\rm dir}=B_{\rm dir}H_{\rm dir},
 \qquad
 H_{\rm dir}=(M_{\rm dir}^TM_{\rm dir})^{1/2}.
\]
The eigenvalues of $H_{\rm dir}$ are the singular values of $M_{\rm dir}$. They quantify the contraction associated with projection onto the initial subspace. For the rotations considered here, $\det B_{\rm dir}=1$, and the construction of Sect.{\,}\ref{FLA} applies to $B_{\rm dir}$. The resulting unitary describes the coherent part of the operation. Polar rotation alone is insufficient to reconstruct the logical quantum channel in the presence of leakage.

For the path convergence study and the uninterrupted sequences, the weight in the instantaneous subspace is evaluated after each period at the same midpoint configuration as in Eq.{\,}\eqref{eqS17}. On a reference mesh of $M$ points, $P_M(s)$ denotes the linear interpolation of neighboring projectors in the expectation value. In general, $P_M(s)$ is not idempotent between adjacent mesh points. For Fig.{\,}3(b) of the main text and the calculations in Sects.{\,}\ref{TPA} and \ref{EPD}, the projector at the nearest mesh point is used. The minimum weight along the path, the final weight and the smallest singular value of the endpoint overlap are obtained from
\begin{align}
 W_n^{(M)}&=\frac14\operatorname{Tr}\!\left[\Phi_n^T P_M(s(u_n))\Phi_n\right],
 &W_{\rm path}^{(M)}&=\min_n W_n^{(M)},\nonumber\\
 W_{\rm final}&=\frac14\|F_0^T\Phi_{N_{\rm c}}\|_F^2, &s_{\min}&=\sigma_{\min}(M_{\rm dir}).\label{eqS19}
\end{align}
If the four singular values of $M_{\rm dir}$ are $\sigma_j$, then $W_{\rm final}=\sum_j\sigma_j^2/4$, whereas $s_{\min}$ measures the smallest retained amplitude. A linear combination of modes can have a small return even for a large average weight. Both quantities use the initial projector at the exact endpoint. Only $W_{\rm path}^{(M)}$ involves interpolation along the path.

The distances $d_K=d(B_{\rm dir},B_K)$ and $d_{\rm id}=d(B_{\rm dir},B^{\rm id})$ compare the final rotation with the adiabatic holonomy and the ideal exchange, respectively. The latter distance is also denoted by $d_{\rm ideal}$. The signs of the Majorana operators are aligned as in Sect.{\,}\ref{KBC}.

For $V_G=GB^{\rm id}G$, with $G$ as in Eq.{\,}\eqref{eqS12}, let $d_{\rm raw}=\min_G\|M_{\rm dir}-V_G\|_F/2$. The orthonormality of the propagated columns gives the following:
\begin{align*}
 \min_G\frac{\|\Phi_{N_{\rm c}}-F_0V_G\|_F^2}{4}
 &=1-W_{\rm final}+d_{\rm raw}^2,\\
 |d_{\rm raw}-d_{\rm ideal}|
 &\leq \tfrac12\|M_{\rm dir}-B_{\rm dir}\|_F\\
 &\leq 1-s_{\min}.
\end{align*}
The last inequality follows from $0\leq\sigma_j\leq 1$. For $B_{13}$ at $N=24$, $a=6$, and $\tau=8192T$, the raw
and polar distances are $0.6232546$ and $0.6232552$, respectively. These distances refer to the four propagated
single-particle modes.

\begin{table}[!t]
\caption{\textbf{Criteria for a finite-time exchange.}
Each column specifies five simultaneous bounds. The two sets of bounds were chosen before examining the intermediate geometry and the effects of timing and path variations.}
\label{Table1}
\begin{ruledtabular}
\begin{tabular}{lcc}
Metric & STRONG & CANDIDATE\\
\hline
$W_{\rm final}$ & $\ge0.95$ & $\ge0.90$\\
$W_{\rm path}$ & $\ge0.90$ & $\ge0.85$\\
$s_{\min}$ & $\ge0.90$ & $\ge0.85$\\
Direct-to-Kato Error & $\le0.05$ & $\le0.075$\\
Ideal-braid Error & $\le0.05$ & $\le0.075$\\
\end{tabular}
\end{ruledtabular}
\end{table}
For $N=32$ and $a=8$, both exchanges satisfy the STRONG bounds on $W_{\rm final}$, $s_{\min}$, $d_K$, and $d_{\rm ideal}$ at the three sampled times $4864T$, $6144T$, and $8192T$. At $4864T$ both exchanges also satisfy the bound on $W_{\rm path}$ on the $321$- and $641$-point meshes. The dependence of this minimum on the mesh is discussed in Sect.{\,}\ref{FDPRC}.

For rapid exchanges, the modes return only partially to the initial subspace. Upon slowing down the motion, the relative phases due to hybridization become appreciable. The effect of hybridization and its compensation have also been studied for Majorana zero modes{\,}\cite{Cheng2011Nonadiabatic, Posske2020, Hodge2025DynamicHybridization, Nitsch2026Imperfect, Peeters2026NegativeHybridization}. In the present case, the modes lie at the Floquet zone edge, and the exchange proceeds without a compensating pulse.

\subsection{Successive Exchanges}\label{continuous}
\noindent
A component outside the Majorana subspace at the end of the first exchange can return to it during the second. This contribution is lost upon multiplying the polar rotations obtained separately for the two exchanges. For this reason, the sequences $B_{01}B_{13}$, $B_{13}B_{01}$, $B_{01}B_{13}B_{01}$, and $B_{13}B_{01}B_{13}$ are also propagated in the full single-particle space. The four columns are carried from
one exchange to the next without projection or a change of frame. The polar factor is taken only once, at the end of the sequence.

For the two sequences of three exchanges, the Yang--Baxter residual is
\begin{equation}
 \epsilon_{\rm YB}^{\rm cont}
 =
 \left\|B_{\rm L}^{\rm cont}-B_{\rm R}^{\rm cont}\right\|_F,
 \label{eqS20}
\end{equation}
where $B_{\rm L}^{\rm cont}$ and $B_{\rm R}^{\rm cont}$ are the final polar rotations for $B_{01}B_{13}B_{01}$ and $B_{13}B_{01}B_{13}$, respectively. Eq.{\,}\eqref{eqS20} uses the same unnormalized norm as Eq.{\,}\eqref{eqS13}. Reversing the order of two exchanges probes their
noncommutativity [Fig.{\,}\ref{FigS7}(c)], whereas the two sequences in Eq.{\,}\eqref{eqS20} probe the braid relation.

The different dependences on the exchange time are apparent in Table{\,}\ref{Table2} and Figs.{\,}\ref{FigS7}(a) and \ref{FigS7}(b). As the duration per exchange increases from $3072T$ to $8192T$, the smaller of the two final weights increases from $0.8219$ to $0.9547$ and the smaller
singular value from $0.7865$ to $0.9503$. At the seven durations in Table{\,}\ref{Table2}, $\epsilon_{\rm YB}^{\rm cont}$ increases from $0.04145$ to $0.11252$.

At $3072T$ the residual is below $0.05$, while the minima of $W_{\rm final}$ and $s_{\min}$ are below their respective bounds. At the six longer durations in the table, the residual already exceeds $0.05$. At $8192T$ both sequences satisfy the three subspace bounds, while the larger of the two distances exceeds $0.05$ for both the Kato and the ideal products. None of the seven durations satisfies all six conditions. This conclusion also follows upon omitting $W_{\rm path}$ from the comparison.

\begin{table*}[t]
\caption{\textbf{Uninterrupted propagation of three successive exchanges with the vortex positions held fixed within each driving period.}
$N_{\rm c}$ is the number of periods per exchange. The minima and maxima are taken over the two sequences in Eq.{\,}\eqref{eqS20}. The path weight is
evaluated on the $641$-point mesh. The distances $d_K$ and $d_{\rm id}$ refer to the corresponding products of Kato holonomies and ideal exchanges. The bounds are $\epsilon_{\rm YB}^{\rm cont}\leq0.05$ and the five STRONG criteria in Table{\,}\ref{Table1}.}
\label{Table2}
\centering
\begin{ruledtabular}
\begin{tabular}{rcccccc}
$N_{\rm c}$ &
$\epsilon_{\rm YB}^{\rm cont}$ &
$\min W_{\rm final}$ &
$\min W_{\rm path}$ &
$\min s_{\min}$ &
$\max d_K$ &
$\max d_{\rm id}$\\
\hline
3072 & 0.041454 & 0.8219 & 0.8100 & 0.7865 & 0.0248 & 0.0252\\
4096 & 0.053983 & 0.8581 & 0.8460 & 0.8354 & 0.0313 & 0.0318\\
4864 & 0.066636 & 0.8904 & 0.8662 & 0.8698 & 0.0375 & 0.0379\\
5632 & 0.074555 & 0.9083 & 0.8969 & 0.8980 & 0.0417 & 0.0421\\
6144 & 0.082860 & 0.9171 & 0.9059 & 0.9049 & 0.0456 & 0.0461\\
7168 & 0.098877 & 0.9420 & 0.9281 & 0.9362 & 0.0538 & 0.0542\\
8192 & 0.112521 & 0.9547 & 0.9358 & 0.9503 & 0.0613 & 0.0617\\
\end{tabular}
\end{ruledtabular}
\end{table*}

The average gate fidelities between the Gaussian unitaries for the two sequences, evaluated over the full four-dimensional Fock space, are $0.999556$ at $4864T$ and $0.999314$ at $6144T$. These fidelities compare the two coherent operations. They contain no information on the contraction in $H_{\rm dir}$ and can remain close to unity even when the final weight is appreciably below unity.

For a comparison with the uninterrupted evolution, let $X$ and $Y$ denote the predictions of Eq.{\,}\eqref{eqS24} for $B_{01}$ and $B_{13}$, respectively. Both matrices are obtained from the elementary exchanges alone. At each of the seven durations in Table{\,}\ref{Table2}, the products $XYX$ and $YXY$ are compared with $B_{\rm L}^{\rm cont}$ and $B_{\rm R}^{\rm cont}$, respectively. The distances $\|XYX-B_{\rm L}^{\rm cont}\|_F/2$ and
$\|YXY-B_{\rm R}^{\rm cont}\|_F/2$ have a root-mean-square (RMS) value of $4.36\times10^{-3}$ over the $14$ sequences and a maximum of $8.90\times10^{-3}$. Replacing $X$ and $Y$ by the Kato holonomies on the $81$-point mesh gives an RMS distance of $4.36\times10^{-2}$.

As in the uninterrupted evolution, $3072T$ is the only duration in Table{\,}\ref{Table2} for which $\|XYX-YXY\|_F$ is below $0.05$. The same result is obtained upon retaining only the first Magnus term in Eq.{\,}\eqref{eqS23}. Neither approximation determines the return weight.

Upon including $3584T$ and $6656T$ per exchange, the RMS matrix distance for the $18$ sequences is $4.34\times10^{-3}$. The RMS difference between $\|XYX-YXY\|_F$ and $\epsilon_{\rm YB}^{\rm cont}$ increases from $1.45\times10^{-3}$ for the seven durations in Table{\,}\ref{Table2} to $3.78\times10^{-3}$ for all nine. The largest difference occurs at $3584T$ [Fig.{\,}\ref{FigS7}(a)]. Here, $\epsilon_{\rm YB}^{\rm cont}=0.05989$ and the smaller final weight is $0.8277$. At $N_t=480$, the values of $\|XYX-YXY\|_F$ on the $81$-, $161$- and $321$-point meshes are $0.04923$, $0.04929$ and $0.04925$, respectively.

Let $M_A=F_0^TO_AF_0$ and $M_B=F_0^TO_BF_0$ denote the overlaps for $B_{01}$ and $B_{13}$, respectively, where $O_A$ and $O_B$ are the full evolutions for the individual exchanges. At $3584T$ on the $81$-point mesh, replacing $X$ alone in both products by the polar factor of $M_A$ gives a residual of $0.05502$. Replacing $Y$ alone by the polar factor of $M_B$ gives $0.04920$. On both finer meshes, only the former of these two replacements raises the residual above $0.05$. Replacing both matrices gives $0.05498$.

To examine the contribution of the amplitudes outside the four-mode subspace at the end of each of the first two exchanges, insert $P=F_0F_0^T$ between consecutive exchanges. One then obtains
\[
 F_0^TO_A P O_B P O_A F_0=M_AM_BM_A
\]
and similarly for the other sequence. Taking the polar factor only at the end of each product gives residuals of $0.05482$ at $3584T$ and $0.05521$ at $4096T$. For uninterrupted propagation the residual decreases from $0.05989$ to $0.05398$. Thus the amplitudes retained between exchanges increase the residual at $3584T$ and reduce it at $4096T$. At $N_t=960$ the corresponding values are $0.05482$ and $0.05521$ with the two projections, and $0.05992$ and $0.05395$ for uninterrupted propagation.

\section{Convergence of the Time and Path Discretizations}\label{FDPRC}
\begin{figure}
 \centering
 \includegraphics[width=1.00\columnwidth]{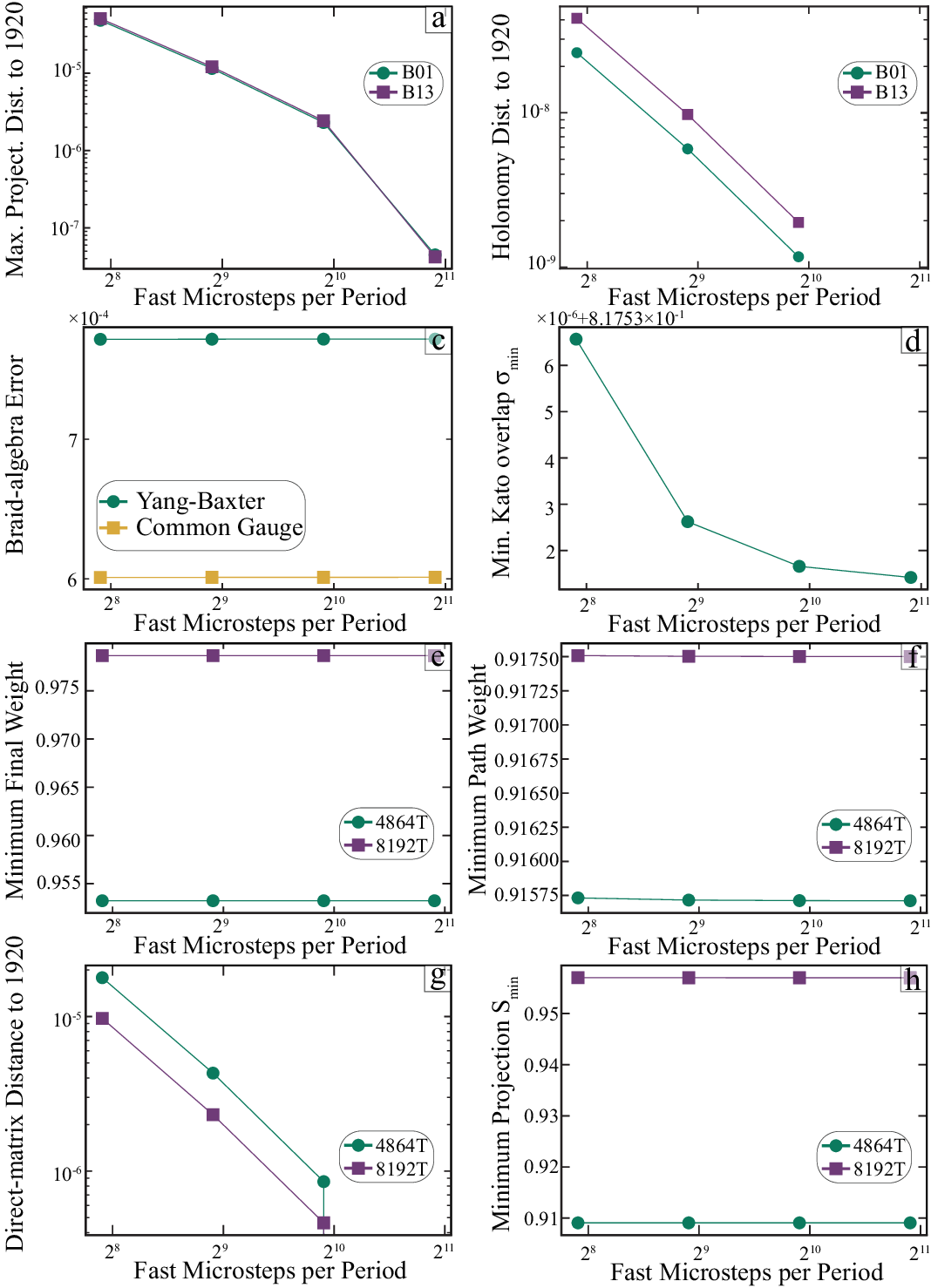}
\caption{\textbf{Dependence on the number of time steps per period for $N=32$ and $a=8$.} Each path contains $161$ points. The reference calculation uses $1920$ time steps per period.
\textbf{(a)} Maximum distance between the instantaneous projectors and their reference values along each path.
\textbf{(b)} Distances of the Kato holonomies from their reference values.
\textbf{(c)} Yang--Baxter residual of the Kato holonomies and combined error for a common choice of Majorana signs.
\textbf{(d)} Smallest singular value of the overlap between consecutive frames. \textbf{(e)}, \textbf{(f)} Minimum final weight and minimum weight along the path for exchange times $4864T$ and $8192T$.
\textbf{(g)} Maximum distance of the direct polar rotations from their reference values.
\textbf{(h)} Smallest singular value of the final overlap. The distances in \textbf{(b)} and \textbf{(g)} are $\|B-B_{\rm ref}\|_F/2$ after sign alignment. The extrema in \textbf{(d)}--\textbf{(h)} are taken over both exchanges. At $N_t=1920$ the small values in \textbf{(a)} reflect numerical precision. The zero distances in \textbf{(b,g)} are omitted on the logarithmic scale.}\label{FigS4}
\end{figure}

\noindent
Two time scales enter the braiding process. The evolution within a period is resolved by $N_t$ time steps, while a second mesh specifies the configurations of the vortices along the exchange path. The effect of varying $N_t$ at fixed path resolution is illustrated in Fig.{\,}\ref{FigS4}.

The bulk gaps in Fig.{\,}\ref{FigS1}(b) were evaluated for $N_t=120$, $240$, $480$, and $960$. For the exchanges, the corresponding values are $240$, $480$, $960$, and $1920$. For the $161$-point paths in Fig.{\,}\ref{FigS4}, the $1920$-step calculation provides the reference. At $480$ steps the larger of the two Kato distances is $9.76\times10^{-9}$. The largest changes in direct rotations are $4.30\times10^{-6}$ and $2.32\times10^{-6}$ at $4864T$ and $8192T$, respectively; see Figs.{\,}\ref{FigS4}(b) and \ref{FigS4}(g). On this path mesh, the Yang--Baxter residual varies from $7.8175\times10^{-4}$ to $7.8188\times10^{-4}$ over the range of $N_t$ considered.

For the comparison of the $81$-, $161$-, $321$-, and $641$-point paths, the same initial Majorana basis is used throughout. At points common to the meshes, the sine of the largest principal angle between the subspaces is bounded by $\ProjectorSineMax$. The normalized change in either holonomy relative to the $641$-point result is at most $\KatoMeshChangeMax$. The minimum eigenphase separation of the four modes from the remaining states along the two paths is $\SpectralIsolationMin$.

For the $78$ matrices considered here ($12$ Kato holonomies and $66$ polar rotations obtained by direct propagation along the undeformed paths), the largest deviations from orthogonality and unit determinant are $8.78\times10^{-15}$ and $6.77\times10^{-15}$, respectively. Changing the basis used to construct the projectors leaves the Kato holonomy unchanged to within $1.98\times10^{-14}$.

The dependence of $W_{\rm path}^{(M)}$ on $M$ is more pronounced. For $B_{01}$ at $4864T$, increasing $M$ from $321$ to $641$ changes the minimum weight from $0.907656$ to $0.940021$. For $B_{13}$ the corresponding values are $0.931138$ and $0.941274$. The changes of $0.032365$ and $0.010136$ both exceed the prescribed tolerance of $0.002$. The two meshes give the same classification in Table{\,}\ref{Table1}, although the minimum weight along the path has yet to converge. The agreement at the common mesh points alone gives no estimate of the interpolation error between them.

\section{Quasienergy Splitting and Braiding Error}\label{SCLHG}
\noindent
The increase in the braiding error with exchange time is most pronounced for the smallest vortex separations, for which the overlap of the Majorana wave functions is largest. The errors for different geometries can be compared by considering the relative phase accumulated during an exchange.

For a given path, the largest absolute eigenphase of the one-period rotation after removal of the common $\pi$ phase is integrated over $0\leq s\leq1$ by the trapezoidal rule. For each geometry, $\delta_\pi^{\rm int}$ denotes the larger of the two integrals and $d_{\rm ideal}$ in the following fit is the larger of the two exchange errors. For the five geometries in Fig.{\,}\ref{FigS3}, the data are well described by
\begin{equation}
 d_{\rm ideal}(N_{\rm c})\simeq
 A N_{\rm c}\delta_\pi^{\rm int},
 \qquad A=\SplittingLawA, \label{eqS21}
\end{equation}
with $R^2=\SplittingLawRsq$. In Fig.{\,}3(c) of the main text the abscissa is $N_{\rm c}\delta_\pi^{\rm int}$, with $N_{\rm c}=\tau/T$. Allowing for a constant term changes the slope by $0.63\%$ and gives an intercept of $2.47\times10^{-3}$, or $0.40\%$ of the range of the observed errors. The coefficient $A$ pertains to the drive and paths considered here. For each of the three values of $a$, the largest sample considered at that separation was used for the exponential fit. The corresponding values of $(N,a)$ are $(28,6)$, $(32,7)$, and $(32,8)$. A linear fit of $\ln\delta_\pi^{\rm int}$ as a function of the minimum vortex separation gives an effective decay length $\xi=\SplittingXi$ in lattice units, with $R^2=0.997729$.

An independent comparison can be made for $N=32$ and $a=7.5$, intermediate between $a=7$ and $a=8$. The splitting for this configuration was evaluated before the direct propagation. The value of $A$, the eight exchange times, and the threshold $d_{\rm ideal}=0.05$ were fixed in advance. Eq.{\,}\eqref{eqS21} then gives a crossing at $\tau\simeq6975.05T$. Both the calculated and the predicted errors lie below $0.05$ at $6656T$ and above it at $7168T$.

The slope obtained by direct propagation differs from the prediction by \BlindSlopeError. The RMS and the maximum absolute differences in $d_{\rm ideal}$ are $\BlindRMSE$ and $\BlindMaxError$, respectively. This comparison tests the interpolation in the vortex separation for the same family of paths, without fitting any parameter to the dynamics at $a=7.5$.
\section{Evolution in the Kato Frame}\label{KFLGT}
\noindent
The splitting in Eq.{\,}\eqref{eqS21} sets the scale of the error. To determine the rotation of the four Majorana modes, the evolution over a single driving period is expressed in the parallel-transported frame $F_K(s)$ at each vortex configuration. Removing the phase acquired at the Floquet zone edge gives
\begin{align}
 Q(s)&=\operatorname{polar}\!\left[
 \eta_\pi F_K^T(s)O_F(s)F_K(s)\right],
 \quad \eta_\pi=-1,\nonumber\\
 L(s)&=\log Q(s)\in\mathfrak{so}(4).
 \label{eqS22}
\end{align}
For an invariant subspace of $O_F(s)$ the restricted operator is orthogonal. The polar factor in Eq.{\,}\eqref{eqS22} removes small numerical deviations from orthogonality. Since the eigenphases of the four modes are close to $\pi$, multiplication by $\eta_\pi$ places the block close to $I$, on the branch with determinant $+1$. Polar decomposition alone does not fix the sign of the determinant. The real skew-symmetric logarithm is continued along the path. The largest absolute eigenphase of $Q(s)$ and the difference between $e^{L(s)}$ and $Q(s)$ are monitored at each step.

For uniform motion, $s(u)=u$, the first two terms of the continuum Magnus expansion are{\,}\cite{Magnus1954, Blanes2009}
\begin{align}
 \Omega_1(N_{\rm c})&=N_{\rm c}\int_0^1L(s_1)\,ds_1,\nonumber\\
 \Omega_2(N_{\rm c})&=\frac{N_{\rm c}^2}{2}
 \int_0^1ds_1\int_0^{s_1}ds_2
 [L(s_1),L(s_2)].
 \label{eqS23}
\end{align}
The first term accounts for the leading dependence of the error on $N_{\rm c}$. The second depends on the commutator of the generators at different points along the path. For long exchanges, higher orders can become appreciable. Retaining the order of all the one-period rotations gives
\begin{equation}
 B_{\rm pred}(N_{\rm c})=B_K
 \overleftarrow{\prod}_{n=1}^{N_{\rm c}}e^{L(s_n)}.
 \label{eqS24}
\end{equation}
Here, $s_n=s[(n-\tfrac12)/N_{\rm c}]$, and the earliest period acts on the right. The only inputs are the one-period Floquet operators and the Kato frame along the path. In particular, the coefficient $A$ of Eq.{\,}\eqref{eqS21} does not enter Eq.{\,}\eqref{eqS24}.

\begin{figure}[!t]
 \centering
 \includegraphics[width=0.80\columnwidth]{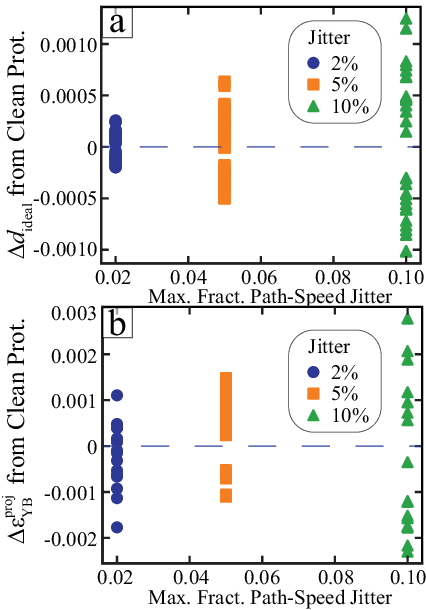}
\caption{\textbf{Effect of variations in the exchange velocity.}
\textbf{(a)} Change in the distance from the ideal braid, $\Delta d_{\rm ideal}=d_{\rm ideal}^{\rm jitter}-d_{\rm ideal}^{\rm clean}$.
\textbf{(b)} Change in the normalized Yang--Baxter residual $\epsilon_{\rm YB}^{\rm proj}=\|XYX-YXY\|_F/2$, where $X=B_{01}$ and $Y=B_{13}$ are obtained by propagating the two exchanges separately. Both changes are measured relative to uniform motion at the same exchange time. The horizontal lines mark zero change. Each amplitude comprises eight realizations at each of two exchange times, $4864T$ and $8192T$, giving $32$ points in \textbf{(a)} and $16$ in
\textbf{(b)}.}\label{FigS5}
\end{figure}
\begin{figure}[!tbp]
 \centering
 \includegraphics[width=0.85\columnwidth]{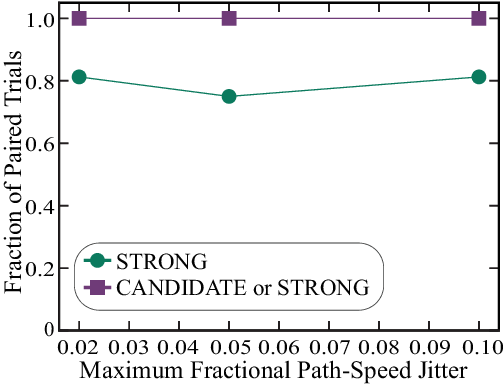}
\caption{\textbf{Fraction of exchange pairs satisfying the bounds in Table{\,}\ref{Table1}.} 
Each pair consists of $B_{01}$ and $B_{13}$ for the same exchange time and velocity profile. Of the $16$ pairs at each amplitude, $13$, $12$, and $13$ satisfy the STRONG criteria at $2\%$, $5\%$, and $10\%$, respectively (circles). All pairs satisfy at least the CANDIDATE criteria (squares).}\label{FigS6}
\end{figure}

The relation of Eq.{\,}\eqref{eqS24} to the discrete adiabatic evolution{\,}\cite{Costa2022Discrete} can be seen by considering two successive vortex configurations. Let $V_n$ denote the orthogonal polar factor of $P_{n+1}P_n+(I-P_{n+1})(I-P_n)$. For non-singular overlap of the two subspaces, the parallel transport of Eq.{\,}\eqref{eqS10} on the same mesh yields $V_nF_n=F_{n+1}$. Since the range of $P_n$ is invariant under $O_F(s_n)$, one obtains
\[
 V_n\eta_\pi O_F(s_n)F_n=F_{n+1}Q(s_n).
\]
The additional rotation $V_n$ enters the adiabatic comparison only. In the direct propagation of Eq.{\,}\eqref{eqS17} the four modes evolve under the action of the one-period Floquet operators alone.

The approximations entering this expression can be seen directly from Eq.{\,}\eqref{eqS17}. Let $F_n=F_K(s_n)$ for $n=1,\ldots,N_{\rm c}$ and $F_0=F_K(0)$. The components of $\Phi_n$ in the instantaneous subspace and its orthogonal complement are specified by
\begin{align*}
 a_n&=F_n^T\Phi_n,\\
 \chi_n&=(I-F_nF_n^T)\Phi_n,
\end{align*}
with $a_0=I$ and $\chi_0=0$. For an exact invariant subspace, $F_n^T\eta_\pi O_F(s_n)=Q_nF_n^T$, where $Q_n=Q(s_n)$. Writing $S_n=F_n^TF_{n-1}$ gives the exact recurrence
\[
 a_n=Q_n\left(S_na_{n-1}+F_n^T\chi_{n-1}\right).
\]
The last cycle is evaluated at the midpoint of the final time interval. At the endpoint $F_{\rm e}=F_K(1)=F_0B_K$, and the overlap with the initial frame reads
\[
 M_{\rm dir}=B_K\left(
 F_{\rm e}^TF_{N_{\rm c}}a_{N_{\rm c}}
 +F_{\rm e}^T\chi_{N_{\rm c}}\right).
\]
For a smooth Kato frame, $F_K^T\partial_sF_K=0$. The linear term in the expansion of $S_n$ about $s_n$ vanishes, leaving a correction of second order in the spacing of neighboring configurations. The same argument applies to the final half step. Neglecting these overlap corrections and the terms that involve $\chi_n$ gives $M_{\rm dir}\simeq B_KQ_{N_{\rm c}}\cdots Q_1$. For a well-conditioned endpoint overlap, the polar rotation then satisfies $B_{\rm dir}\simeq B_{\rm pred}$. In particular, this approximation omits amplitudes that leave the Majorana subspace and subsequently return. The local expansion of $S_n$ alone gives no bound on their cumulative contribution. For degenerate eigenspaces, non-adiabatic corrections to the Wilczek--Zee holonomy have been derived by means of adiabatic perturbation theory{\,}\cite{Rigolin2010Degenerate}. For slowly modulated Floquet systems, changes in the micromotion also contribute to non-adiabatic corrections{\,}\cite{Weinberg2017Floquet}.

At $a=7.5$, the RMS differences from direct propagation are $\OrderedBlindIdealRMSE$ for the deviation from the ideal exchange and $\OrderedBlindMatrixRMSE$ for the normalized Frobenius distance between the coherent matrices. Both the multiplication order and the branch of the logarithm were fixed before this comparison.

Table{\,}\ref{tab:prfour_matrix_comparison} compares the two truncations of the Magnus expansion with the ordered product in Eq.{\,}\eqref{eqS24}. For the five reference geometries, the RMS matrix distance falls from $6.575\times10^{-3}$ at second order to $1.436\times10^{-3}$ for the ordered product. This difference is mainly due to the results obtained for the smallest vortex separation. Upon excluding the $20$ rotations at $a=6$, the corresponding RMS distances for the remaining $30$ rotations amount to $1.784\times10^{-3}$ and $1.778\times10^{-3}$, respectively. At $a=7.5$ the two values differ by less than $10^{-6}$. For the $50$ reference rotations the second Magnus term improves the prediction of the matrix even as the RMS difference in the scalar $d_{\rm ideal}$ increases from $2.16\times10^{-3}$ to $5.85\times10^{-3}$.

\begin{table}[tbp]
\centering
\caption{\textbf{Comparison of the coherent rotations.}
RMS values of $\|B_{\rm app}-B_{\rm dir}\|_F/2$ for the two elementary exchanges. The reference set comprises $50$ rotations for the five geometries of Fig.{\,}\ref{FigS3} at five durations. The comparison at $N=32$, $a=7.5$ comprises $16$ rotations at eight durations. The first two rows retain one and two terms of the Magnus expansion, respectively.}
\label{tab:prfour_matrix_comparison}
\setlength{\tabcolsep}{3pt}
\begin{ruledtabular}
\begin{tabular}{lcc}
$B_{\rm app}$ & Reference set & $a=7.5$\\
\hline
$B_K e^{\Omega_1}$ &
$4.713\times10^{-2}$ & $9.328\times10^{-4}$\\
$B_K e^{\Omega_1+\Omega_2}$ &
$6.575\times10^{-3}$ & $6.677\times10^{-4}$\\
$B_{\rm pred}$ &
$1.436\times10^{-3}$ & $6.685\times10^{-4}$\\
\end{tabular}
\end{ruledtabular}
\end{table}

\begin{figure*}[t]
 \centering
 \includegraphics[width=0.96\textwidth]{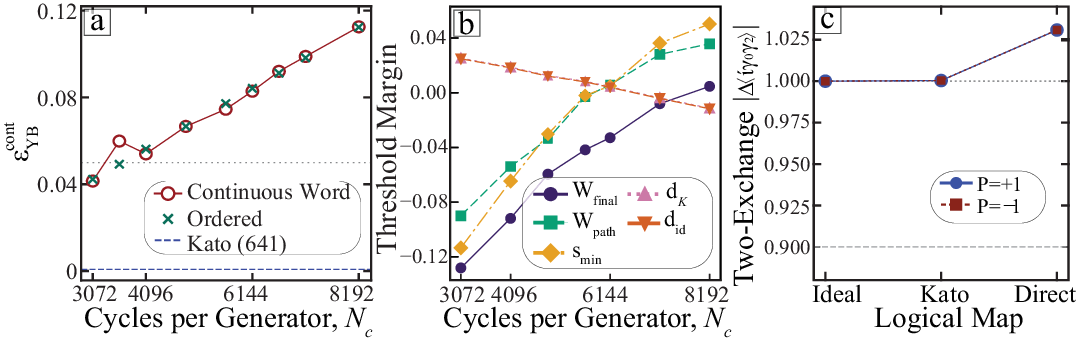}
\caption{\textbf{Successive exchanges of time vortices.}
\textbf{(a)} Unnormalized Yang--Baxter residual for the two sequences of three exchanges. Open circles give the result of uninterrupted propagation [Eq.{\,}\eqref{eqS20}] and crosses the result of composing the rotations in Eq.{\,}\eqref{eqS24} on the $81$-point mesh. The dotted line marks $0.05$. The dashed line gives the Kato result on the $641$-point mesh.
\textbf{(b)} Margins relative to the STRONG bounds in Table{\,}\ref{Table1} at the seven exchange times in Table{\,}\ref{Table2}. For $W_{\rm final}$, $W_{\rm path}$, and $s_{\min}$, the lower bound is subtracted from the smaller of the two values. For $d_K$ and $d_{\rm id}$, the larger value is subtracted from the upper bound. A non-negative margin satisfies the corresponding bound.
\textbf{(c)} Absolute difference between the expectation values of $i\gamma_0\gamma_2$ for the two orders of exchange at fixed total parity. Direct propagation uses $4864T$ per exchange and a single final polar decomposition. The blue circles ($P=+1$) and red squares ($P=-1$) nearly coincide. The dotted and dashed lines mark the ideal value of $1$ and the lower bound of $0.90$, respectively.}\label{FigS7}
\end{figure*}
A constant change of the initial frame, $F_K(s)\mapsto F_K(s)R$ with $R\in SO(4)$, induces the transformations
\begin{align*}
 Q(s)&\mapsto R^TQ(s)R,
 &L(s)&\mapsto R^TL(s)R,\\
 B_K&\mapsto R^TB_KR,
 &B_{\rm pred}&\mapsto R^TB_{\rm pred}R,
\end{align*}
provided the same branch of the logarithm is followed. The largest numerical deviation from this covariance of the ordered product is $1.22\times10^{-13}$.

\section{Variations in the Exchange Velocity}\label{TPA}
\noindent
The time spent by the vortices in different parts of an exchange path can be varied without changing the path itself. For this purpose, the velocity is taken proportional to $1+\alpha f(u)$, where $f$ is a random Fourier series with six harmonics. The sine and cosine coefficients are independent Gaussian variables weighted by $m^{-3/2}$ for harmonic $m$. The sampled mean is subtracted and the field is scaled to $\max|f|=1$. The integral of the velocity from $0$ to $u$ is divided by its integral over the full interval,
giving $s(0)=0$ and $s(1)=1$.

\begin{figure*}[t]
\centering
\includegraphics[width=0.98\textwidth]{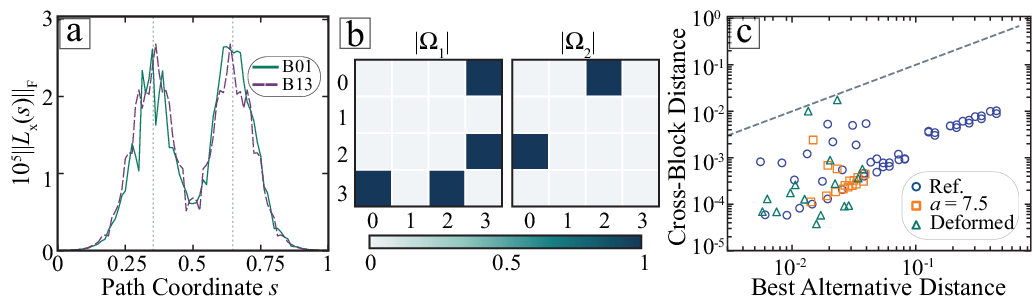}
\caption{\textbf{Coupling between moving and stationary vortices.}
\textbf{(a)} Frobenius norm of the off-diagonal blocks of the single-period generator for $N=32$ and $a=8$. The dotted lines indicate the two points of closest approach to a stationary vortex.
\textbf{(b)} Absolute matrix elements of the first and second Magnus terms for $B_{13}$ at the same geometry. Each matrix is divided by its largest absolute entry. Rows and columns are ordered from $0$ to $3$.
\textbf{(c)} Normalized distance from the directly propagated polar rotation for the moving and stationary partition versus the smaller distance for the other two partitions. All three products retain only the off-diagonal blocks of $L(s)$ in the respective partition. The dashed line indicates equality. The $50$ reference, $16$ intermediate and $16$ deformed exchanges include coincident or nearly coincident points.}
\label{FigS8}
\end{figure*}

For each of the amplitudes $\alpha=0.02$, $0.05$, and $0.10$, the same eight realizations are used for both exchanges at $4864T$ and $8192T$. Each amplitude gives $16$ pairs, or $32$ individual rotations, for a total of $96$ rotations. For the timing and path variations in this and the following section, the weight along the path is evaluated using the nearest of the $81$ reference configurations. The convergence study of Sect.{\,}\ref{FDPRC} and the continuous sequences in Table{\,}\ref{Table2} use the interpolation in Eq.{\,}\eqref{eqS19}.

For the comparison in this section and in Sect.{\,}\ref{EPD}, the rotations for the two elementary exchanges are obtained
separately. Writing $X=B_{01}$ and $Y=B_{13}$ for these rotations, the residual quoted for their products is $\epsilon_{\rm YB}^{\rm proj}=\|XYX-YXY\|_F/\sqrt4$. This normalization also applies to the deformed paths. In Eq.{\,}\eqref{eqS20}, each sequence is propagated continuously and the norm is unnormalized.

As shown in Fig.{\,}\ref{FigS5}(a), a modulation of the velocity can either increase or decrease the distance from the ideal exchange. All $96$ distances remain below $0.05$. The RMS differences between the predictions of Eq.{\,}\eqref{eqS24} and the directly calculated errors range from $1.08\times10^{-4}$ to $1.29\times10^{-4}$ for the three amplitudes. For uniform motion, $\epsilon_{\rm YB}^{\rm proj}$ is already $0.0335$ at $4864T$ and $0.0561$ at $8192T$. Fig.{\,}\ref{FigS5}(b) gives the change relative to the corresponding value for uniform motion.

All $48$ pairs satisfy the CANDIDATE bounds, and $38$ also satisfy the STRONG bounds; see Fig.{\,}\ref{FigS6}. Of the $24$ pairs considered at each exchange time, $14$ satisfy the STRONG criteria at $4864T$ and all $24$ at $8192T$. Omitting $W_{\rm path}$ leaves these counts unchanged. In each of the ten remaining pairs the smaller final weight is below $0.95$. The largest value of $\epsilon_{\rm YB}^{\rm proj}$ at $4864T$ is $0.03561$, whereas the smallest value at $8192T$ is $0.05393$. At $2\%$ modulation, the fraction satisfying the STRONG bounds is $13/16=0.8125$, below the chosen threshold of $0.90$. For the $2\%$ and $5\%$ ensembles taken together, the median and maximum of $\epsilon_{\rm YB}^{\rm proj}$ are $0.04498$ and $0.05758$, respectively, exceeding the prescribed bounds of $0.02$ and $0.05$. 

\begin{table}
\centering
\caption{Dependence of $p_{01}$ on the number of time steps per period $N_t$ and the number of path points $N_s$ for $B_{13}$ at $N=24$, $a=6$ and $8192T$. The initial state is $|00\rangle$. The superscripts $\mathrm{ord}$ and $\mathrm{rev}$ refer to the two orders of the single-period rotations. $D_{\rm ord}=\|B_{\rm pred}-B_{\rm dir}\|_F/2$.}
\label{tab:readout_mesh}
\footnotesize
\setlength{\tabcolsep}{3.0pt}
\begin{tabular}{rrrrrr}
\hline\hline
$N_t$ & $N_s$ & $p_{01}^{M}$ & $p_{01}^{\rm ord}$ & $p_{01}^{\rm rev}$ & $D_{\rm ord}$ \\
\hline
480 & 81 & 0.0079618 & 0.0079748 & 0.3592743 & $6.05\!\times\!10^{-4}$ \\
480 & 161 & 0.0079618 & 0.0079837 & 0.3599964 & $1.21\!\times\!10^{-4}$ \\
480 & 321 & 0.0079618 & 0.0079638 & 0.3598804 & $6.21\!\times\!10^{-6}$ \\
480 & 641 & 0.0079618 & 0.0079637 & 0.3598848 & $6.68\!\times\!10^{-6}$ \\
480 & 1281 & 0.0079618 & 0.0079626 & 0.3598844 & $7.37\!\times\!10^{-6}$ \\
\hline
960 & 81 & 0.0079626 & 0.0079755 & 0.3592847 & $6.05\!\times\!10^{-4}$ \\
960 & 161 & 0.0079626 & 0.0079845 & 0.3600068 & $1.21\!\times\!10^{-4}$ \\
960 & 321 & 0.0079626 & 0.0079645 & 0.3598908 & $6.21\!\times\!10^{-6}$ \\
\hline
1920 & 81 & 0.0079627 & 0.0079757 & 0.3592873 & $6.05\!\times\!10^{-4}$ \\
1920 & 161 & 0.0079627 & 0.0079846 & 0.3600093 & $1.21\!\times\!10^{-4}$ \\
\hline\hline
\end{tabular}
\end{table}

\begin{figure*}
\centering
\includegraphics[width=0.98\textwidth]{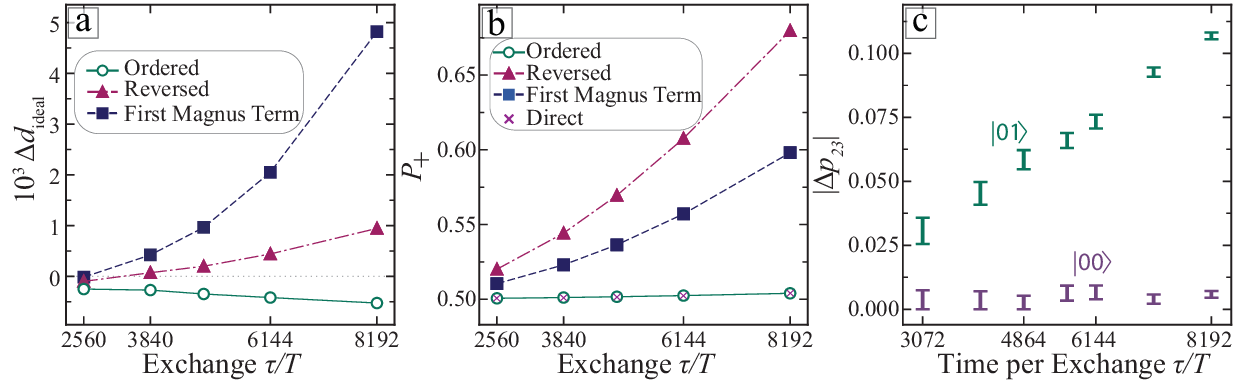}
\caption{\textbf{Pair parities at finite exchange times.}
\textbf{(a)} Difference $\Delta d_{\rm ideal}=d_{\rm ideal}(B)-d_{\rm ideal}(B_{\rm dir})$ for $B_{13}$ at $N=24$ and $a=6$. The three rotations $B$ are obtained from Eq.{\,}\eqref{eqS24}, by reversing the order of its single-period factors, and by retaining the first Magnus term.
\textbf{(b)} Probability of finding $i\gamma_0\gamma_1=+1$ for the initial state $|00\rangle$. The crosses give $(1+p_{01}^M)/2$ from direct propagation. The bounds $b_{01}/2$ are smaller than the symbols. In \textbf{(a)} and \textbf{(b)}, $N_t=480$ and $N_s=81$.
\textbf{(c)} Bounds on the absolute difference in $\langle i\gamma_2\gamma_3\rangle$ between the two uninterrupted sequences in Eq.{\,}\eqref{eqS20} at $N=32$, $a=8$ and $N_t=480$. Each vertical line gives the interval allowed by the bound on the contribution of the remaining modes.}
\label{FigS9}
\end{figure*}

\begin{figure*}
\centering
\includegraphics[width=0.97\textwidth]{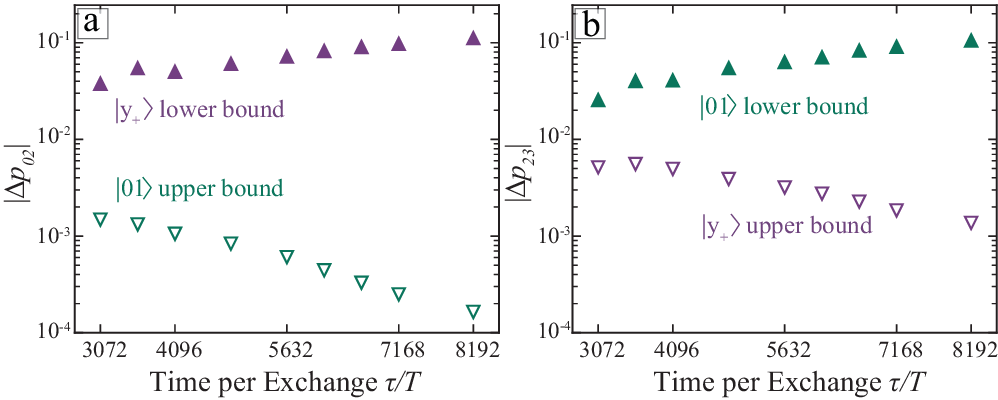}
\caption{\textbf{Pair parities in the odd sector.} Bounds on the absolute differences in \textbf{(a)} $\langle i\gamma_0\gamma_2\rangle$ and \textbf{(b)} $\langle i\gamma_2\gamma_3\rangle$ between the two uninterrupted sequences in Eq.{\,}\eqref{eqS20} for $N=32$, $a=8$ and $N_t=480$. Filled upward and open downward triangles give lower and upper bounds, respectively, from Eq.{\,}\eqref{eq:paritybound}. The two initial states are $|01\rangle$ and the eigenstate $|y_+\rangle$ of $i\gamma_0\gamma_2$ with eigenvalue $+1$ in the odd sector. Both ordinates are logarithmic.}
\label{FigS10}
\end{figure*}

\begin{table}
\centering
\caption{Dependence of the bounds in Fig.{\,}\ref{FigS10} on the number of time steps per period. Here $U_{ij}(s)$ and $L_{ij}(s)$ denote upper and lower bounds on $|\Delta p_{ij}|$ for the initial state $|s\rangle$. Upper bounds are rounded upwards and lower bounds downwards.}
\label{tab:odd_mesh}
\footnotesize
\setlength{\tabcolsep}{2.6pt}
\begin{tabular}{rrrrrr}
\hline\hline
$N_{\rm c}$ & $N_t$ & $U_{02}(01)$ & $L_{02}(y_+)$ & $U_{23}(y_+)$ & $L_{23}(01)$ \\
\hline
4096 & 480 & 0.0010550 & 0.0501361 & 0.0049496 & 0.0408313 \\
4096 & 960 & 0.0010561 & 0.0500654 & 0.0049475 & 0.0408272 \\
\hline
8192 & 480 & 0.0001641 & 0.1115146 & 0.0013665 & 0.1054795 \\
8192 & 960 & 0.0001638 & 0.1115298 & 0.0013674 & 0.1054869 \\
\hline\hline
\end{tabular}
\end{table}

\begin{figure*}
\centering
\includegraphics[width=0.98\textwidth]{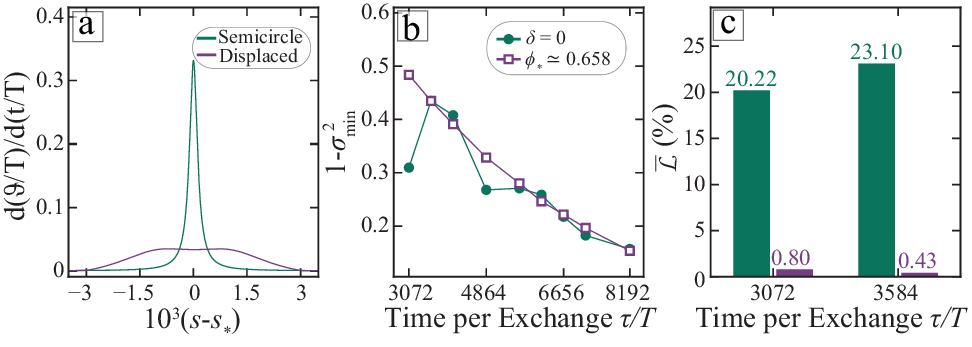}
\caption{\textbf{Motion near a bond midpoint.}
\textbf{(a)} Rate of change of the delay at the closest bond for $B_{01}$ at $3584T$ along the semicircle and the locally displaced path.
\textbf{(b)} \textbf{(b)} Loss $1-\sigma_{\min}^2$ at the end of the local $B_{01}$ passage on the semicircle, maximized over normalized initial four-mode states for fixed initial phase $\delta$
or fixed phase $\phi_\ast$ at closest approach.
\textbf{(c)} Mean final loss for the two uninterrupted sequences in Eq.{\,}\eqref{eqS20}, with the same colors as in \textbf{(a)}. In \textbf{(b)} and \textbf{(c)}, $N_t=1920$.}
\label{FigS11}
\end{figure*}

\begin{table*}
\caption{\textbf{Three successive exchanges along the locally displaced paths.}
The extrema and distances are defined as in Table{\,}\ref{Table2}. The projectors and Kato holonomies along the displaced paths are calculated at $641$ positions with $480$ time steps per period. $N_t$ refers to the direct propagation. The last column gives the minimum path weight evaluated at the end-of-period positions instead of the midpoint positions in Eq.{\,}\eqref{eqS19}.}
\label{tab:motion}
\centering
\begin{ruledtabular}
\begin{tabular}{rrrrrrrrr}
$N_{\rm c}$ & $N_t$ & $\epsilon_{\rm YB}^{\rm cont}$ & $\min W_{\rm final}$ & $\min W_{\rm path}$ & $\min s_{\min}$ & $\max d_K$ & $\max d_{\rm id}$ & $\min W_{\rm path}^{\rm end}$\\
\hline
3072 & 960 & 0.042888 & 0.98958 & 0.96408 & 0.98983 & 0.02344 & 0.02384 & 0.95965\\
3072 & 1920 & 0.042889 & 0.98958 & 0.96408 & 0.98983 & 0.02344 & 0.02384 & 0.95965\\
3584 & 960 & 0.049328 & 0.99436 & 0.96642 & 0.99442 & 0.02693 & 0.02733 & 0.96384\\
3584 & 1920 & 0.049329 & 0.99436 & 0.96642 & 0.99441 & 0.02693 & 0.02733 & 0.96384\\
\end{tabular}
\end{ruledtabular}
\end{table*}

\section{Deformations of the Exchange Path}\label{EPD}
\noindent
For the semicircular paths in Eq.{\,}\eqref{eqS8}, the distance between the two moving vortices remains constant throughout the exchange. To investigate the effect of varying this distance, the radius $R_0$ of each semicircle is replaced by
\begin{equation}
 R(s)=R_0[1+\epsilon\sin^2(\pi s)],
 \qquad \epsilon=\pm0.05,\pm0.10. \label{eqS25}
\end{equation}
The initial and final positions of the vortices and the orientation of the exchange are unchanged. The largest displacement occurs halfway along the path, where $R(1/2)-R_0=\epsilon R_0$. For $R_0=8$, its magnitude is $0.4$ or $0.8$ in lattice units. The comparison concerns the sampled paths with the same vortex braid. The delay in Eq.{\,}\eqref{eqS3} is undefined if a vortex coincides with a bond midpoint.

For both exchanges, the four Majorana $\pi$ modes remain localized at the vortex cores and spectrally isolated from the remaining states at all sampled configurations. The weights at the boundary and the overlaps of consecutive frames satisfy the bounds used in selecting the subspace. On the $81$-point mesh, the largest distance of a Kato holonomy from the ideal exchange is $\DeformedKatoIdealMax$. The normalized Yang--Baxter residual $\|B_{01}B_{13}B_{01}-B_{13}B_{01}B_{13}\|_F/\sqrt{4}$ does not exceed $\DeformedKatoYBMax$, and the unnormalized Frobenius norm of the commutator remains above $\DeformedOrderMin$.

At a fixed exchange time of $8192T$, the larger of the two deviations from the ideal braid decreases from $0.0553$ to $0.0152$ upon reducing $\epsilon$ from $0.10$ to $-0.10$. Although the moving vortices come closer to one another, the closest approach along either path occurs between a moving and a stationary vortex. The minimum distance between these vortices increases from $9.24$ to $10.51$ lattice units over the same range of $\epsilon$. For the four deformations at $4864T$ and $8192T$, the RMS differences between the predictions of Eq.{\,}\eqref{eqS24} and the direct results are $\DeformedNoFitIdealRMSE$ for $d_{\rm ideal}$ and $\DeformedNoFitYBRMSE$ for $\epsilon_{\rm YB}^{\rm proj}$.

For the same $16$ exchanges, the RMS value of $\|B_{\rm pred}-B_{\rm dir}\|_F/2$ amounts to $5.10\times10^{-3}$. The variation of the Majorana subspace in the vicinity of $s=1/2$ is particularly pronounced for $B_{13}$ and $\epsilon=-0.05$. At $s=1/2$ the distance of one of the moving vortices from the bond midpoint $(-3\sqrt{3}/2,0)$ is only $0.001924$ in units of the bond length. Let $F_-$ and $F_+$ denote orthonormal frames at the midpoints of the two adjacent driving periods, $s_\pm=1/2\pm1/(2N_{\rm c})$. The smallest singular value of $F_-^TF_+$ amounts to $0.7851$ at $4864T$ and $0.8579$ at $8192T$. For the undeformed path, the corresponding values are $0.9737$ and $0.9902$, respectively.

To examine the accuracy of the interpolation of $L$, the frame at $s=1/2$ was parallel transported in a single step to each of the positions considered. Let $L_{\rm int}$ denote the linear interpolation of $L$ between neighboring points of the $81$-point mesh. For $\epsilon=-0.05$, the relative deviation $\|L_{\rm int}-L\|_F/\|L\|_F$ at either of the two positions $s_\pm$ is as large as $27.4\%$ at $4864T$ and $21.1\%$ at $8192T$. For the undeformed path, it remains below $0.08\%$ in both cases. Neither leakage nor error accumulated during the course of the exchange can be inferred from these local deviations alone.

Of the eight pairs of exchanges, seven have $d_{\rm ideal}<0.05$ for both $B_{01}$ and $B_{13}$. For each of the eight pairs on the $81$-point mesh, at least one exchange has $W_{\rm path}<0.85$. In seven of them, at least one of the two exchanges also has $W_{\rm final}<0.90$ or $s_{\min}<0.85$.

For $\epsilon=-0.10$ and $\tau=8192T$, the smaller values of $W_{\rm final}$ and $s_{\min}$ are $0.9591$ and $0.9145$, respectively. Both exchanges satisfy the STRONG bounds on $W_{\rm final}$, $s_{\min}$, $d_K$, and $d_{\rm ideal}$ in Table{\,}\ref{Table1}. Only $W_{\rm path}$ for $B_{13}$ falls below the CANDIDATE bound. The value of $0.8454$ obtained on the $81$-point mesh differs from the threshold by $0.0046$. Using the nearest projector on the $161$- and $321$-point meshes gives $W_{\rm path}=0.8643$ and $0.8595$ for $B_{13}$ and $0.9159$ and $0.9292$ for $B_{01}$, respectively. Both exchanges thus satisfy the CANDIDATE bounds on either of the two finer meshes. The minimum weight along the path has not converged.

\section{Coupling to the Stationary Vortices}\label{sec:stationary}
\noindent
To determine the contribution of the two stationary vortices to the rotation of the Majorana modes, let $P_{\rm m}$ project onto the two modes initially localized at the vortices to be exchanged and let $P_{\rm s}=I_4-P_{\rm m}$. The two projectors are constant in the parallel-transported frame. For $B_{01}$ the moving and stationary pairs are $\{0,1\}$ and $\{2,3\}$, respectively, and for $B_{13}$ they are $\{1,3\}$ and $\{0,2\}$.

For a matrix $X$ in this frame, the terms coupling one pair of modes to the other are given by
\[
 \mathcal C(X)=P_{\rm m}XP_{\rm s}+P_{\rm s}XP_{\rm m}.
\]
The remaining terms, $\mathcal D(X)=X-\mathcal C(X)$, act within each pair separately. Under a change of basis, $\mathcal C(X)$ and $\mathcal D(X)$ transform in the same way as $X$, provided that the two projectors are transformed along with it.

For undeformed paths, moving vortices are a distance $2a$ apart. It follows from Eq.{\,}\eqref{eqS8} that the shortest distance from either moving vortex to a stationary one is
\[
 r_{\rm ms}(s)=a\sqrt{6-2|\cos(\pi s)|-4\sin(\pi s)}.
\]
The minimum value $(\sqrt{5}-1)a$ is attained twice, at $s_*=\arctan(2)/\pi$ and $1-s_*$. As illustrated in
Fig.{\,}\ref{FigS8}(a), the two maxima of $\|\mathcal C[L(s)]\|_F$ occur close to these positions. For each of the twelve undeformed paths, the maximum in either half of the path lies within two mesh intervals of the corresponding minimum of $r_{\rm ms}(s)$ on the $81$-point grid.

The effect of these couplings on the first two terms of the Magnus expansion can be seen directly from Eq.{\,}\eqref{eqS23}.
Let $L_\times=\mathcal C(L)$. Since the product of two block-off-diagonal matrices of this form is block diagonal,
$\mathcal C([L_\times(s),L_\times(s')])=0$. Even if only the couplings between the two pairs are retained in $L$, their commutator can give rise to a rotation within each pair at second order. In the case of $B_{13}$, the $23$ matrix element of $\int_0^{1/2}L(s)\,ds$ is the largest in absolute value. For the second half of the path, the corresponding integral is dominated by the $03$ matrix element. Denoting by $E_{ij}$ the matrix with a single nonzero entry equal to unity at $(i,j)$ and setting $J_{ij}=E_{ij}-E_{ji}$, one obtains $[J_{03},J_{23}]=-J_{02}$. The resulting rotation thus involves the modes localized at the two stationary vortices $0$ and $2$.

For the full generator, trapezoidal integration of Eq.{\,}\eqref{eqS23} on the $81$-point mesh yields, for each of the twelve undeformed and eight deformed paths,
\begin{align*}
 \frac{\|\mathcal C(\Omega_1)\|_F^2}{\|\Omega_1\|_F^2}
 &>0.9996,\\
 \frac{\|P_{\rm s}\Omega_2 P_{\rm s}\|_F^2}{\|\Omega_2\|_F^2}
 &>0.9996 .
\end{align*}
Each ratio refers to the squared norm of the corresponding Magnus term. The relative magnitudes of the two terms depend on the exchange time. In Fig.{\,}\ref{FigS8}(b), the absolute matrix elements of $\Omega_1$ and $\Omega_2$ for $B_{13}$ at $N=32$ and $a=8$ are divided by the largest absolute element of each matrix separately.

To examine the relative importance of the two contributions to $L$, the ordered product in Eq.{\,}\eqref{eqS24} was evaluated with $L$ replaced in turn by $\mathcal C(L)$ and $\mathcal D(L)$. The same $B_K$ and the same directly calculated rotations were used in both cases. For the $50$ reference rotations, the RMS distances from direct propagation are $4.477\times10^{-3}$ and $0.2665$, respectively. The corresponding values are $6.904\times10^{-4}$ and $0.04091$ for the $16$ rotations at $a=7.5$, and $5.072\times10^{-3}$ and $0.02977$ for the $16$ exchanges along the deformed paths.

The four modes can be divided into two pairs in three different ways. For each choice, retaining only the couplings between the pairs leaves four independent elements of the skew-symmetric generator. As shown in Fig.{\,}\ref{FigS8}(c), for every one of the $82$ rotations the closest agreement with direct propagation is obtained when the moving modes form one pair and the stationary modes the other. The distance is at least $32\%$ larger for either alternative. The smallest ratio occurs for $B_{13}$ at $\epsilon=-0.05$ and $\tau=8192T$. This comparison was made after direct propagation. The $82$ rotations correspond to $20$ distinct paths, each sampled at several exchange times.

The effect of the order of the single-period rotations can be seen by setting $S=P_{\rm m}-P_{\rm s}$ and $C_n=\mathcal C[L(s_n)]$. Since $SC_nS=-C_n$ and $C_n^T=-C_n$, the two products
\[
 U_\times=e^{C_{N_{\rm c}}}\cdots e^{C_1},\qquad
 V_\times=e^{C_1}\cdots e^{C_{N_{\rm c}}}
\]
satisfy
\[
 V_\times=S U_\times^T S,\qquad
 \|V_\times-I_4\|_F=\|U_\times-I_4\|_F.
\]
Thus, $B_KU_\times$ and $B_KV_\times$ have the same distance from $B_K$ for any number of factors, although the two rotations may differ.

For the full $L(s)$, let $B_{\rm ord}$ and $B_{\rm rev}$ denote the rotations obtained from Eq.{\,}\eqref{eqS24} in the two orders at fixed $B_K$. For each of the $82$ rotations along the $20$ paths, the calculation on the $81$-point mesh gives
\[
 |d_{\rm ideal}(B_{\rm ord})-d_{\rm ideal}(B_{\rm rev})|
 <0.00549\,\frac{\|B_{\rm ord}-B_{\rm rev}\|_F}{2}.
\]
In all cases $B_{\rm ord}$ is closer to $B_{\rm dir}$ than $B_{\rm rev}$. Here the order of multiplication is reversed while the path of the vortices is kept fixed.

The ordered product was also evaluated retaining only two of the six independent matrix elements of $L$ in the initial localized frame. Of the $15$ possible choices, the smallest matrix distance from direct propagation is obtained for the elements $12$ and $13$ for $B_{01}$ and $03$ and $23$ for $B_{13}$ in all $82$ cases. This comparison was made after direct propagation.

\subsection{Magnitude of the Splitting Coefficient}\label{sub-MSC}
\noindent
The proximity of the fitted coefficient $A$ in Eq.{\,}\eqref{eqS21} to $1/2$ can be understood by considering the two halves of the exchange separately. Let $H_1$ and $H_2$ denote the integrals of $L(s)$ over the first and second halves of the path, respectively, and write $\delta=\int_0^1\|L(s)\|_2\,ds$. On the branch of the logarithm used here, the spectral norm $\|L(s)\|_2$ is the largest absolute eigenphase of $Q(s)$. For uniform motion and a small accumulated rotation, expansion of Eq.{\,}\eqref{eqS24} to first order gives
\[
 \tfrac12\|B_{\rm pred}-B_K\|_F
 \simeq \tfrac12 N_{\rm c}\|H_1+H_2\|_F.
\]
Writing $x=\|H_1\|_F$, $y=\|H_2\|_F$,
$c=\mathrm{Tr}(H_1^TH_2)/(xy)$,
$b=(x-y)/(x+y)$, and $u=(x+y)/(\sqrt{2}\delta)$, one obtains
\[
 \frac{\|H_1+H_2\|_F}{2\delta}
 =\frac{u}{2}\sqrt{1+c+(1-c)b^2}.
\]
For the $20$ paths considered here, $0.0655<c<0.1303$, $|b|<0.126$, and $0.9882<u<0.9946$. The two halves of the path
give contributions of comparable magnitude which are nearly orthogonal with respect to the Frobenius inner product. Since
$u$ is close to unity, the coefficient is close to $1/2$.

In Eq.{\,}\eqref{eqS21} the larger of the two braiding errors and the larger of the two integrated splittings are taken separately. The corresponding first-order estimate is
\[
 A_1=\frac{\max_j\|H_{1,j}+H_{2,j}\|_F}
 {2\max_j\delta_j},
 \qquad j=01,13 .
\]
For the six undeformed geometries and the four deformations, $A_1$ ranges from $0.5153$ to $0.5254$ to four decimal places. This estimate gives the leading contribution to the rotation relative to $B_K$. The distance from the ideal exchange also depends on the deviation of $B_K$ from the ideal braid. In the direct evolution, amplitudes that leave the four-mode subspace may return to it at a later time.

For $a=7.5$, substitution of $A_1=0.51819$ into $N_{\rm c}A_1\delta_\pi^{\rm int}=0.05$ gives $\tau\simeq6937T$.
This estimate was made after the direct calculation. The prediction of $6975T$ in Sect.{\,}\ref{SCLHG} was fixed before direct propagation. Both values lie between the two sampled exchange times $6656T$ and $7168T$.

\section{Pair Parities at Finite Exchange Times}\label{sec:readout}
\noindent
Let $p_{\mu\nu}=\langle i\gamma_\mu\gamma_\nu\rangle$ for $\mu<\nu$. For an initial covariance matrix $\Gamma\oplus\Gamma_\perp$, the argument of Sect.{\,}\ref{FLA} gives
\begin{align}
 p_{\mu\nu}^{M}&=(M\Gamma M^T)_{\mu\nu},\nonumber\\
 |p_{\mu\nu}-p_{\mu\nu}^{M}|&\leq b_{\mu\nu}
 =\sqrt{R_{\mu\mu}R_{\nu\nu}-R_{\mu\nu}^2}.
 \label{eq:paritybound}
\end{align}
Here, $M$ is the overlap before polar decomposition and $R=I_4-MM^T$. This bound applies to the contribution of the remaining modes at a given discretization. For a rotation $B$ of the four Majorana modes, $p_{\mu\nu}(B)=(B\Gamma B^T)_{\mu\nu}$.

For $B_{13}$ at $N=24$ and $a=6$, consider the occupation of $c_0$ for the initial state $|00\rangle$. Since $i\gamma_0\gamma_1=2c_0^\dagger c_0-1$, the probability of finding the mode occupied is $P_+=(1+p_{01})/2$. As shown in Fig.{\,}\ref{FigS9}(a), reversing the order of factors $e^{L(s_n)}$ at fixed $B_K$ has little effect on $d_{\rm ideal}$. The path is unchanged. At $8192T$ the corresponding change in $P_+$ amounts to $0.17565$ (Fig.{\,}\ref{FigS9}(b)). The ordered product, the first Magnus term, and the reversed product give $p_{01}=0.007975$, $0.196055$ and $0.359274$, respectively. Direct propagation gives $p_{01}^M=0.007962$ and $b_{01}<2.21\times10^{-6}$. Hence, the difference between the ordered result and $p_{01}^M$ exceeds $b_{01}$ on the $81$-point mesh.

For each $N_t$ in Table{\,}\ref{tab:readout_mesh}, the four initial modes were propagated once in the full single-particle space. The mesh of $N_s$ points enters only the calculation of $B_K$ and $L(s)$. At $N_t=480$, $p_{01}^{\rm ord}$ lies within the interval in Eq.{\,}\eqref{eq:paritybound} for $N_s=321$, $641$ and $1281$. Over the same range $D_{\rm ord}$ increases slightly. For both initial states $|00\rangle$ and $|01\rangle$, the ordered product on the $81$-point mesh gives a closer estimate of $p_{01}$ than either the reversed product or the first Magnus term throughout the allowed interval. This holds at all five durations for $a=6$ and $N=24,28$.

To illustrate the role of the two couplings in Sect.{\,}\ref{sec:stationary}, consider two successive rotations $U_{03}=e^{\alpha J_{03}}$ and $U_{23}=e^{\beta J_{23}}$, where $\alpha=(\Omega_1)_{03}$ and $\beta=(\Omega_1)_{23}$ are evaluated over the entire path. For the geometric part, take $K_0=G B_{13}^{\rm id}G$ with $G=\operatorname{diag}(1,1,-1,-1)$. By cyclic invariance of the trace, $K_0U_{03}U_{23}$ and $K_0U_{23}U_{03}$ have the same Frobenius distance from $K_0$. On the other hand, for $|00\rangle$, $\Gamma_{01}=\Gamma_{23}=-1$ and one obtains
\begin{align}
 p_{01}(K_0U_{03}U_{23})&=0,\nonumber\\
 p_{01}(K_0U_{23}U_{03})&=-\sin\alpha\sin\beta,\nonumber\\
 p_{01}(K_0e^{\alpha J_{03}+\beta J_{23}})
 &=-\alpha\beta\,\frac{1-\cos r}{r^2},
 \label{eq:twoangles}
\end{align}
where $r^2=\alpha^2+\beta^2$. To second order in the angles, the last expression is the mean of the first two. At $8192T$ for $N=24$ and $a=6$, the $81$-point mesh gives $\alpha\simeq-0.64650$ and $\beta\simeq0.64646$. The three values are $0$, $0.36286$ and $0.19481$, respectively. For the full $L(s)$, the two distances differ slightly.

For both exchanges, the order of multiplication can also be examined by measuring the parity of the same pair of modes. Consider the two density matrices $\rho_\pm=(I_4\pm i\gamma_1\gamma_2)/4$ of the four modes. Each has equal weights in the two parity sectors. For the same evolution and initial covariance $\Gamma_\perp$ of the remaining modes in both cases, the contribution of these modes cancels in the difference. With vanishing initial cross covariances, one obtains
\[
 \begin{aligned}
 \chi_{03\leftarrow12}
 &=\tfrac12[p_{03}(\rho_-)-p_{03}(\rho_+)]\\
 &=-M_{01}M_{32}+M_{02}M_{31}.
 \end{aligned}
\]
Here, $M$ is the overlap before polar decomposition. Replacing $M$ by $B_{\rm ord}$ and $B_{\rm rev}$ gives RMS deviations from the direct values of $2.25\times10^{-4}$ and $9.49\times10^{-2}$, respectively. The former gives the smaller deviation for each of the $82$ rotations. The two initial states and the pair to be measured were chosen after direct propagation.

For the two sequences in Table{\,}\ref{Table2}, let $\Delta p_{23}=p_{23}^{\rm L}-p_{23}^{\rm R}$ and denote by $D_{ij}$ the corresponding difference of the minors of $M$ with rows $2,3$ and columns $i,j$. For $|0n_1\rangle$ one obtains
\begin{equation}
 \left|\Delta p_{23}+D_{01}-(2n_1-1)D_{23}\right|
 \leq b_{23}^{\rm L}+b_{23}^{\rm R}.
 \label{eq:threebound}
\end{equation}
At $8192T$ per exchange, $D_{01}=-0.05633$ and $D_{23}=0.05050$. The two contributions thus largely cancel for $|00\rangle$ and add for $|01\rangle$. Since $b_{23}^{\rm L}+b_{23}^{\rm R}<0.00135$, $|\Delta p_{23}|<0.0072$ for $|00\rangle$ and $|\Delta p_{23}|>0.1054$ for $|01\rangle$. The two intervals are disjoint at each of the seven durations in Table{\,}\ref{Table2} (Fig.{\,}\ref{FigS9}(c)). The same calculation was carried out for all six pairs of Majorana modes. Only for the pair $(2,3)$ are the two intervals disjoint at all seven exchange times. For $(0,1)$ and $(1,2)$ this occurs only at $7168T$ and $8192T$, whereas for the remaining three pairs the intervals overlap at all seven durations. The choice of the parity to be measured was made after direct propagation.

For an arbitrary initial state of even parity of the four modes, the same comparison can be made using the six minors. In the subspace spanned by $|00\rangle$ and $|11\rangle$, the two eigenvalues of $\sum_{i<j}D_{ij}\,\mathrm{i}\gamma_i\gamma_j$ are $\pm r_{\rm e}$, with
\[
 \begin{aligned}
 r_{\rm e}^2={}&(D_{01}+D_{23})^2+(D_{02}-D_{13})^2\\
 &+(D_{03}+D_{12})^2.
 \end{aligned}
\]
It follows from Eq.{\,}\eqref{eq:paritybound} that $|\Delta p_{23}|\leq r_{\rm e}+b_{23}^{\rm L}+b_{23}^{\rm R}$. At each of the seven exchange times in Table{\,}\ref{Table2} this upper bound is smaller than $0.01790$, whereas $|\Delta p_{23}|>0.02552$ for $|01\rangle$.

The dependence on the initial state can also be examined within the odd sector. Let $|y_+\rangle$ denote the eigenstate of $i\gamma_0\gamma_2$ with the eigenvalue $+1$ in this sector. With $|10\rangle=c_0^\dagger|00\rangle$ and $|01\rangle=c_1^\dagger|00\rangle$ one has
\[
 |y_+\rangle=\frac{|01\rangle+i|10\rangle}{\sqrt{2}}.
\]
Let $\Delta p_{02}=p_{02}^{\rm L}-p_{02}^{\rm R}$. In the sign convention of the initial frame, the common ideal rotation $W$ of the two sequences satisfies
\[
 W^T J_{02} W=J_{23},\qquad W^T J_{23} W=J_{02}.
\]
Hence, for $|01\rangle$ the ideal values of $p_{02}$ and $p_{23}$ are $1$ and $0$, respectively. For $|y_+\rangle$ these values are interchanged. Since the two eigenvalues of each pair parity are $\pm1$, its first-order variation under a small coherent rotation vanishes when its expectation value is $+1$.

At $8192T$ per exchange and $N_t=480$, $|\Delta p_{02}|<0.000165$ for $|01\rangle$ and $|\Delta p_{02}|>0.1115$ for $|y_+\rangle$. For the same two states, $|\Delta p_{23}|>0.1054$ and $|\Delta p_{23}|<0.001367$, respectively. The interchange of the more sensitive pair persists at the nine durations in Fig.{\,}\ref{FigS10}. The comparison within the odd sector was made after direct propagation.

The sequences at $3584T$ and $6656T$ per exchange were propagated in the same way as those in Table{\,}\ref{Table2}. At the nine durations in Fig.{\,}\ref{FigS10} and $N_t=480$, $|\Delta p_{23}|<0.02188$ for any even initial state, whereas $|\Delta p_{23}|>0.02552$ for $|01\rangle$. The largest upper bound for the even sector occurs at $3584T$. The dependence on $N_t$ at $4096T$ and $8192T$ is given in Table{\,}\ref{tab:odd_mesh}. The bounds in Eq.{\,}\eqref{eq:paritybound} apply separately at each discretization.

\section{Motion Within a Driving Period}\label{sec:motion}
\noindent
For the sequences in Table{\,}\ref{Table2} the vortex positions are held fixed during each driving period. Here the positions are evaluated at the midpoint of each time step, keeping the duration $N_{\rm c}T$ per exchange unchanged. In both cases the four columns are propagated without intermediate projection. Throughout this section, $N=32$ and $a=8$. At $3584T$ per exchange, keeping the positions fixed during each period gives $\epsilon_{\rm YB}^{\rm cont}=0.05989$ for $N_t=480$ [Fig.{\,}\ref{FigS7}(a)] and $0.05992$ for $N_t=960$. On the same semicircles, updating the positions at each time step gives $0.05215$ and $0.05218$ for $N_t=960$ and $1920$, respectively.

Consider first the semicircles in Eq.{\,}\eqref{eqS8}, with $s=t/(N_{\rm c}T)$ measured from the beginning of each exchange. Denoting the complex coordinates of $\bm m$ and $\bm u$ by $m$ and $u_0$, the two moving vortices contribute $\arg[(\bar z-m)^2-u_0^2 e^{2\pi i s}]/(2\pi)$ to Eq.{\,}\eqref{eqS3}. At the closest approach to the bond midpoint, $s=s_\ast$, differentiation of the unwrapped delay gives
\begin{equation}
 \left.\frac{d(\vartheta/T)}{d(t/T)}\right|_{s_\ast}
 =\frac{1}{N_{\rm c}(1-\rho)},\qquad
 \rho=\frac{|\bar z-m|^2}{|u_0|^2}.
 \label{eq:delayrate}
\end{equation}
The minimum distances from a vortex to a bond midpoint are $0.003366$ and $0.009619$ for $B_{01}$ and $B_{13}$, respectively. At $3584T$ the corresponding rates are $0.33162$ and $0.11610$. The large rates arise from the small distance to a bond midpoint in the point-vortex model of Eq.{\,}\eqref{eqS3}.

For $B_{01}$ the phase of the drive in cycles at closest approach is $\phi_\ast=(N_{\rm c}s_\ast+\delta)\bmod 1$, where $\delta T$ denotes an advance of the drive at unchanged vortex positions. For Fig.{\,}\ref{FigS11}(b), the four modes are prepared at $s=168/256$ and propagated to $170/256$. The smallest singular value refers to the overlap with the four modes at the latter position. Both reference frames are advanced by $\delta T$ at their respective fixed positions. For $\delta=0$, increasing the exchange time from $3072T$ to $3584T$ increases $1-\sigma_{\min}^2$ from $0.30963$ to $0.43467$. Upon keeping $\phi_\ast$ at its $3584T$ value to within half a time step, the loss decreases from $0.48373$ to $0.43467$. This comparison concerns the local passage. As the integral of $J_{ij}(t)$ during a period can also change, it does not isolate the contribution of the micromotion{\,}\cite{Weinberg2017Floquet}.

In the two uninterrupted sequences, the radius of each semicircle is now varied only for $|s-s_\ast|<\Delta s$,
\begin{equation}
 R(s)=8+0.03\cos^2\!\left[\frac{\pi(s-s_\ast)}{2\Delta s}\right],
 \qquad \Delta s=0.003.
 \label{eq:localradius}
\end{equation}
Here $s_\ast=0.6606189027492685$ for $B_{01}$ and $0.5$ for $B_{13}$. Outside this interval $R(s)=8$. The angular velocity is unchanged. For the bond at $(\sqrt{3}/2,-15)$ in Fig.{\,}\ref{FigS11}(a),
the unwrapped delay increases by $0.48880T$ over this interval along either path. At $3584T$ per exchange, the maximum $|d\vartheta/dt|$ decreases from $0.33162$ to $0.03501$.

With $W_{\rm L}$ and $W_{\rm R}$ the final weights of the two sequences, the mean loss $\overline{\mathcal L}=1-(W_{\rm L}+W_{\rm R})/2$ decreases from $0.23101$ to $0.00432$ at $3584T$ [Fig.{\,}\ref{FigS11}(c)]. Here and in Fig.{\,}\ref{FigS11}(c), the initial phase is zero and $N_t=1920$. At both exchange times in Table{\,}\ref{tab:motion} the five STRONG bounds and $\epsilon_{\rm YB}^{\rm cont}\leq0.05$ are satisfied at both resolutions. The path weights depend on the interpolation of the projectors. The conclusion is unchanged with either choice of positions in Table{\,}\ref{tab:motion}.

At $3584T$ and $N_t=1920$ the RMS distance between the two directly calculated polar rotations and their respective predictions from Eq.{\,}\eqref{eqS24} decreases from $7.39\times10^{-3}$ to $1.58\times10^{-4}$. For this comparison, single-period generators were calculated at fixed vortex positions with $N_t=480$ on a $321$-point mesh refined locally to $441$ and $351$ points for $B_{01}$ and $B_{13}$, respectively. The ordered products are evaluated at the period mid-points on each path. The changes in the two predicted rotations amount to less than $1.4\times10^{-6}$ in the normalized Frobenius norm. The displaced paths were chosen after examining the semicircles and are excluded from the statistics of the $82$ rotations in Sect.{\,}\ref{sec:stationary}.

\makeatletter
\@ifundefined{rtx@thebibliography}{}{%
  \let\thebibliography\rtx@thebibliography
  \let\endthebibliography\endrtx@thebibliography}
\makeatother
\bibliography{nafdh_references}